\documentclass[onecolumn,numbers]{els-mrw}

\usepackage[colorlinks=true, linkcolor=blue, citecolor=blue, urlcolor=blue]{hyperref}

\usepackage{amsmath,amssymb,amsfonts,amsthm,makeidx,graphicx}
\usepackage{txfonts}
\usepackage{helvet}
\usepackage{tikz}
\usetikzlibrary{shapes, arrows.meta, positioning, fit, backgrounds, calc}

\usepackage[export]{adjustbox}
\usepackage[british]{babel}
\definecolor{darkgreen}{RGB}{0,100,0}
\usepackage{xcolor}

\IfFileExists{ulem.sty}{\usepackage[normalem]{ulem}}{}

\hypersetup{pdftitle={Collider Searches for Physics Beyond the Standard Model},
 pdfauthor={Alexander Belyaev},
 pdfsubject={Revised and updated version of the contribution to the Encyclopedia of Particle Physics, Vol. 3 (Elsevier, 2026)}}
\begin{document}

\chapfootnotenumbering{fnsymbol}
\aufootnotenumbering{arabic}
\chapter[Collider Searches for Physics Beyond the Standard Model]{Collider Searches for Physics Beyond the Standard Model\footnote{Revised and updated version of the contribution to the \textit{Encyclopedia of Particle Physics}, Vol.~3, edited by C.~S.~Fischer (Elsevier, 2026), pp.~587--622. \href{https://doi.org/10.1016/B978-0-443-26598-3.00116-4}{\mbox{doi:10.1016/B978-0-443-26598-3.00116-4}}.}}
\label{chap1}

\author[1,2]{Alexander Belyaev\footnote{A.Belyaev@soton.ac.uk}}
\address[1]{School of Physics and Astronomy, University of Southampton, Southampton SO17 1BJ, United Kingdom}
\address[2]{Particle Physics Department, Rutherford Appleton Laboratory, Chilton, Didcot, Oxon OX11 0QX, UK}

\let\ChapterContents\Minitableofcontents
\renewcommand{\Minitableofcontents}{}
\renewcommand{\articlecopyright}{}

\maketitle

\begin{abstract}[Abstract]
The discovery of the Higgs boson at the CERN Large Hadron Collider (LHC)
completed the particle content of the Standard Model (SM). Yet the nature
of dark matter, the origin of neutrino masses and the matter--antimatter
asymmetry of the Universe remain unexplained. This contribution reviews
the experimental and theoretical motivations for physics beyond the SM,
the collider phenomenology of representative models and the strategies
employed in the search for new particles and interactions. We discuss
the limits and anomalies from the LHC Run~2 searches, what they imply for
these models, and the discovery potential of the High-Luminosity LHC and
future hadron, electron--positron and muon colliders. Particular attention
is paid to the inverse problem of identifying the underlying theory from
experimental data. Since quite different theories can give rise to very
similar signatures, a signal in a single channel is not sufficient to
identify its origin. We present a strategy for decoding the underlying
theory, in which the correlated predictions of competing models in different
channels are confronted with collider data, precision measurements,
astrophysics and cosmology. The strategy combines a common database of
models and signatures with the recasting of experimental searches, global
likelihoods and machine learning.
\end{abstract}

\begin{keywords}
collider searches\sep physics beyond the Standard Model\sep dark matter\sep neutrino physics\sep extra dimensions\sep supersymmetry\sep composite Higgs\sep technicolor\sep machine learning
\end{keywords}
\ChapterContents
\clearpage
\subsection*{Objectives}

\begin{itemize}
  \item Identify the key shortcomings of the Standard Model that motivate BSM physics.
  \item Summarise how major BSM frameworks --- supersymmetry, extended scalars,
        dark sectors, axions/ALPs, vector-like fermions, compositeness, and
        extra dimensions --- address these problems.
  \item Describe how collider facilities and detectors convert parton-level
        interactions into reconstructed objects and observables.
  \item Outline the main LHC search strategies for new physics, including
        missing transverse momentum, resonances, multileptons, heavy flavour, long-lived
        particles, and jet substructure.
  \item Review current Run~2 limits on representative BSM scenarios and identify
        common phenomenological patterns.
  \item Explain how experimental data constrain models and how advanced computational
        and statistical tools support their interpretation.
  \item Discuss the role of ML/AI and high-performance computing in analysing and
        decoding potential signals.
  \item Highlight how future facilities --- from the HL-LHC to prospective
        100~TeV colliders --- will extend the reach of BSM searches.
\end{itemize}

\subsection*{Introduction}

The discovery of the Higgs boson in July 2012 by the ATLAS and CMS
collaborations at the CERN Large Hadron Collider~\cite{ATLAS:2012yve,CMS:2012qbp}
marked the culmination of the search for the last missing particle of
the Standard Model (SM). Its mass was unknown, but once the mass was
specified, the SM predicted the production cross sections and branching
fractions of the Higgs boson. The observation of the new particle in
several decay channels and the subsequent measurements of its couplings
have made it possible to test these predictions~\cite{CMS:2022dwd}.

The situation is quite different in the search for physics beyond the
SM (BSM). Neither the observation of neutrino oscillations nor the
evidence for dark matter tells us at which energy scale the new physics
responsible for these phenomena should manifest itself. Even the
requirement that new physics should stabilise the electroweak scale
leads to very different predictions for the spectrum and interactions
of new particles, depending on the mechanism involved.

There are, therefore, two closely related questions. Given a theory,
what are its characteristic collider signatures and how can we best
search for them? Conversely, given an experimental signal, what can
we learn about the underlying theory? The second question is particularly
challenging since quite different theories can lead to the same final
state. A theory which accounts for an excess in one channel will, in
general, also make predictions for other channels, including those in
which no excess has been observed. It is this interplay between discovery
and interpretation which we shall address throughout this contribution.

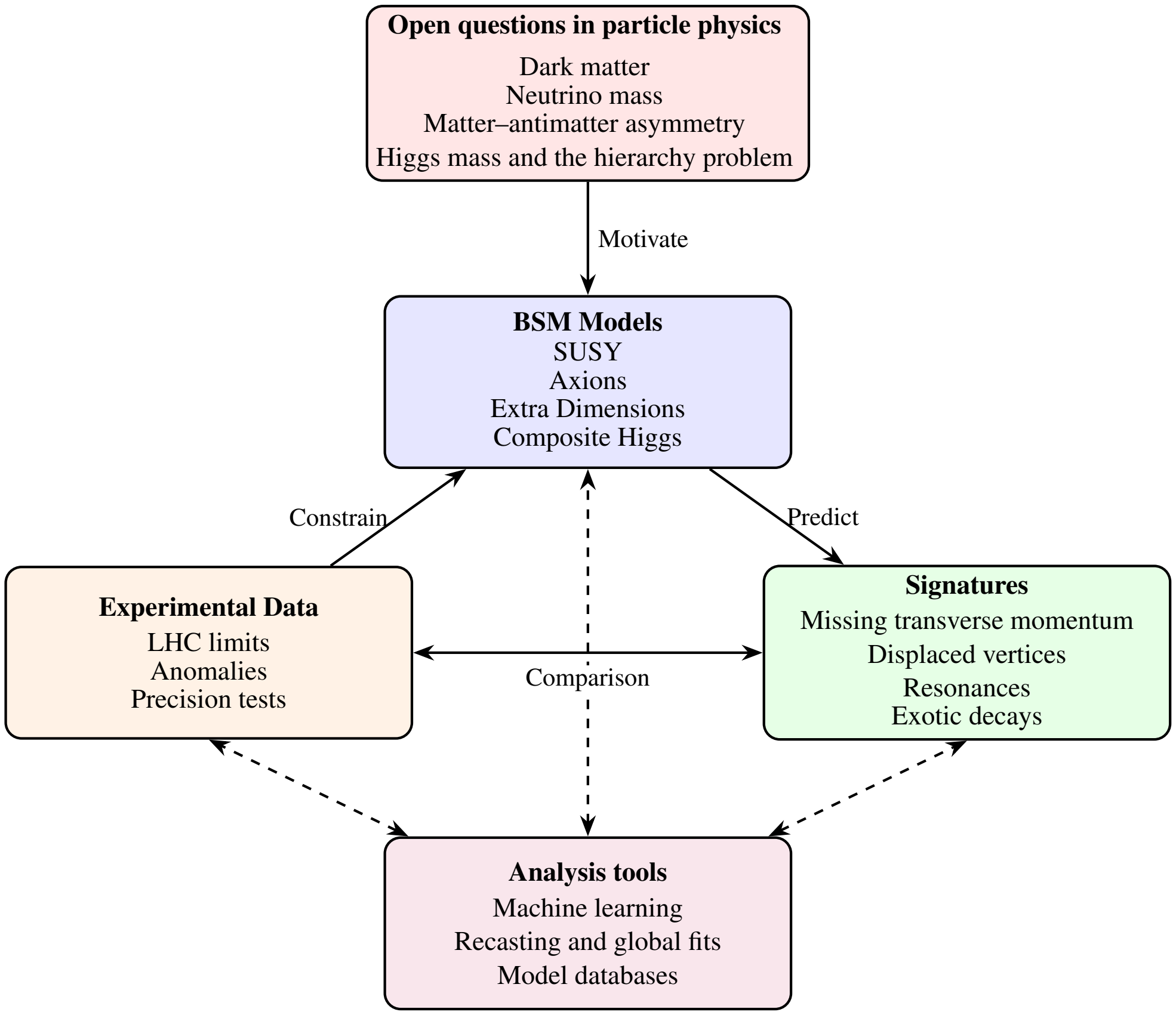
\begin{figure}[htb!]
\centering
\begin{tikzpicture}[
    blob/.style={rectangle, draw, thick, rounded corners=5pt, align=center, minimum width=4.5cm, minimum height=1.9cm},
    arrow/.style={->, >=Stealth, thick},
    darrow/.style={<->, >=Stealth, thick},
    dashedarrow/.style={<->, >=Stealth, thick, dashed},
    annotation/.style={font=\small, align=center}
]
\node[blob, fill=red!10] (problems) at (0, 11.2) 
{
\shortstack{\bf Open questions in particle physics \\[0.3em]
    \shortstack{
        Dark matter\\
        Neutrino mass\\
        Matter--antimatter asymmetry\\
Higgs mass and the hierarchy problem
    }
 }
};
\node[blob, fill=blue!10] (bsm) at (0, 8.0) {\textbf{BSM Models}\\[0.3em]
    \shortstack{
        SUSY\\
        Axions\\
        Extra Dimensions\\
        Composite Higgs
    }
};

\node[blob, fill=orange!10] (data) at (-4.2, 5.0) {\textbf{Experimental Data}\\[0.3em]
    \shortstack{
        LHC limits\\
        Anomalies\\
        Precision tests
    }
};

\node[blob, fill=green!10] (signatures) at (4.2, 5.0) {\textbf{Signatures}\\[0.3em]
    \shortstack{
Missing transverse momentum\\
        Displaced vertices\\
        Resonances\\
        Exotic decays
    }
};

\node[blob, fill=purple!10] (ml) at (0, 2.0) {\textbf{Analysis tools}\\[0.3em]
    \shortstack{
Machine learning\\
Recasting and global fits\\
        Model databases
    }
};

\draw[arrow] (problems) -- node[annotation, right] {Motivate} (bsm);
\draw[arrow] (data) -- node[annotation, left] {Constrain} (bsm);
\draw[arrow] (bsm) -- node[annotation, right] {Predict} (signatures);

\draw[darrow] (signatures) -- (data);

\draw[dashedarrow] (ml) -- (data.south);
\draw[dashedarrow] (ml) -- (signatures.south);
\draw[dashedarrow] (ml) -- (bsm.south);
\node[annotation,fill=white,inner sep=1pt] at (0,4.7) {Comparison};

\end{tikzpicture}
\caption{From open questions in particle physics to collider searches.
A given model can predict several signatures, and different models may
give rise to the same signature. Comparing the predicted distributions
with data constrains the parameters of the models. Dashed arrows indicate
where computational tools enter the analysis.}
\label{fig:bsm_vertical_final}
\end{figure}

\begin{glossary}[Nomenclature]
    \begin{tabular}{@{}lp{34pc}@{}}
        LHC & Large Hadron Collider\\
        ILC & International Linear Collider\\
        BSM & Beyond the Standard Model\\
        SUSY & Supersymmetry\\
        GUT & Grand Unified Theory\\
        WIMP & Weakly Interacting Massive Particle\\
        DM & Dark Matter\\
        TC & Technicolor\\
    \end{tabular}
\end{glossary}

\section{Status of the Standard Model and Motivations for New Physics}
\label{sec:statusSM}

The SM is a quantum field theory based on the gauge group
$SU(3)_C\times SU(2)_L\times U(1)_Y$. It describes the strong,
weak and electromagnetic interactions with remarkable accuracy.
In assessing the case for new physics, it is useful to distinguish
between observations which require an extension of the minimal SM
and theoretical questions which arise even when its predictions
agree with experiment. Neutrino oscillations provide an example of
the former and the hierarchy problem an example of the latter.
Both have motivated specific models and, in turn, collider searches,
as illustrated in Fig.~\ref{fig:bsm_vertical_final}.

\subsection{Experimental motivations}

We first discuss the observations which motivate new physics and
then consider two precision tests for which the interpretation has
changed substantially with improved measurements or calculations.

\textbf{Dark Matter.}
Gravitational evidence from galactic rotation curves, gravitational lensing, the cosmic microwave background (CMB), and the formation of large-scale structure collectively demonstrate the presence of non-luminous, non-baryonic matter.
Colliding galaxy clusters, such as the Bullet Cluster, provide particularly direct evidence: the bright plasma emitting X-rays traces the hot baryonic gas, while weak-lensing measurements map the total gravitational potential. The observed spatial separation between the gas and the gravitational mass distribution reveals that most of the matter is collisionless and invisible, consistent with a dark matter component distinct from ordinary baryons.
No known SM particle can account for the observed cold dark matter density.
Cosmological fits yield $\Omega_{\text{DM}} \simeq 0.26$, corresponding to roughly 26\% of the total energy density of the Universe, where $\Omega_i \equiv \rho_i/\rho_{\text{crit}}$ with $\rho_{\text{crit}} = 3 H_0^2/(8\pi G)$ denoting the critical density and $H_0$ the present-day Hubble constant; in contrast, $\Omega_{\text{baryon}} \simeq 0.049$.
The complementary dark-energy component is parameterised by $\Omega_{\Lambda}$, where $\Lambda$ denotes the cosmological constant (vacuum-energy density) in the standard $\Lambda$CDM model.
The total density $\Omega_{\text{tot}} = \Omega_{\text{DM}} + \Omega_{\text{baryon}} + \Omega_{\Lambda} \simeq 1$ is consistent with near spatial flatness inferred from CMB, BAO (baryon acoustic oscillations), and SNe~Ia observations, e.g. the Planck Collaboration fits~\cite{Planck:2018vyg}.

\textbf{Dark Energy and the Cosmological Constant Problem.}
Type~Ia supernovae and CMB observations reveal that the cosmic expansion is accelerating, consistent with a small positive cosmological constant.
The inferred dark-energy density,
\begin{equation}
\rho_{\text{DE}} \simeq (2.3~\text{meV})^4 \sim 10^{-47}~\text{GeV}^4,
\end{equation}
is exceptionally small on the scale of particle physics. In natural units
($\hbar=c=1$), an energy density has mass dimension four. For example,
at tree level the difference between the values of the SM Higgs potential
at the electroweak minimum and at the origin is
\[
 V(v)-V(0)=-\frac{m_h^2v^2}{8}\simeq-1.2\times10^8~\mathrm{GeV}^4,
 \qquad v\simeq246~\mathrm{GeV}.
\]
Its magnitude exceeds the observed dark-energy density by some
55 orders of magnitude. For comparison, the dimensional estimate
$M_{\mathrm{Pl}}^4$ is larger than $\rho_{\mathrm{DE}}$ by about
123 orders of magnitude. An additive constant in the potential has
no effect on particle scattering in flat space, but it contributes
to the vacuum energy that gravitates. Understanding why the net
vacuum energy is so small, despite contributions such as the one
above, is the cosmological constant problem.

\textbf{Matter--Antimatter Asymmetry.}
The net baryon number per photon inferred from the CMB and primordial
light-element abundances is
$\eta_B=(n_B-n_{\bar B})/n_\gamma\simeq6\times10^{-10}$.
Generating this asymmetry through baryogenesis requires, under the
usual assumptions, baryon-number violation, violation of $C$ and $CP$,
and a departure from thermal equilibrium (the Sakharov conditions).
The SM contains baryon-number-violating sphaleron transitions and
a source of $CP$ violation in the quark sector. The latter is too
small for successful electroweak baryogenesis and, for the observed
Higgs mass, the electroweak transition is a crossover. These facts
motivate searches for additional sources of $CP$ violation and for
new scalar states which could make the transition first order.

\textbf{Neutrino Masses and Mixing.}
The discovery of neutrino oscillations, confirmed across solar, atmospheric, reactor, and accelerator experiments, requires non-zero neutrino masses and mixings.
Since the SM contains neither right-handed neutrinos nor renormalisable neutrino mass terms, it must be extended to account for them.
Neutrino flavour conversion is described by the Pontecorvo--Maki--Nakagawa--Sakata (PMNS) matrix, whose parameters are measured through oscillation experiments that determine the mass-squared splittings $\Delta m_{21}^2$ and $|\Delta m_{31}^2|$.

The type-I seesaw mechanism can account for small neutrino masses~\cite{Minkowski:1977sc,Mohapatra:1979ia,GellMann:1980vs,Yanagida:1979as},
\begin{equation}
m_\nu \simeq \frac{y_\nu^2 v^2}{2 M_R},
\end{equation}
where, for one generation, $y_\nu$ denotes the neutrino Yukawa coupling and $M_R$ the mass scale of heavy Majorana states.
For example, $y_\nu=1$ and $M_R\simeq 6\times10^{14}$~GeV give $m_\nu\simeq 0.05$~eV.

Alternative frameworks, such as low-scale (inverse or linear) seesaw models~\cite{Mohapatra:1986bd,Bernabeu:1987gr} or radiative neutrino-mass models~\cite{Zee:1980ai,Ma:2006km}, introduce new particles at testable energies and can link the neutrino sector to collider signatures, flavour violation, or leptogenesis.

\textbf{Muon Anomalous Magnetic Moment.}
A long-discussed test of the SM is the anomalous magnetic moment of the muon,
$a_\mu \equiv (g-2)_\mu/2$~\cite{Aoyama:2020ynm}.
The latest combined world average from Fermilab (FNAL)~\cite{Muong-2:2025xyk} and Brookhaven (BNL)~\cite{Muong-2:2006rrc} reads
\begin{align}
a_\mu^{\rm EXP} = 116592071.5(14.5)\times10^{-11},
\label{eq:g-2_exp_short}
\end{align}
with a precision of 124~ppb\,(\text{parts per billion}).
The 2020 Muon $g$--2 Theory Initiative white paper~\cite{Aoyama:2020ynm} reported
\begin{align}
a_\mu^{\rm SM,WP2020} = 116591810(43)\times10^{-11},
\label{eq:g-2_SM2020_short}
\end{align}
which lay $3.7\sigma$ below the experimental value available in 2020.
The subsequent CMD-3 measurement of $e^+e^-\to\pi^+\pi^-$~\cite{CMD-3:2023alj} increased the tension among dispersive determinations of the leading-order hadronic vacuum polarisation.
Meanwhile, lattice-QCD determinations of this contribution became more precise~\cite{Borsanyi:2020mff,Aliberti:2025WP}.
The 2025 Muon $g$--2 Theory Initiative white paper~\cite{Aliberti:2025WP} used a lattice-QCD average for this contribution and updated the hadronic light-by-light scattering contribution, obtaining
\begin{align}
a_\mu^{\rm SM,WP2025} = 116592033(62)\times10^{-11},
\label{eq:g-2_SM2025_short}
\end{align}
and a residual
\begin{align}
\Delta a_\mu = 38(63)\times10^{-11},
\label{eq:delta_amu_short}
\end{align}
indicating no statistically significant overall tension between experiment and the SM prediction.
Nevertheless, this observable continues to serve as a precision benchmark for potential new contributions from light vector bosons, leptoquarks, or supersymmetric particles.

\textbf{Flavour Anomalies.}
Early LHCb measurements of the ratios
$R_K = \mathrm{Br}(B \to K \mu^+ \mu^-)/\mathrm{Br}(B \to K e^+ e^-)$ and
$R_{K^*}$ in selected dilepton mass intervals lay below the SM predictions
by $2$--$3\sigma$~\cite{LHCb:2014vgu,LHCb:2017avl}.
A simultaneous analysis of the full Run~1 and Run~2 datasets found both
ratios consistent with the SM~\cite{LHCb:2022qnv,LHCb:2022vje}.
The charged-current ratios $R_D$ and $R_{D^*}$, which compare semileptonic
$B$ decays to $\tau$ leptons with those to lighter leptons, provide an
independent test of lepton-flavour universality~\cite{HFLAV:2023averages}.
Precision studies of flavour and lepton
universality continue to provide a sensitive window to possible new interactions,
including heavy $Z'$ bosons, leptoquarks, or other flavour-dependent mediators.

\subsection{Theoretical motivations}

Even with its empirical successes, the SM exhibits conceptual shortcomings suggesting that it is only an effective description of a more fundamental structure. 
Several of these theoretical issues are summarised below.

\textbf{Hierarchy Problem.}
With a hard momentum cutoff $\Lambda$, the leading top-quark contribution to the coefficient of $H^\dagger H$ in the Higgs potential is
\begin{equation}
\delta m^2\big|_t \simeq -\frac{3y_t^2}{8\pi^2}\Lambda^2.
\end{equation}
Here $y_t$ denotes the top-quark Yukawa coupling, which quantifies the strength of its interaction with the Higgs field.
The cutoff represents the scale up to which the effective description is applied.
Gauge and scalar self-interactions contribute additional terms.
Because these corrections grow with the square of the ultraviolet cutoff $\Lambda$, the physical Higgs mass becomes extremely sensitive to physics at high scales.
Maintaining $m_H = 125$~GeV for $\Lambda \gg v$ requires fine-tuned cancellations at the level of $(v/\Lambda)^2$ between the bare mass parameter and loop contributions.
This sensitivity -- the need to balance two large numbers to yield the observed weak scale -- is what defines the electroweak hierarchy or naturalness problem.
The absence of new TeV-scale dynamics at the LHC has therefore sharpened this puzzle and driven exploration of symmetry-based solutions such as supersymmetry~\cite{Martin:1997ns} and compositeness~\cite{ArkaniHamed:2001nc}, or dynamical mechanisms including Technicolor~\cite{Weinberg:TC1976,Susskind:1978ms,Eichten:1979ah,Farhi:1980xs}, relaxion models~\cite{Graham:2015cka}, and twin Higgs models~\cite{Chacko:2005pe}.

\textbf{Flavour Puzzle.}
The SM incorporates three fermion generations with hierarchical Yukawa couplings spanning more than five orders of magnitude for charged fermions, yet provides no explanation for their origin or pattern.
The observed spectrum of fermion masses, together with the non-trivial structures of the quark and lepton mixing matrices, points to flavour dynamics beyond the SM.
In the quark sector, flavour mixing is described by the Cabibbo--Kobayashi--Maskawa (CKM) matrix $V_{\text{CKM}}$, while in the lepton sector it is governed by the previously introduced Pontecorvo--Maki--Nakagawa--Sakata (PMNS) matrix $U_{\text{PMNS}}$.
These matrices exhibit markedly different structures, pointing to possible family symmetries, extra-dimensional localisation, or Froggatt--Nielsen-type mechanisms~\cite{Froggatt:1978nt,Altarelli:2010gt}.
For extra-dimensional localisation mechanisms, see for example~\cite{Agashe:2013kxa}, and for a modern review of possible family-symmetry origins, see~\cite{Ishimori:2012zz}.
Understanding the origin of these hierarchies and the associated sources of $CP$ violation remains a central challenge in model building and a potential window into high-scale flavour dynamics.

\textbf{Gauge Coupling Running and Unification.}
The one-loop renormalisation-group equations for the SM gauge couplings are
\begin{equation}
\mu \frac{d g_i}{d\mu} = \frac{b_i}{(4\pi)^2} g_i^3,
\end{equation}
with $(b_1,b_2,b_3) = (41/10, -19/6, -7)$.
Here $g_1=\sqrt{5/3}\,g_Y$ uses the conventional GUT normalisation. The couplings $(g_1,g_2,g_3)$ are the gauge couplings of $U(1)_Y$, $SU(2)_L$, and $SU(3)_c$, $\mu$ is the renormalisation scale, and the coefficients $b_i$ determine whether each coupling grows or decreases with energy.
In the SM, the three couplings approach each other but do not meet exactly, suggesting only a qualitative hint -- rather than true unification -- near $10^{15}$ -- $10^{16}$~GeV.
This behaviour is often interpreted as indicative of a deeper connection between gauge forces, but within the SM alone the convergence is accidental and incomplete.
Supersymmetric extensions such as the MSSM~\cite{Dimopoulos:1981yj,Amaldi:1991cn} modify the beta-function coefficients and achieve near-perfect convergence of $g_1$, $g_2$, and $g_3$, strengthening the case for grand unified theories (GUTs) that embed the SM into larger simple groups such as $SU(5)$ or $SO(10)$.
For the original proposal of $SU(5)$ unification, see Georgi--Glashow~\cite{Georgi:1974sy}.
At the same time, supersymmetric GUTs introduce new coloured and heavy gauge states that mediate proton decay; consistency with current experimental limits therefore requires these mediators to lie above $\mathcal{O}(10^{15})$~GeV or to be suppressed by specific symmetry mechanisms.
Hence, gauge-coupling unification remains an intriguing but not yet conclusive clue, balancing aesthetic appeal against experimental constraints.

\textbf{Gravity and the Planck Scale.}
The SM omits gravity. General relativity can be quantised as a low-energy effective field theory, but is perturbatively non-renormalisable.
In natural units the Planck mass is $M_{\mathrm{Pl}}=G_N^{-1/2}\simeq1.22\times10^{19}$~GeV.
The reduced Planck mass is $\overline M_{\mathrm{Pl}}=(8\pi G_N)^{-1/2}\simeq2.43\times10^{18}$~GeV, where $G_N$ is Newton's constant.
Extending the quantum description of gravity to arbitrarily high energies remains an open problem.
Candidate frameworks include string theory, extra-dimensional models with a lowered effective $M_{\text{Pl}}$, and asymptotic-safety scenarios in which gravity remains predictive at high energies~\cite{ArkaniHamed:1998rs,Randall:1999ee,Weinberg:Gravity1979}.
Here ``ultraviolet completion'' refers to a theoretical framework that remains mathematically consistent and predictive at arbitrarily high energies, where the naive perturbative description of gravity breaks down; such a completion must reproduce known low-energy gravity while avoiding divergences in the UV.
Despite major progress, a fully consistent ultraviolet completion of gravity compatible with particle physics remains elusive.

\textbf{Strong CP Problem.}
Quantum chromodynamics (QCD) allows a gauge-invariant CP-violating term,
\begin{equation}
\mathcal{L}_{\theta} = \theta \frac{\alpha_s}{8\pi}\, G^a_{\mu\nu}\,\tilde{G}^{a\,\mu\nu}, \qquad
\tilde{G}^{a\,\mu\nu} \equiv \tfrac{1}{2}\epsilon^{\mu\nu\rho\sigma} G^a_{\rho\sigma}.
\end{equation}
The parameter $\theta$ is the QCD vacuum angle.
Bounds on the neutron electric dipole moment constrain the physical combination of the vacuum angle and quark mass phases to $|\bar\theta|\lesssim 10^{-10}$.
For background on the $\theta$ term and its topological origin, see e.g.\ standard QCD reviews~\cite{Crewther:1979pi}.
The Peccei--Quinn mechanism dynamically relaxes $\bar\theta$ to zero, predicting a pseudo-Nambu--Goldstone boson, the axion, which naturally provides a cold dark matter candidate and remains one of the leading theoretical solutions to the strong CP problem~\cite{Peccei:1977hh,Weinberg:1977ma,Wilczek:1977pj}.

\textbf{Initial Conditions and Inflation.}
A period of accelerated expansion in the early Universe can account
for its large-scale homogeneity and near spatial flatness. In slow-roll
models of inflation, quantum fluctuations of the inflaton field seed
the primordial density perturbations~\cite{Linde:1983gd,Guth:1980zm}.
The identity of the inflaton, the scale of inflation and the couplings
responsible for reheating are model dependent.

\section{Appealing Models for New Physics}
\label{sec:models}

The same problem can motivate very different extensions of the SM.
For example, supersymmetry and compositeness address the sensitivity
of the Higgs mass to high scales, but differ in the spin and quantum
numbers of the new states associated with the top quark. Conversely,
a single extension may address more than one problem, as in models
in which the particles responsible for radiative neutrino masses also
provide a dark matter candidate. In the following we concentrate on
the particle content and interactions which determine the collider
phenomenology of representative BSM models.

\subsection{Naturalness-motivated frameworks}

\paragraph{Supersymmetry (SUSY).}
Supersymmetry introduces a symmetry between bosons and fermions via fermionic generators $Q$ satisfying
\begin{equation}
Q\,|\mathrm{BOSON}\rangle = |\mathrm{FERMION}\rangle,\qquad 
Q\,|\mathrm{FERMION}\rangle = |\mathrm{BOSON}\rangle,
\end{equation}
ensuring each SM particle has a superpartner differing by one-half unit of spin~\cite{Martin:1997ns}.
In the supersymmetric limit the bosonic and fermionic loop contributions to the quadratic divergence in the Higgs mass parameter cancel. With softly broken supersymmetry, the size of the remaining corrections depends on the superpartner spectrum.
Key historical overviews can be found in Refs.~\cite{Baer:2006rs,Nilles:1983ge} in addition to the detailed technical treatment of Ref.~\cite{Martin:1997ns}.

In the Minimal Supersymmetric Standard Model (MSSM), two $SU(2)_L$ doublets, $H_u$ and $H_d$, yield five physical Higgs states after electroweak symmetry breaking (EWSB): $h^0,H^0,A^0,H^\pm$.

The duplication of doublets is required both for anomaly cancellation and for generating masses for up- and down-type fermions.
Each SM fermion has a scalar superpartner (squarks, sleptons), and gauge/Higgs bosons have fermionic partners (gauginos/higgsinos).
Neutral gaugino--higgsino mixtures form neutralinos, and charged states form charginos.
With conserved $R$ parity,
\[
R = (-1)^{3(B-L)+2s},
\]
where $B$ is baryon number, $L$ is lepton number, and $s$ is spin,
superpartners are pair-produced and decay to a stable lightest supersymmetric particle (LSP), typically a neutralino,
which escapes the detector, thus resulting in missing transverse energy (MET).
Collider searches thus range from classic jets+MET signatures to multi-lepton, compressed-spectrum, and long-lived scenarios featuring displaced vertices or disappearing tracks.
Although inclusive LHC searches set stringent limits on coloured superpartners, parameter regions featuring comparatively light third-generation squarks and electroweakinos -- the so-called ``natural'' spectra that minimise fine-tuning of the electroweak scale -- remain consistent with existing data, keeping supersymmetry among the leading frameworks for stabilising the Higgs mass hierarchy~\cite{Aaboud:2018mna}.

\paragraph{Composite Higgs and Technicolor.}
\label{sec:theory_composite}

Both composite Higgs models and technicolor relate electroweak symmetry
breaking to new strong dynamics. They differ, in particular, in the
role played by the light scalar state.

Composite Higgs models reinterpret the observed Higgs boson as a pseudo--Nambu--Goldstone boson (pNGB) arising from the spontaneous breaking of a global symmetry $G \to H$ in a new strongly-coupled sector. 
The physical Higgs field corresponds to fluctuations along one of the Goldstone directions in the coset $G/H$, acquiring a potential through explicit symmetry-breaking effects generated by gauge and fermion interactions. 
A canonical benchmark is $SO(5) \to SO(4)$~\cite{Kaplan:1983fs,Contino:2010rs}. 
The parameter $f$ denotes the symmetry-breaking scale, while $v = 246$~GeV is the electroweak vacuum expectation value. 
The ratio $\xi = v^2/f^2$ quantifies the degree of compositeness and controls deviations of Higgs couplings from their SM values.

A minimal pNGB Higgs potential is often written in terms of the physical scalar field $h$, which parametrises the excitation of the pNGB mode aligned with the electroweak-breaking direction.
In the non-linear sigma-model formulation, $h$ acts as the coordinate on the Goldstone manifold whose vacuum misalignment triggers electroweak symmetry breaking.
It takes the form
\begin{equation}
V(h) = \alpha \,\sin^{2}\!\Big(\frac{h}{f}\Big) 
      + \beta \,\sin^{4}\!\Big(\frac{h}{f}\Big),
\end{equation}
where the coefficients $\alpha$ and $\beta$ encode gauge- and top-sector loop effects; this structure implements the approximate shift symmetry of the underlying Goldstone boson, broken only by interactions that generate the Higgs potential.
Current Higgs-coupling fits require $\xi \ll 1$, implying $f \gtrsim \text{TeV}$. 
Typical predictions include fermionic top partners and TeV-scale vector resonances. The latter can decay into $VV$ or $Vh$ final states.

Technicolor, by contrast, achieves electroweak symmetry breaking dynamically through a new confining gauge interaction in which fermion condensates $\langle \bar{T}T \rangle$ play the role of the Higgs vacuum expectation value, 
forming bound states of new fermions held together by the Technicolor gauge force. 
Classic Technicolor formulations were proposed in Refs.~\cite{Weinberg:TC1976,Susskind:1978ms} and later extended in ``walking'' or conformal variants~\cite{Appelquist:1986an,Sannino:2009za} that soften flavour constraints. 
Both classes of models can give rise to spin-1 resonances decaying to pairs of electroweak gauge bosons. Fermionic top partners are a characteristic prediction of many composite Higgs models with partial compositeness.

\subsection{Extended scalar sectors}

\paragraph{Two-Higgs-Doublet Models (2HDM).}
Unlike the Standard Model, the 2HDM contains two scalar $SU(2)_L$ doublets, $\Phi_1$ and $\Phi_2$, which enrich the Higgs spectrum and modify the pattern of electroweak symmetry breaking.
Adding a second scalar doublet $\Phi_2$ extends the Higgs potential to
\begin{equation}
\begin{aligned}
V &= m_{11}^2|\Phi_1|^2 + m_{22}^2|\Phi_2|^2 - m_{12}^2(\Phi_1^\dagger\Phi_2 + h.c.) \\[2mm]
&\quad + \tfrac{\lambda_1}{2}|\Phi_1|^4 
        + \tfrac{\lambda_2}{2}|\Phi_2|^4
        + \lambda_3|\Phi_1|^2|\Phi_2|^2 
        + \lambda_4|\Phi_1^\dagger\Phi_2|^2 
        + \tfrac{\lambda_5}{2}\big[(\Phi_1^\dagger\Phi_2)^2 + h.c.\big],
\end{aligned}
\end{equation}
where all parameters are real and the $Z_2$ symmetry $\Phi_2\to-\Phi_2$ is broken only softly by the $m_{12}^2$ term~\cite{Branco:2011iw}.

After electroweak symmetry breaking, the two doublets acquire vacuum expectation values (vevs) $v_1$ and $v_2$ such that $v = \sqrt{v_1^2 + v_2^2} \simeq 246$~GeV. 
Their ratio, $\tan\beta = v_2/v_1$, determines the coupling pattern of the physical Higgs states.
Mixing in the CP-even sector by an angle $\alpha$ produces the mass eigenstates $h$ and $H$, where the alignment limit $\sin(\beta-\alpha)=1$ reproduces SM-like Higgs couplings.
Yukawa structures (Types I, II, X, Y) control flavour-changing neutral currents and branching ratios~\cite{Branco:2011iw}.
The extended spectrum contains $h$, $H$, the CP-odd $A$, and charged Higgs bosons $H^\pm$, with key collider channels 
$H/A \to \tau\tau$, $b\bar b$, $t\bar t$, $H\to ZZ$,  
$H^\pm \to tb$, $\tau\nu$,  
and cascade modes such as $H \to ZA$ or $H \to AA \to 4f$.
Comprehensive reviews include Refs.~\cite{Branco:2011iw,Craig:2013hca,Haber:2015pua}.

\paragraph{Three-Higgs-Doublet Models (3HDM).}
Introducing a third scalar doublet enlarges the scalar sector and enables additional sources of CP violation through new complex parameters and phases in the potential.
A systematic treatment of the 3HDM scalar potential and mass spectra is given in Ref.~\cite{Keus:2013hya}.
Hierarchical vevs or softly broken discrete symmetries allow novel mass and decay hierarchies, while moderate quartic couplings preserve perturbativity and unitarity~\cite{Keus:2014jha}.
Such models can yield distinctive multi-Higgs production and electric-dipole-moment signatures, and in scenarios where two of the three doublets are inert (i.e.\ do not acquire vevs), they can provide two dark matter components if both are stabilised by appropriate symmetries.

\paragraph{Singlet extensions and portals.}

A real scalar singlet $S$ can interact with the SM through the Higgs
portal, for example through the operator $\lambda_{HS}|H|^2S^2$.
The phenomenology depends crucially on the symmetry of the scalar
potential and its vacuum. If the symmetry $S\to-S$ is exact and
unbroken, $S$ is stable and does not mix with the Higgs boson. For
$m_S<m_h/2$, the decay $h\to SS$ then contributes to the invisible
Higgs width. If the two scalars mix, the couplings of the observed
Higgs boson to SM particles are rescaled by $\cos\theta$, where
$\theta$ is the mixing angle. The second mass eigenstate can decay
to SM particles or, if sufficiently heavy, to a pair of Higgs bosons.
Such scenarios are constrained by Higgs signal-strength measurements and by direct searches at colliders and fixed-target experiments~\cite{Schabinger:2005ei,Patt:2006fw,Robens:2015gla}.

\paragraph{Vector-like fermions.}
Vector-like quarks and leptons are fermions whose left- and right-handed components transform identically under the SM gauge group, allowing gauge-invariant mass terms that do not rely on electroweak symmetry breaking. 
They arise naturally in composite, extra-dimensional, or extended-gauge frameworks and can modify the Higgs potential, participate in electroweak symmetry breaking through mixing effects, or explain flavour anomalies. 
Typical representations include singlets $T(2/3)$ and $B(-1/3)$ (vector-like partners of the top and bottom quark) and doublets $(X,T)$ or $(T,B)$, where $X$ denotes an exotic quark with electric charge $+5/3$. 

Their mixings with SM quarks determine dominant decay modes such as $T \to Wb,\, Zt,\, Ht$ and $B \to Wt,\, Zb,\, Hb$. 
While QCD-driven pair production dominates up to TeV energies, single production via electroweak interactions or through higher-dimensional chromomagnetic operators becomes increasingly relevant at higher masses~\cite{Aguilar-Saavedra:2013qpa,DeSimone:2012fs,Belyaev:2021zgq}. 
Notably, Ref.~\cite{Belyaev:2021zgq} studied single production of vector-like quarks through a dimension-5 chromomagnetic operator, expanding collider sensitivity beyond the standard QCD pair-production mechanism. 
The interplay of pair and single production, along with flavour-specific decay channels, provides the main experimental handles on this class of models. 
Vector-like leptons follow analogous principles, with mixings to SM leptons driving decays such as $E \to W\nu,\, Z\ell,\, H\ell$ and offering complementary probes in flavour physics and precision observables, including potential connections to the muon $(g-2)$ measurement and its ongoing theoretical interpretation.


\subsection{Dark matter and hidden sectors}

An unbroken $Z_2$ symmetry under which all SM fields are even ensures the stability of the lightest odd particle. Odd particles are then produced in pairs, or more generally in even numbers, in collisions of SM particles. A conserved dark charge can play a similar role. A dark matter particle may also be metastable, provided its lifetime is sufficiently long on cosmological scales.

\paragraph{Thermal WIMPs and relic scaling.}
In the thermal freeze-out scenario, dark matter particles $\chi$
are initially in chemical equilibrium with the primordial plasma.
As the Universe cools below $m_\chi$, their equilibrium density
becomes exponentially suppressed. For a self-conjugate species
annihilating in pairs, the number density obeys the Boltzmann equation
\begin{equation}
\frac{dn_\chi}{dt}+3H\,n_\chi
   = -\langle\sigma v\rangle\big(n_\chi^2-n_{\chi,\mathrm{eq}}^2\big),
\end{equation}
where $H$ is the Hubble expansion rate and $\langle\sigma v\rangle$
is the thermal average of the annihilation cross section times the
relative velocity. Freeze-out occurs when the annihilation rate per
particle falls below the expansion rate. For predominantly $s$-wave
annihilation in a radiation-dominated Universe, the approximate scaling is
\begin{equation}
\Omega_\chi h^2 \approx 
\frac{3\times10^{-27}\ \mathrm{cm}^3\mathrm{s}^{-1}}
     {\langle\sigma v\rangle},
\end{equation}
where $h$ is the Hubble constant in units of
$100~\mathrm{km}\,\mathrm{s}^{-1}\,\mathrm{Mpc}^{-1}$.
An annihilation rate coefficient of order
$10^{-26}~\mathrm{cm}^3\mathrm{s}^{-1}$, typical of some weakly
interacting particles, can thus account for the observed relic density.
This observation, often referred to as the \emph{WIMP miracle}, motivated
extensive searches at colliders and in direct and indirect detection
experiments~\cite{Jungman:1995df}.
Collider interpretations typically employ simplified, gauge-invariant mediator models to connect mono-$X$ and jets+MET signatures with non-collider constraints.

\paragraph{Minimal Consistent Dark Matter (MCDM).}
The Minimal Consistent Dark Matter (MCDM) framework provides a systematic classification of gauge-invariant, renormalisable WIMP models in which both the dark matter particle and its mediators form well-defined multiplets under the electroweak group $SU(2)_L \times U(1)_Y$, including the trivial singlet case~\cite{Belyaev:2022mc}.
For a fermionic dark matter candidate, the choice of the electroweak
representation fixes its gauge interactions and determines whether it
has charged partners. Additional mediators can open production and
annihilation channels. Specifying these interactions allows collider
limits, relic-density calculations and direct and indirect detection
constraints to be compared at the same point in parameter space.

\paragraph{Beyond-WIMP production.}
Not all dark sectors achieve the observed relic density through freeze-out.
Strongly interacting massive particles (SIMPs) obtain $\Omega_\chi$ from $3\to2$ annihilations within the dark sector, while feebly interacting massive particles (FIMPs) are produced by freeze-in via extremely small couplings, leading to long-lived or displaced signatures~\cite{Hochberg:2014dra,Hall:2009bx}.
Asymmetric dark matter relates the DM abundance to the baryon asymmetry~\cite{Zurek:2013wia}, and sterile neutrinos in the keV--GeV range link laboratory, astrophysical, and cosmological probes~\cite{Kusenko:2009up}.

\paragraph{Portals and hidden valleys.}
``Renormalisable portal'' operators connect the SM and dark sectors through the vector portal (kinetic mixing with a dark $U(1)_D$), \begin{equation} \mathcal{L}_{\mathrm{mix}}=-\frac{\epsilon}{2}\,F^{\mu\nu}F'_{\mu\nu}, \end{equation} the scalar (Higgs) portal, and the neutrino portal (Yukawa couplings to sterile states). Such mixings can also arise radiatively at loop level, as realised in models featuring fermionic portals to non-Abelian dark sectors~\cite{Belyaev:2022shr,Belyaev:2022zjx}. A ``hidden valley'' refers to a dark sector endowed with its own confining gauge dynamics, analogous to QCD but with much lower confinement scales. When long-lived dark hadrons decay at macroscopic distances, they can produce striking collider signatures---displaced vertices, emerging jets, or semi-visible jets---that motivate dedicated long-lived particle detectors such as FASER and MATHUSLA~\cite{Essig:2013lka,Alexander:2016aln,Battaglieri:2017aum,Curtin:2018mvb,Ariga:2018uku}.

\paragraph{Axions and axion-like particles (ALPs).}
The Peccei--Quinn mechanism resolves the strong-CP problem by promoting $\theta$ to a dynamical field; the resulting axion couples to gluons and photons through anomaly terms $a\,G\tilde G$ and $a\,F\tilde F$~\cite{Peccei:1977hh,Weinberg:1977ma,Wilczek:1977pj}.
More general axion-like particles (ALPs) can be heavier and couple to gluons, photons, or electroweak gauge bosons~\cite{Jaeckel:2010ni,Bauer:2017ris}.
For collider studies it is common to use a minimal effective Lagrangian that retains only the leading dimension-five operators relevant for production and decay, namely
\begin{equation}
\mathcal{L}_{\mathrm{ALP}}
= \tfrac{1}{2}(\partial_\mu a)^2 - \tfrac{1}{2}m_a^2 a^2
  + \frac{c_{GG}}{f_a}\,a\,G_{\mu\nu}\tilde{G}^{\mu\nu}
  - \frac{c_{\gamma\gamma}}{4f_a}\,a\,F_{\mu\nu}\tilde{F}^{\mu\nu},
\end{equation}
where $f_a$ is the ALP decay constant that suppresses the dimension-five operators and sets the overall interaction strength; smaller $c_i/f_a$ corresponds to more weakly coupled or longer-lived ALPs.
This Lagrangian captures the dominant collider signatures from gluon or photon fusion, including prompt diphoton resonances, dijets, displaced photons and invisible final states. The $Z\gamma$ channel requires an additional electroweak interaction.
At high masses, ALPs can mimic pseudoscalar Higgs bosons, and differential and angular analyses are needed to discriminate between these possibilities.

\medskip
\noindent
The broad parameter space spanned by hidden-sector models---from meV to multi-TeV masses and from gravitational to gauge-strength couplings---calls for complementary collider, astrophysical and cosmological searches.

\subsection{Geometric and unification frameworks}
\label{sec:theory_extra}

\paragraph{Large and warped extra dimensions.}
The Arkani-Hamed, Dimopoulos, Dvali (ADD) framework introduces $n$ large, flat extra dimensions of radius $R$, with only gravity propagating in the $(4+n)$-dimensional bulk and SM fields confined to a 4D brane~\cite{ArkaniHamed:1998rs}.
The 4D Planck mass relates to the $(4+n)$-D scale via
\begin{equation}
M_{\mathrm{Pl}}^2 \sim M_D^{2+n} R^n,
\end{equation}
allowing $M_D$ near the electroweak scale if $R$ is sufficiently large.
This scenario addresses the hierarchy between the electroweak and Planck scales by diluting gravity through the volume of the extra dimensions.
Observable signatures include mono-jet or mono-photon $+E_T^{\mathrm{miss}}$ events from graviton emission and contact-like distortions from virtual Kaluza-Klein (KK) exchange.

Warped Randall-Sundrum geometries,
\begin{equation}
ds^2 = e^{-2k|y|}\,\eta_{\mu\nu}dx^\mu dx^\nu - dy^2,
\end{equation}
where $y$ is the coordinate of the single extra dimension and $k$ is the AdS$_5$ curvature scale, generate an exponential hierarchy between the Planck and electroweak scales through the warp factor $e^{-2k|y|}$. The Higgs is localised near the IR (TeV) brane, while gravity is peaked near the UV brane, providing a geometric solution to the hierarchy problem.
For a pedagogical introduction to the RS metric and its physical interpretation, see for example~\cite{Kim:2004kp}.
They predict narrow KK gravitons or vectors appearing as resonances in $\ell^+\ell^-$, $\gamma\gamma$, and diboson spectra~\cite{Randall:1999ee}.

\paragraph{Grand unification and extended gauge sectors.}
\label{sec:theory_gut}
Grand Unified Theories (GUTs) embed $SU(3)_C\times SU(2)_L\times U(1)_Y$ into simple groups such as $SU(5)$ or $SO(10)$, explaining charge quantisation and often predicting proton decay with lifetime $\tau_p\sim M_X^4/(\alpha^2 m_p^5)$~\cite{Georgi:1974sy,Fritzsch:1974nn}.
$SO(10)$ naturally incorporates right-handed neutrinos in a single representation, linking seesaw scales to unification.
In the minimal supersymmetric $SU(5)$ model, improved gauge-coupling unification is achieved but proton-decay limits challenge the simplest implementations, motivating mechanisms that suppress coloured-Higgs exchange or raise the unification scale.
Low-energy remnants of unified or extended gauge structures include heavy neutral bosons $Z'$ with model-dependent couplings to quarks and leptons; dilepton, dijet, and $VH$ searches probe these interactions and their interference patterns~\cite{Langacker:2008yv}.
Scalar and vector leptoquarks arise in many GUT embeddings and provide collider targets correlated with flavour anomalies.

\subsection{Neutrino mass mechanisms}

\paragraph{Type-I, II, III seesaw.}
Small neutrino masses can arise from heavy states or higher-dimensional operators.
Type-I adds right-handed neutrinos $N_R$,
\begin{equation}
\mathcal{L}\supset -\overline{L}\,y_D\,\widetilde H N_R - \tfrac{1}{2}\overline{N_R^c}\,M_R N_R + \mathrm{h.c.},
\end{equation}
where $L$ and $H$ denote the SM lepton and Higgs doublets and $\widetilde H=i\sigma_2 H^*$.
With $\langle H^0\rangle=v/\sqrt{2}$ and $m_D=y_D v/\sqrt{2}$, one obtains
$m_\nu \simeq -m_D M_R^{-1}m_D^{T}$
after integrating out $N_R$~\cite{Minkowski:1977sc,Mohapatra:1979ia,GellMann:1980vs,Yanagida:1979as,Schechter:1980gr}.
Type-II introduces an $SU(2)_L$ scalar triplet $\Delta$ with hypercharge $Y=1$, whose small vacuum expectation value generates a mass term $m_\nu = y_\Delta v_\Delta$ directly at tree level.
The Type-II seesaw, based on such an $SU(2)_L$ triplet with an induced vev, was introduced in Refs.~\cite{Cheng:1980qt,Mohapatra:1980yp}.
Type-III instead adds fermionic $SU(2)_L$ triplets $\Sigma$ with hypercharge $Y=0$, generating $m_\nu$ analogously to Type-I once $\Sigma$ is integrated out.
The Type-III seesaw with fermion triplets was introduced in Refs.~\cite{Foot:1988aq,Ma:1998dn}.

Indirect probes include neutrinoless double-beta decay and charged-lepton flavour violation. The heavy states may also play a role in leptogenesis.
TeV-scale realisations can yield multilepton signatures, including same-sign dileptons plus jets from heavy Majorana neutrino decays.

\paragraph{Radiative and low-scale models.}
Radiative mechanisms, such as the scotogenic model, generate $m_\nu$ at loop level through dark-sector states, linking neutrino mass to dark matter stability and predicting additional scalar or fermion mediators accessible at colliders.
Left--right symmetric models extend the gauge group to $SU(2)_L\times SU(2)_R\times U(1)_{B-L}$, relating neutrino masses to the breaking of $SU(2)_R$ and introducing heavy right-handed gauge bosons $W_R$ that produce same-sign dileptons plus jets.

\section{New Physics Signatures, Search Strategies, and Collider Limits}
\label{sec:signatures}

A collider experiment constrains the rate and kinematic distributions of
events passing a given set of selection criteria. Translating this
information into a bound on the mass of a new particle requires a
prediction for its production cross section, its branching fractions
and the fraction of signal events accepted by the analysis.
We first discuss the observables which enter this comparison and then
illustrate their use in representative searches at the LHC. Unless
otherwise stated, the LHC limits refer to Run~2 at $\sqrt{s}=13$~TeV.

\subsection{From machines and detectors to observables}
\label{subsec:detectors_observables}

The Large Electron--Positron Collider (LEP) provided precision
measurements of the $Z$ and $W$ bosons at centre-of-mass energies
up to 209~GeV~\cite{ALEPH:2005ab,LEP:2003aa}. At the Tevatron,
proton--antiproton collisions at $\sqrt{s}=1.8$ and 1.96~TeV extended
the mass reach of direct searches~\cite{CDF:2009hvl,D0:2009tgc}.
The LHC has operated at proton--proton centre-of-mass energies from
7 to 13.6~TeV. In a hadron collision the energy available for the
hard interaction is $\sqrt{\hat s}=\sqrt{x_1x_2s}$, where $x_1$ and
$x_2$ are the momentum fractions carried by the colliding partons.
The rapid fall of the parton densities at large $x$ limits the
production rate of very massive particles.

For a specified decay channel, the expected number of selected signal
events is
\begin{equation}
N_{\mathrm{sig}}=\sigma_{\mathrm{prod}}\,\mathcal L_{\mathrm{int}}\,
\mathrm{BR}\,A\,\varepsilon ,
\end{equation}
where $\sigma_{\mathrm{prod}}$ denotes the production cross section,
$\mathcal L_{\mathrm{int}}$ the integrated luminosity, $\mathrm{BR}$ the
branching fraction, $A$ the acceptance and $\varepsilon$ the efficiency
for events within the acceptance. For instance, a production cross
section of 1~fb and an integrated luminosity of 140~fb$^{-1}$ give
140 events before decays and selection. For $\mathrm{BR}=0.1$ and
$A\varepsilon=0.25$, only 3.5 signal events are expected in the
selected sample.

The gain in sensitivity from increasing the luminosity or the beam
energy depends on which of these factors limits the search, as
discussed in Sec.~\ref{subsec:future_prospects}.

\paragraph{Detectors and observables.}
ATLAS and CMS share a layered design optimised for tracking, calorimetry, and muon identification~\cite{Aad:2008zzm,Chatrchyan:2008aa}.  
The silicon trackers reconstruct charged-particle trajectories and
vertices. Electromagnetic and hadronic calorimeters measure energy
deposits, and the outer spectrometers identify muons. The reconstructed
objects include isolated leptons and photons, jets and hadronically
decaying $\tau$ candidates. The missing transverse momentum
$\vec p_T^{\,\mathrm{miss}}$ is the negative vector sum of the
transverse momenta of the reconstructed particles. Its magnitude is
commonly denoted by $E_T^{\mathrm{miss}}$ (MET). Neutrinos, other
invisible particles and mismeasurement of visible momenta can all
give rise to non-zero MET.

Pile-up from additional proton--proton interactions is mitigated by vertex association, event-density subtraction and per-particle weighting methods such as PUPPI~\cite{Bertolini:2014bba}.
Trigger systems select events for recording at a rate of order a few kHz from a nominal bunch-crossing rate of 40~MHz~\cite{Khachatryan:2016bia}.
Jets are reconstructed from particle-flow objects using the anti-$k_T$ algorithm~\cite{Cacciari:2008gp,Cacciari:2011ma}, which clusters nearby particles into collimated sprays representing the energy flow of the initiating quark or gluon.  

$b$-tagging algorithms identify jets originating from $b$ quarks through displaced secondary vertices and tracks with significant impact parameters arising from the long $b$-hadron lifetime.  
Calibration procedures use control samples such as $t\bar t$ and multijet events to determine efficiencies and mistag rates across transverse-momentum and pseudorapidity ranges~\cite{ATL-PHYS-PUB-2017-013,CMS:2017wtu}.

Invariant-mass reconstruction of dijet, dilepton, or multilepton systems underpins resonance searches for heavy states such as $Z'$, $W'$, or additional scalars.  
Global observables including $H_T$ (the scalar sum of jet $p_T$), $m_{\mathrm{eff}}$ (the scalar sum of the selected object transverse momenta and $E_T^{\mathrm{miss}}$), and transverse-mass variables $m_T$ and $m_{T2}$ enhance discrimination in final states with missing energy.  
Jet-substructure observables such as $N$-subjettiness and energy-correlation functions~\cite{Larkoski:2017jix} further distinguish boosted objects (top quarks, $W/Z/H$ bosons) from QCD backgrounds.

\subsection{Dark matter at colliders: mono-X, electroweak multiplets, and dark sectors}
\label{subsec:dm}
\paragraph{Mono-object signatures.}
Dark matter particles produced in pairs may escape the detector
without leaving a trace. If the pair recoils against a high-$p_T$
jet, photon or weak gauge boson, its production can be probed by
searching for an excess of events with large missing transverse momentum.
Such searches are collectively referred to as mono-$X$ searches.
These searches are typically formulated in terms of simplified models with mediators linking the SM and DM sectors, enabling consistent comparison with non-collider limits~\cite{Abercrombie:2015wmb,Arcadi:2017kky}.

\begin{figure*}[htbp]
\centering
\begin{minipage}[t]{0.44\textwidth}
  \centering
  \raisebox{0.5\height}{\includegraphics[width=0.8\linewidth]{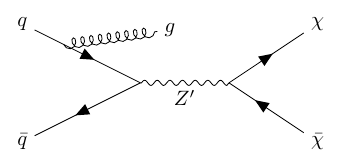}}
  \\
  {(a)}
\end{minipage}
\begin{minipage}[t]{0.55\textwidth}
  \centering
  \includegraphics[width=\linewidth]{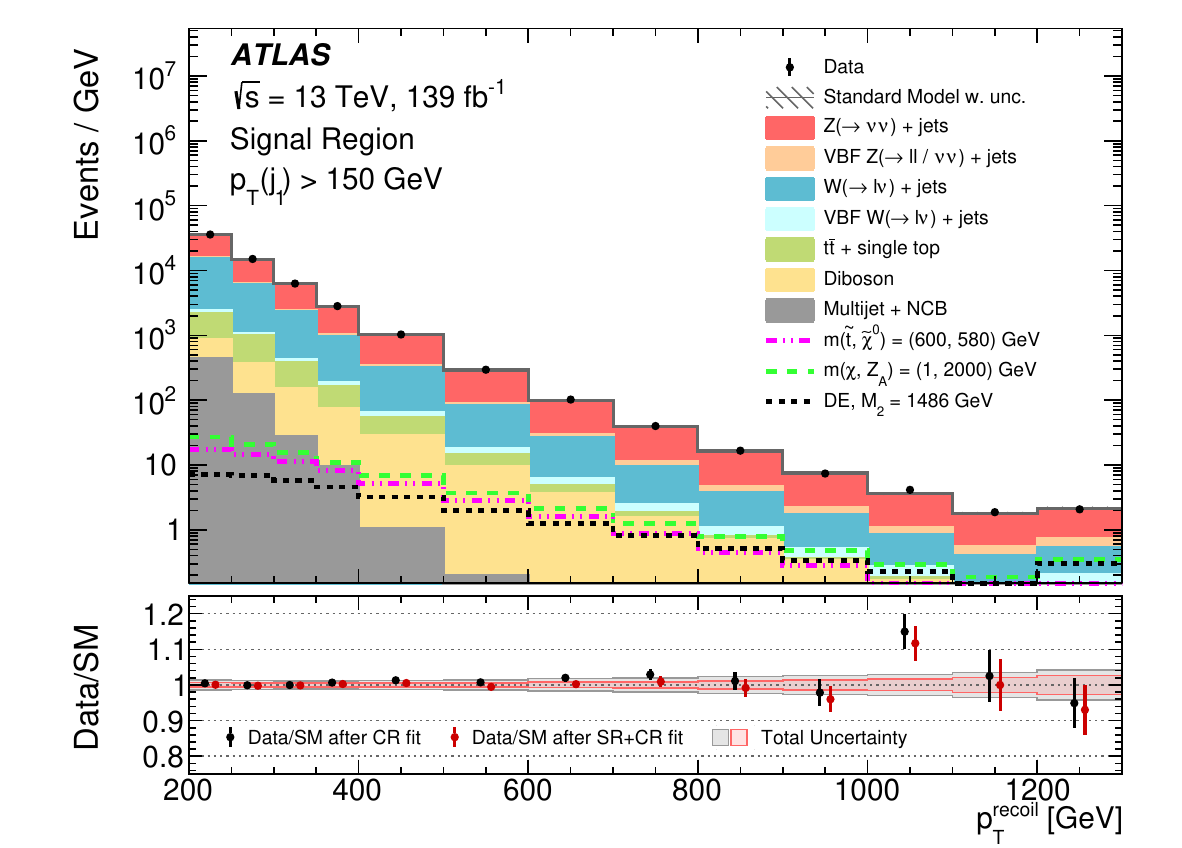}
  \\
  {(b)}
\end{minipage}
\caption{Panel (a): Representative Feynman diagram for the $q\bar{q} \to Z' \to \chi\bar{\chi}$ process with an initial-state radiated gluon, yielding a mono-jet signature from an ISR-driven mechanism where an invisible $\chi\bar\chi$ DM pair recoils against a jet. 
Panel (b): Steeply falling $E_T^{\rm miss}$ distribution used to extract sensitivity in data-driven ATLAS analyses (reproduced from~\cite{ATLAS:2021kxv}, Fig.~4).}
\label{fig:dm_pair}
\end{figure*}

In a monojet search the leading jet usually originates from initial-state
radiation (ISR). The irreducible background is $Z(\nu\bar\nu)+$jets.
Events with a leptonically decaying $W$ boson also contribute when
the charged lepton is missed. Samples of events with one or two
identified leptons or a photon constrain these backgrounds, in
particular in the high-$E_T^{\rm miss}$ tail.
Figure~\ref{fig:dm_pair}(a) shows a representative Feynman diagram for $q\bar q \to Z' \to \chi\bar{\chi}$ with an ISR jet, while Panel (b) displays a typical high-MET distribution from ATLAS Run~2 analyses~\cite{ATLAS:2021kxv}. 
For a spin-1 mediator with quark coupling $g_q=0.25$ and DM coupling $g_\chi=1$, CMS excludes mediator masses up to 1.95~TeV for light Dirac DM~\cite{CMS:2021far}.
In mono-photon and mono-$Z$ searches the recoil object can also originate from ISR~\cite{Carpenter:2012rg,Bell:2012rg}.
Higgs radiation from light initial-state quarks is suppressed by their small Yukawa couplings. Mono-Higgs production can therefore probe the interaction of the Higgs boson with the mediator or the dark sector more directly~\cite{Carpenter:2013xra}.

\paragraph{Electroweak multiplets.}
When the dark sector forms electroweak multiplets -- for example pure higgsinos,
winos, or inert-doublet scalars -- small mass splittings
between charged and neutral components lead to compressed spectra with soft
decay products.

Examples include the supersymmetric $\tilde\chi^\pm \to W^{(*)}\tilde\chi^0$ and the inert-doublet $A^0 \to Z^{(*)}H^0$ cascades~\cite{Belyaev:2016lok}, which illustrate how different electroweak representations generate similar collider signatures. 

For large splittings, leptonic decays of on-shell $W$ or $Z$ bosons give multilepton + MET signatures. In the compressed regime ($\Delta m\lesssim10$~GeV) the leptons may be too soft to trigger the event. A hard ISR jet can provide the trigger, allowing a search for soft leptons in the recoiling system. If the charged state is sufficiently long-lived, disappearing-track searches provide an alternative~\cite{ATLAS:2017oal}.

In a nearly pure wino multiplet, the loop-induced charged--neutral mass splitting is slightly larger than the charged-pion mass. The pion from $\chi^\pm\to\chi^0\pi^\pm$ is often too soft to reconstruct. If the chargino traverses several tracking layers before decaying, the result is a disappearing track.

\begin{figure*}[htbp]
\centering
\begin{minipage}[t]{0.47\textwidth}
\centering\vspace{0pt}
\includegraphics[width=\linewidth]{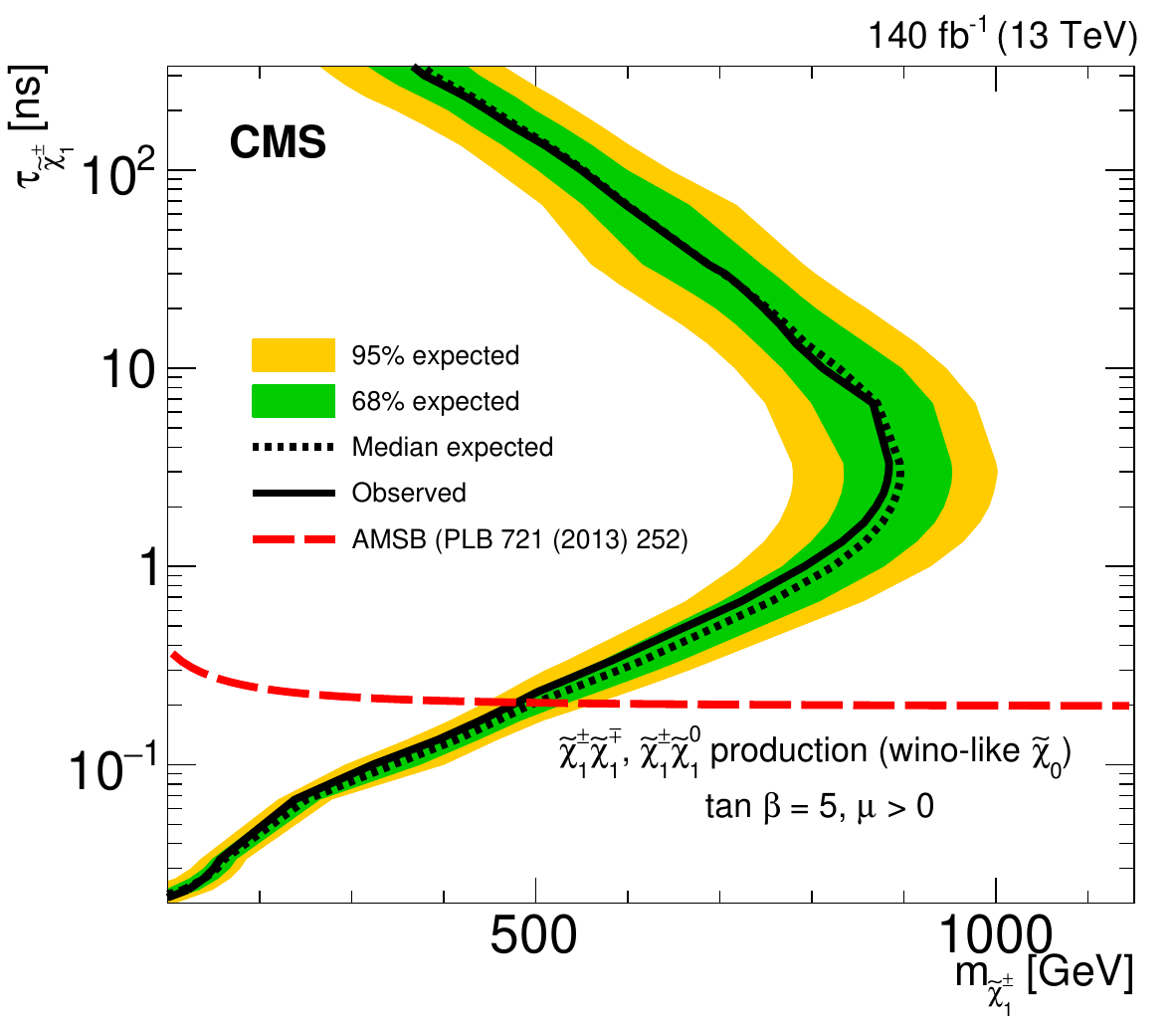}
\caption{CMS disappearing-track limits on wino-like charginos, reproduced from Fig.~2 of Ref.~\cite{CMS:2020atg}.}
\label{fig:dt_chargino}
\end{minipage}\hfill
\begin{minipage}[t]{0.48\textwidth}
\centering\vspace{0pt}
\includegraphics[width=\linewidth]{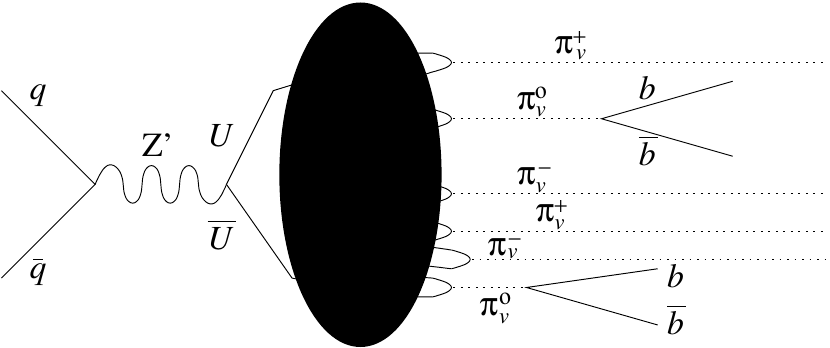}
\caption{Typical hidden-sector dark-shower topology: a dark-sector parton
shower produces long-lived dark mesons which decay back to Standard Model
fermions at displaced locations. Reproduced from Fig.~4 of Strassler--Zurek
\cite{Strassler:2006im}.}
\label{fig:hidden_valley}
\end{minipage}
\end{figure*}

In the inert two-Higgs-doublet model (IDM)~\cite{Deshpande:1977rw}, the additional
scalar doublet can be written as
$\Phi_2 = (H^+, (H^0 + iA^0)/\sqrt{2})$, where $H^0$ is typically the dark-matter
candidate and $A^0$ and $H^\pm$ are its CP-odd and charged partners.
These states form an electroweak multiplet whose mass splittings control whether the phenomenology is
compressed (soft visible activity) or resolved in multilepton + MET searches.


ATLAS excludes wino-like and higgsino-like charginos up to 660 and 210~GeV, respectively, at the predicted lifetimes~\cite{ATLAS:2022rme}.
The CMS wino limits in Fig.~\ref{fig:dt_chargino} illustrate the dependence on lifetime. The excluded mass reaches 474~GeV at 0.2~ns and 884~GeV at 3~ns. For higgsinos, CMS reports limits of 175~GeV at 0.05~ns and 750~GeV at 3~ns~\cite{CMS:2020atg}.

\paragraph{Hidden sectors and long-lived phenomena.}

Dark sectors coupled via weak portals -- vector, scalar, or neutrino -- can give rise to displaced vertices, emerging jets, or semi-visible jets when dark showers contain long-lived or stable hadrons~\cite{Strassler:2006im,Cohen:2015toa,Battaglieri:2017aum}. 
Long-lived particles (LLPs) are states whose lifetimes allow them to propagate macroscopic distances -- from millimetres up to many metres -- before decaying. Such delayed decays lead to characteristic signatures including displaced vertices, disappearing tracks, delayed photons, or jets with spatially unusual activity.
An emerging jet arises when most of the dark-sector shower is invisible at production and only becomes visible after long-lived dark mesons decay back to SM particles within the tracker. Instead of a prompt jet with tracks from the primary vertex, one observes a jet whose activity ``switches on'' gradually, producing multiple displaced tracks at increasing radii.
More generally, a heavy mediator can initiate a dark-sector parton shower whose long-lived hadrons propagate macroscopic distances before decaying, producing a mixture of displaced vertices and partially emerging jets.
Figure~\ref{fig:hidden_valley} illustrates a representative hidden-valley topology in which several dark hadrons decay at different radii, generating spatially distributed displaced activity.

ATLAS has searched for displaced hadronic jets in the calorimeter~\cite{ATLAS:2022izx}, while CMS has used a dedicated high-rate data stream to search for displaced dimuons~\cite{CMS:2021sch}. The two analyses probe different decay modes and regions of the detector.
The far-forward detector FASER and the proposed surface detector MATHUSLA extend reach to much longer lifetimes~\cite{Ariga:2018uku,Curtin:2018mvb}. 
Complementary low-energy experiments (BaBar, NA64, Belle~II) explore light dark photons and related mediators in the MeV -- GeV domain, providing orthogonal sensitivity to weakly coupled dark sectors~\cite{BaBar:2014zli,NA64:2019imj}.

\subsection{Extended Higgs sectors and scalar cascades}
\label{subsec:scalars}

The observation of a 125~GeV Higgs boson leaves open the possibility
of additional scalar states. Depending on the spectrum and couplings,
the first indication of an extended Higgs sector could be a new
resonance, an exotic decay of the observed Higgs boson or a deviation
of one of its couplings from the SM prediction~\cite{Branco:2011iw,Keus:2014jha}.

\paragraph{Search channels and production.}
At hadron colliders, extra scalars are produced predominantly via gluon fusion, $b$-associated production, or vector-boson fusion. Scalars can also be radiated off heavy quarks such as the top quark.  

\begin{figure*}[htb]
\begin{minipage}[t]{0.44\textwidth}
\includegraphics[width=\linewidth]{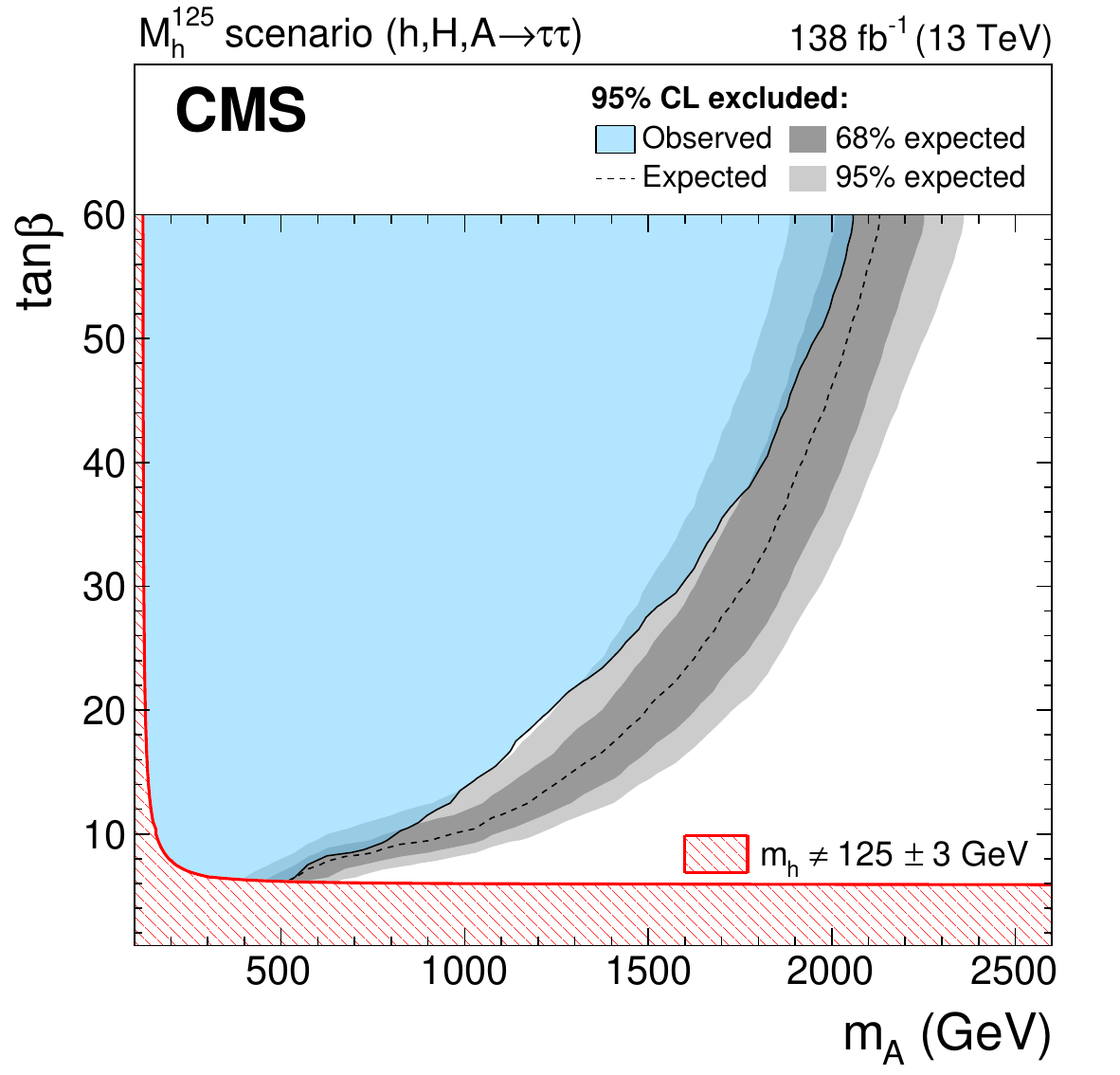}
\caption{Representative $(m_A,\tan\beta)$ limits from the CMS $h,H,A \to \tau\tau$ analysis. Reproduced from Fig.~13 of~\cite{CMS:2022goy}. }
\label{fig:scalar_limits}
\end{minipage}
\hfill
\begin{minipage}[t]{0.5\textwidth}
\includegraphics[width=\linewidth,trim=0cm 0cm 1.3cm 0cm,clip]{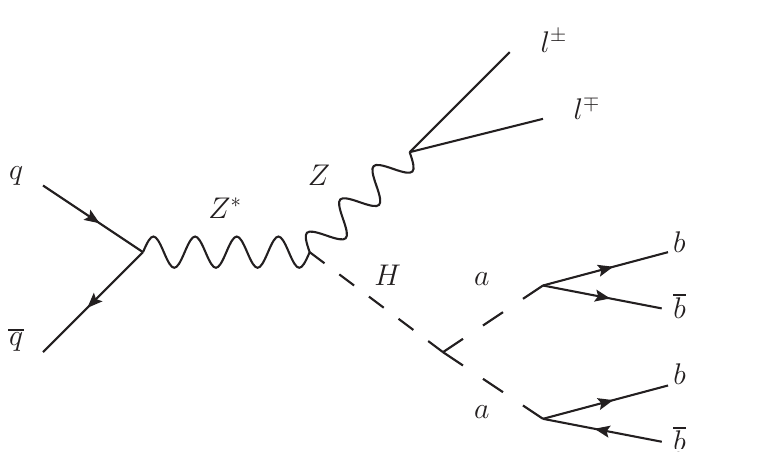}
\caption{Representative tree-level Feynman diagram for the 
$pp\to ZH$ production process with subsequent 
$Z\to\ell\ell$ and $H\to aa\to (b\bar b)(b\bar b)$ decays. Reproduced from Fig.~1 of ATLAS~\cite{ATLAS:2020ahi}.}
\label{fig:scalar_cascade}
\end{minipage}
\end{figure*}

In models with enhanced top--scalar couplings, associated production with top quarks can noticeably contribute and is included in experimental combinations.  
Decays into $\tau^+\tau^-$, $b\bar b$, $t\bar t$, $ZZ$, $WW$, or lighter scalars such as $H\to aa\to 4b$ define complementary search regimes.  
In type-II 2HDM and MSSM benchmarks, the $(m_A,\tan\beta)$ plane summarises the interplay between production and decay rates: large $\tan\beta$ enhances couplings to down-type fermions, favouring $\tau\tau$ and $b\bar b$ channels, while small $\tan\beta$ favours decays to top quarks above threshold.  
In the $M_h^{125}$ and $M_{h,\mathrm{EFT}}^{125}$ MSSM benchmarks, the CMS $\tau\tau$ search excludes additional neutral Higgs bosons below 350~GeV, with stronger limits in parts of the $(m_A,\tan\beta)$ plane~\cite{CMS:2022goy}.
Figure~\ref{fig:scalar_limits} shows the complete 138\,fb$^{-1}$ CMS $(m_A,\tan\beta)$ interpretation from the $h,H,A\to\tau\tau$ channel~\cite{CMS:2022goy}.

\paragraph{Exotic and cascade decays.}
Many extended Higgs models predict decays among scalars, such as $H\to aa$ or $H\to ZA$, giving multi-boson or multi-fermion final states. Here $a$ denotes a light (often singlet-like) pseudoscalar, while $A$ denotes the heavier CP-odd state familiar from models with two Higgs doublets.  
Figure~\ref{fig:scalar_cascade} shows the associated production process $pp\to ZH$, with $Z\to\ell^+\ell^-$ and $H\to aa\to 4b$. When $m_a\ll m_H$, each $b\bar b$ pair can be sufficiently collimated to form a single jet.
For a 125~GeV parent, two on-shell daughters of equal mass require $m_a<62.5$~GeV. The relative sensitivities of the $4b$, $4\tau$ and $2b2\tau$ channels depend on the branching fractions of $a$ and on how well its decay products can be resolved.
Complementary global Higgs-coupling analyses constrain singlet-like admixtures through signal-strength and differential-distribution fits~\cite{CMS:2022dwd}.  
In a model with one additional real singlet, the interpretation of a signal-strength limit as a bound on $|\sin\theta|$ depends on whether new Higgs decay channels are open.
%

%
%

\subsection{Supersymmetry: MET, heavy flavour, electroweakinos, and long-lived tracks}
\label{subsec:susy}

Supersymmetry (SUSY) remains one of the most comprehensive frameworks for stabilising the electroweak scale and unifying couplings at high energies~\cite{Nilles:1983ge,Martin:1997ns}.
It predicts a superpartner for every SM particle, differing by half a unit of spin, and introduces a second Higgs doublet leading to five physical Higgs bosons.
With conserved $R$-parity, superpartners are pair-produced and decay to the lightest supersymmetric particle (LSP), typically a neutralino, which provides a well-motivated WIMP dark matter candidate~\cite{Bertone:2004pz}.
At colliders, SUSY manifests through large missing transverse energy (MET), multi-jet and multi-lepton final states, and possibly displaced or long-lived signatures.

\begin{figure*}[htb]
\begin{minipage}[t]{0.49\textwidth}
\includegraphics[width=0.99\linewidth]{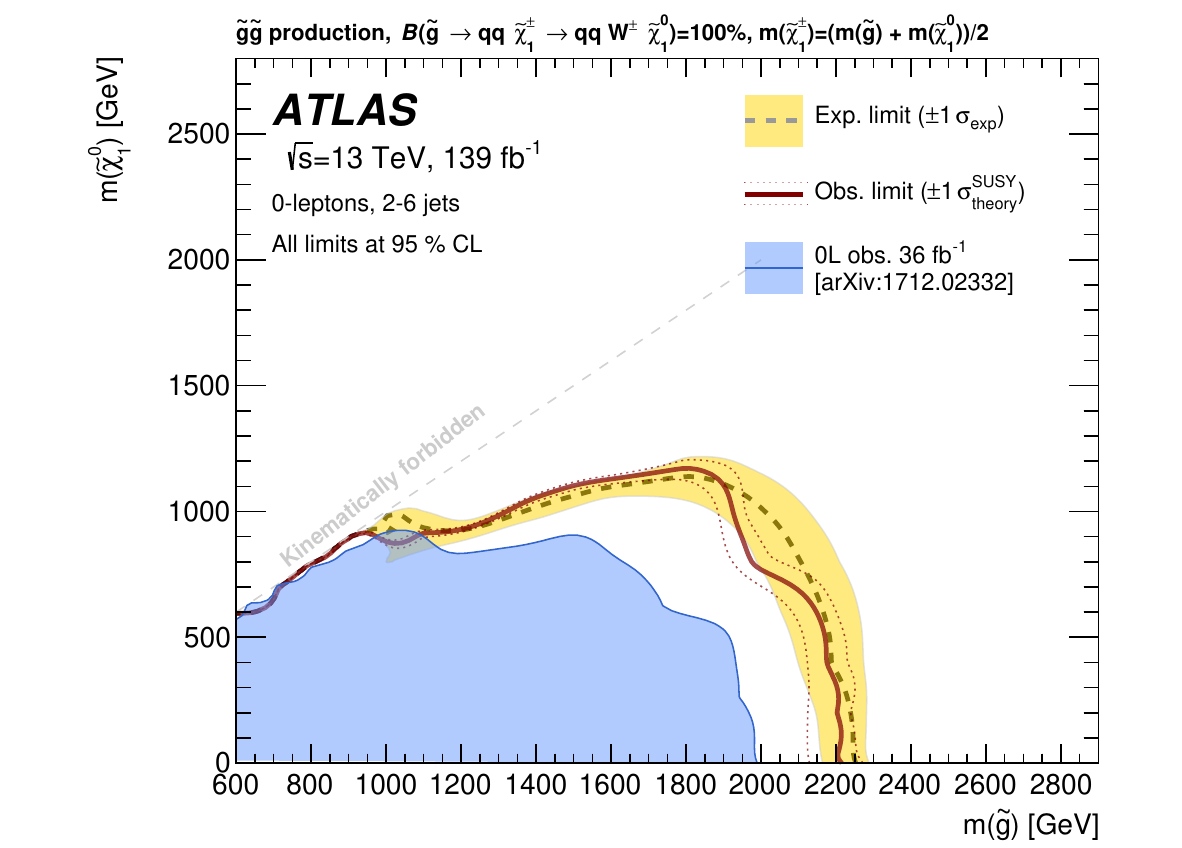}
\caption{Run~2 ATLAS jets+MET exclusion limits on gluino pair production with a chargino in each decay chain in the $(m_{\tilde g},m_{\tilde\chi_1^0})$ plane, reproduced from Fig.~16(a) of Ref.~\cite{ATLAS:2020syg}.}
\label{fig:susy_strong}
\end{minipage}
\hfill
\begin{minipage}[t]{0.49\textwidth}
\includegraphics[width=0.99\linewidth]{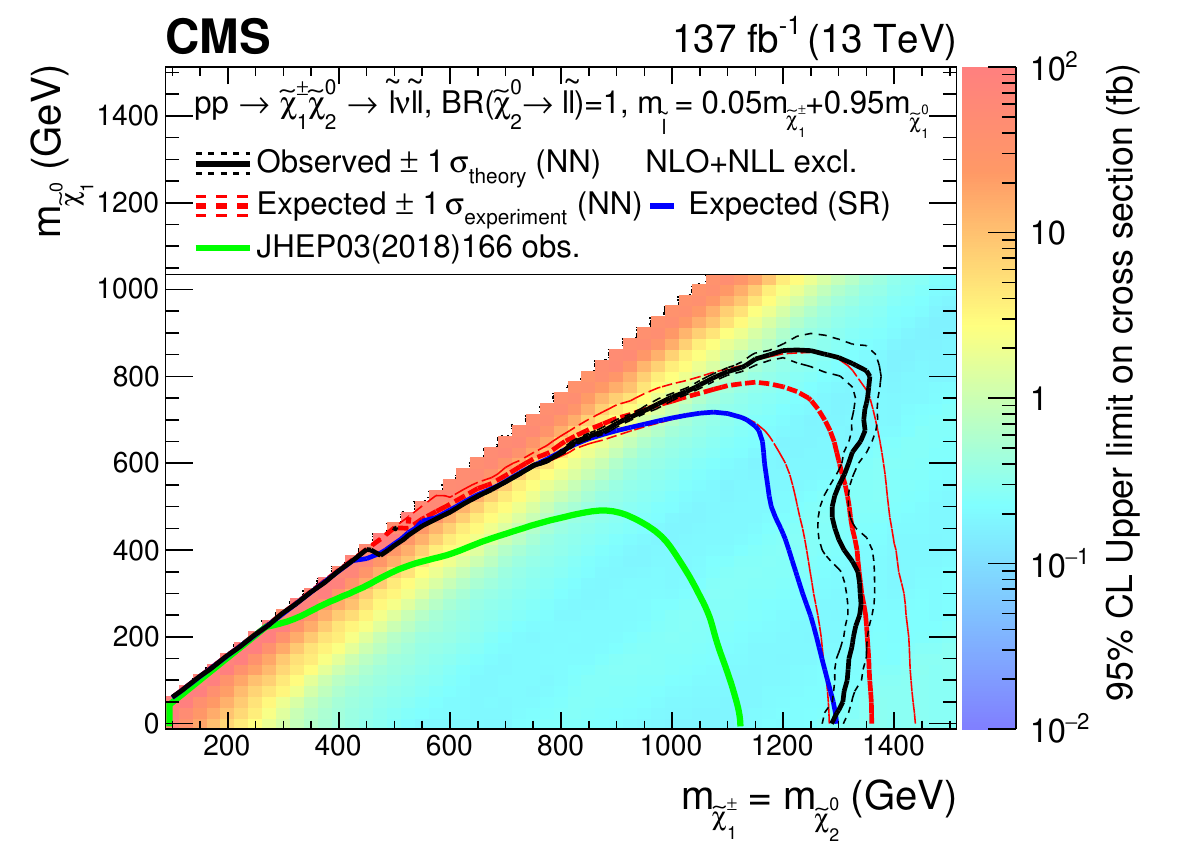}
\caption{CMS electroweakino exclusion limits in multilepton final states, shown in the $(m_{\tilde\chi_1^\pm},m_{\tilde\chi_1^0})$ plane, reproduced from Fig.~16(a) of Ref.~\cite{CMS:2021cox}.}
\label{fig:susy_ewkino}
\end{minipage}
\end{figure*}

\paragraph{Strong and electroweak production.}
Gluino and squark pair production can yield inclusive jets+MET final states.
For a massless LSP, ATLAS excludes gluinos below 2.30~TeV and mass-degenerate first- and second-generation squarks below 1.85~TeV in separate simplified models with direct decays~\cite{ATLAS:2020syg}.
Figure~\ref{fig:susy_strong} shows the corresponding analysis for a one-step gluino decay via a chargino. The decay chains may be considerably longer in non-minimal supersymmetric models, with important consequences for the lepton multiplicity and the missing transverse momentum. Gluino decays in $E_6$-inspired models provide an example~\cite{1211.1962,1203.2495}.
Electroweak production of charginos and neutralinos is probed through trilepton and on-$Z$ dilepton final states; the $\tilde\chi_1^\pm\tilde\chi_2^0$ associated production mode followed by decays $\tilde\chi_1^\pm\to W^{(*)}\tilde\chi_1^0$ and $\tilde\chi_2^0\to Z^{(*)}/h^{(*)}\tilde\chi_1^0$ leads to clean leptonic topologies.
Run~2 limits reach $\tilde\chi_1^\pm,\tilde\chi_2^0$ masses from 300~GeV up to 1.45~TeV, depending on the decay pattern~\cite{CMS:2021cox}.
These limits refer to simplified models. They become weaker when the assumptions on the composition and branching fractions are relaxed, as in the ATLAS scan of the phenomenological MSSM~\cite{ATLAS:2024eweak}.

Figure~\ref{fig:susy_ewkino} shows the CMS result for flavour-democratic slepton-mediated decays of $\tilde\chi_1^\pm\tilde\chi_2^0$ in 137~fb$^{-1}$ of Run~2 data~\cite{CMS:2021cox}. Here $m_{\tilde\ell}=0.05\,m_{\tilde\chi_1^\pm}+0.95\,m_{\tilde\chi_1^0}$, so the lepton from the final slepton decay can be soft even for a sizeable chargino--LSP mass difference.

\paragraph{Compressed and long-lived spectra.}
When mass splittings are small, decay products are soft and standard triggers lose efficiency.
Dedicated soft-lepton and disappearing-track analyses recover acceptance in this regime~\cite{ATLAS:2017oal,ATLAS:2022rme}.
The dependence on the chargino lifetime is illustrated in
Fig.~\ref{fig:dt_chargino}. The corresponding wino and higgsino
limits are discussed in Sec.~\ref{subsec:dm}~\cite{CMS:2020atg,ATLAS:2022rme}.
Long-lived gluinos or squarks can form $R$-hadrons, with mass limits that depend on their lifetime and interactions in matter~\cite{ATLAS:IonisationRun2}.
Such analyses rely on specialised reconstruction of non-pointing tracks and anomalous ionisation, extending collider reach into otherwise invisible regions of SUSY parameter space.

\subsection{Heavy vectors: \texorpdfstring{$Z'$}{Z'}, \texorpdfstring{$W'$}{W'}, and composite resonances}
\label{subsec:zprime}

Many extensions of the Standard Model predict additional neutral or charged spin-1 bosons. Grand-unified theories and left--right symmetric models introduce extra gauge groups such as $U(1)^{\prime}$ or $SU(2)_{R}$, leading to $Z^{\prime}$ and $W^{\prime}$ states~\cite{Langacker:2008yv,Leike:1998wr}. In composite-Higgs or strongly coupled scenarios, vector resonances arise as bound states of new constituents~\cite{Contino:2010rs,DeCurtis:2012}. These particles can couple to quarks, leptons, or bosons, producing narrow or broad peaks in invariant-mass distributions or boosted diboson systems.

\begin{figure*}[htb]
\begin{minipage}[t]{0.48\textwidth}
\includegraphics[width=0.96\linewidth]{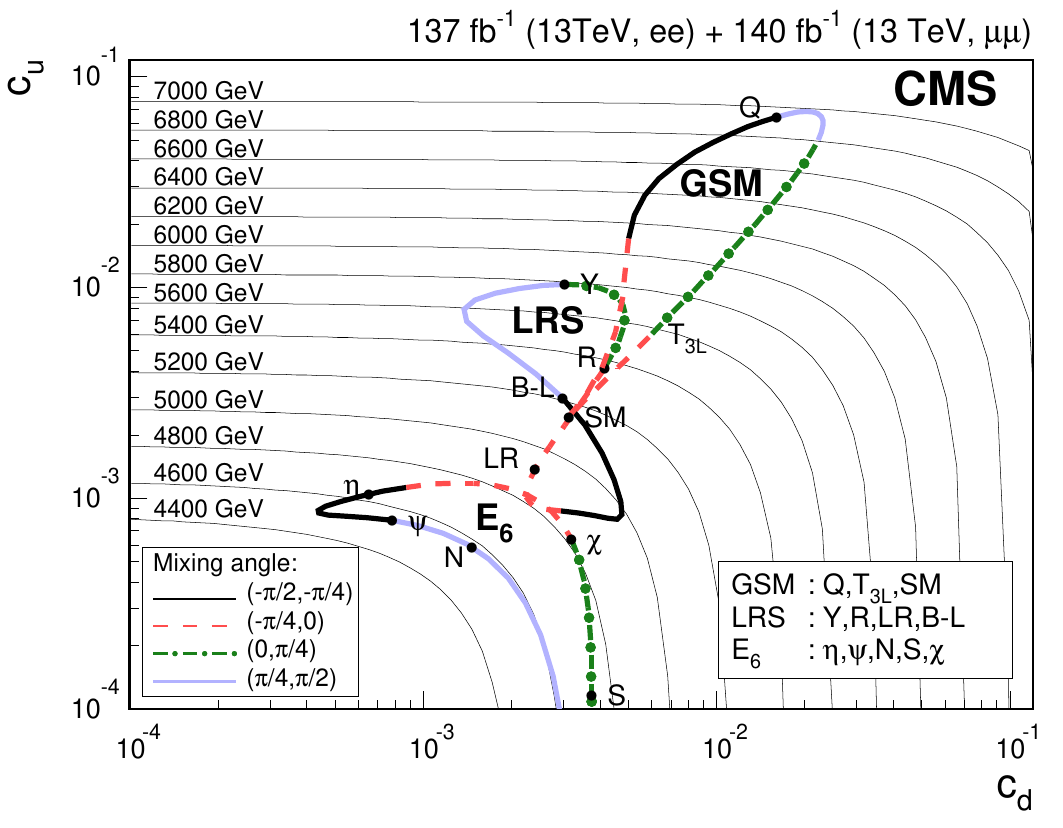}
\caption{Mapping dilepton constraints onto the $(c_u,c_d)$ quark-coupling plane for representative $Z^{\prime}$ models 
(SSM, LR, and $E_6$ benchmark rays). 
Figure reproduced from Fig.~6 of the CMS analysis~\cite{CMS:2021ctt}.}
\label{fig:zprime_couplings}
\end{minipage}
\hfill
\begin{minipage}[t]{0.49\textwidth}
\includegraphics[width=0.96\linewidth]{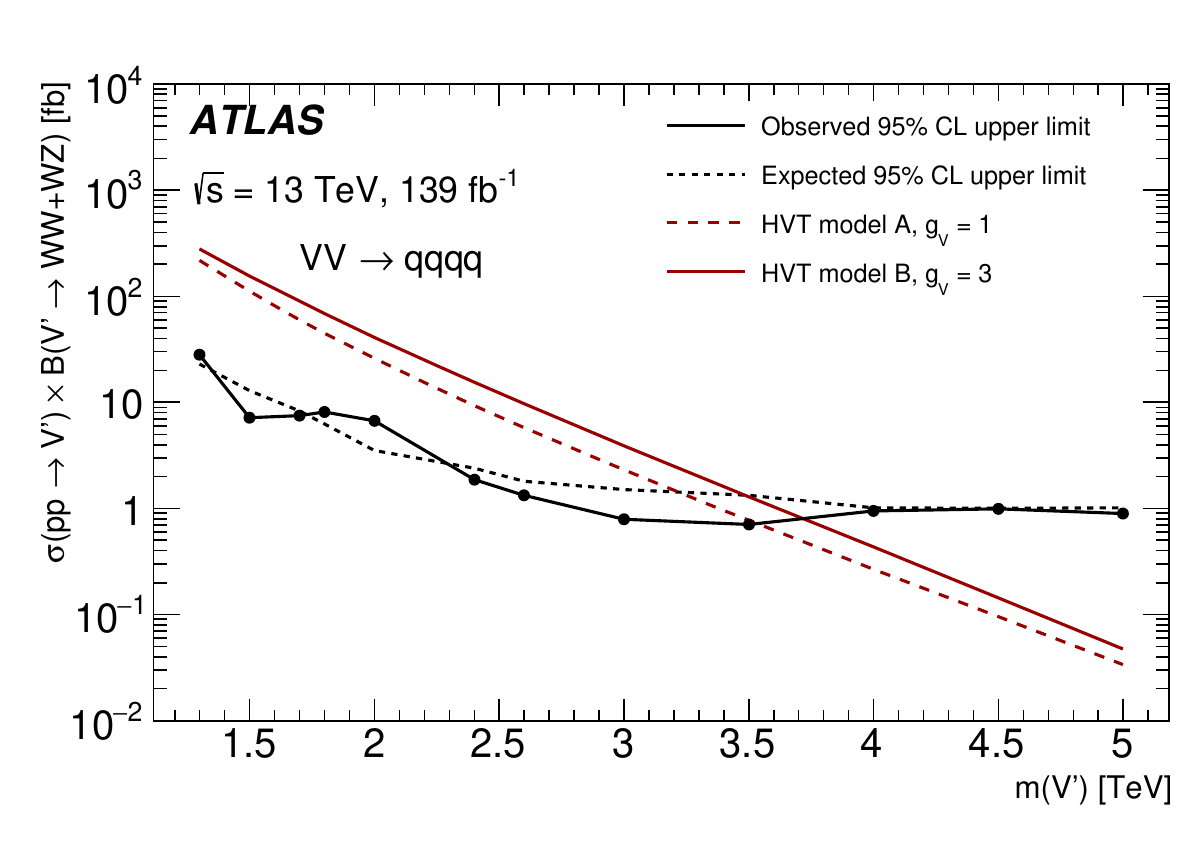}
\caption{Boosted diboson ($VV$) resonance limits from the ATLAS Run~2 analysis, 
showing the 95\% CL upper limits on the cross section times branching fraction in the fully hadronic channel. 
Figure reproduced from Fig.~9(a) of Ref.~\cite{ATLAS:2019nat}.}
\label{fig:zprime_diboson}
\end{minipage}
\end{figure*}

\paragraph{Dilepton and lepton+neutrino channels.}
Dilepton resonances are particularly well suited to searches for
$pp\to Z'\to\ell^+\ell^-$. In the narrow-width approximation, the
coefficients $c_u$ and $c_d$ combine the squared couplings to up-
and down-type quarks, respectively, with the branching fraction to
leptons~\cite{Accomando:2010fz,CMS:2021ctt}. Figure~\ref{fig:zprime_couplings}
shows how the same cross-section limit constrains several models
in this plane. For a sequential Standard Model (SSM) $Z'$, the
CMS lower mass limit is 5.15~TeV~\cite{CMS:2021ctt,ATLAS:2019erb}.
In $W'\to\ell\nu$ decays the longitudinal momentum of the neutrino
is unknown. The search therefore exploits the Jacobian edge of the
transverse-mass distribution. The CMS lower limit on the SSM $W'$
mass is 5.7~TeV~\cite{CMS:LeptonMET,ATLAS:2019lsy}.

\paragraph{Bosonic and composite decays.}
If the new vectors couple preferentially to bosons or are part of a composite spectrum, diboson ($VV$) and vector--Higgs ($VH$) decays dominate. Such decays yield two large-radius jets reconstructed as boosted $W$, $Z$, or $H$ candidates via substructure taggers. Searches using these observables exclude generic heavy vectors up to 3--4~TeV for moderate widths~\cite{ATLAS:2019nat,ATLAS:2022enb}. Angular correlations and polarisation variables help separate longitudinal from transverse final states, providing clues to the underlying dynamics. The boosted-diboson regime typical of composite vectors is illustrated in Fig.~\ref{fig:zprime_diboson}.
%

\subsection{Vector-like quarks and leptons}
\label{subsec:vlq}

Vector-like fermions (VLFs) are predicted in many frameworks that extend the SM, notably composite-Higgs models, extra-dimensional theories, and some grand-unified embeddings~\cite{Aguilar-Saavedra:2013qpa,DeSimone:2012fs,Belyaev:2021zgq}.
Unlike chiral SM fermions, their left- and right-handed components transform identically under $SU(2)_L \times U(1)_Y$, so they can acquire Dirac masses from gauge-invariant terms that do not rely on electroweak symmetry breaking.
Mixing with SM fermions can modify their electroweak couplings. In composite Higgs models, vector-like top partners also contribute to the Higgs potential.

\paragraph{Production and decay modes.}
At hadron colliders, vector-like quarks (VLQs) are primarily pair-produced through QCD interactions, with a cross section that depends only on their mass.
Single production through electroweak processes, which is controlled by the mixing with the SM quarks, becomes increasingly important at higher masses.
The key signatures stem from the three dominant decay channels of the top partner $T$: $T \to Wb$, $T \to Zt$, and $T \to Ht$ (and, analogously, for $B$ partners, $B \to Wt$, $B \to Zb$, and $B \to Hb$).
These final states give rise to multilepton, lepton+jets, and fully hadronic topologies with large-$R$ jets and boosted objects~\cite{ATLAS:VLQcomb,CMS:2022fck}.
Dedicated searches reconstruct hadronic $W$, $Z$, or $H$ candidates within large-radius jets and combine multiple categories in global fits.

\begin{figure*}[htb]
\begin{minipage}[t]{0.53\textwidth}
\includegraphics[width=\linewidth]{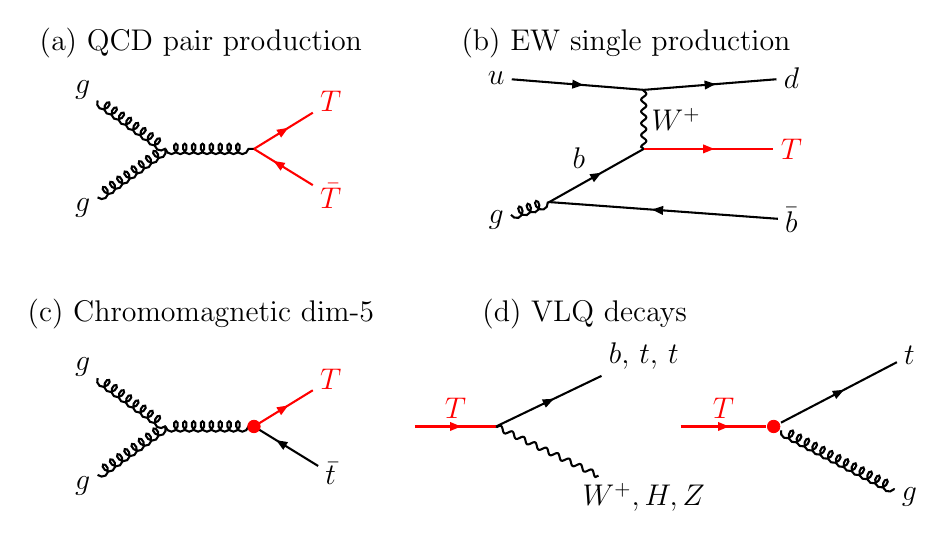}
\caption{Representative production and decay diagrams for vector-like top partners $T$: 
(a) QCD pair production; 
(b) single electroweak production; 
(c) single QCD production via a chromomagnetic dimension-5 operator; 
(d) dominant decays $T\to Wb$, $T\to Zt$, $T\to Ht$, and the decay $T\to tg$ via the chromomagnetic operator.}
\label{fig:vlq_prod}
\end{minipage}
\hfill
\begin{minipage}[t]{0.44\textwidth}
\includegraphics[width=\linewidth]{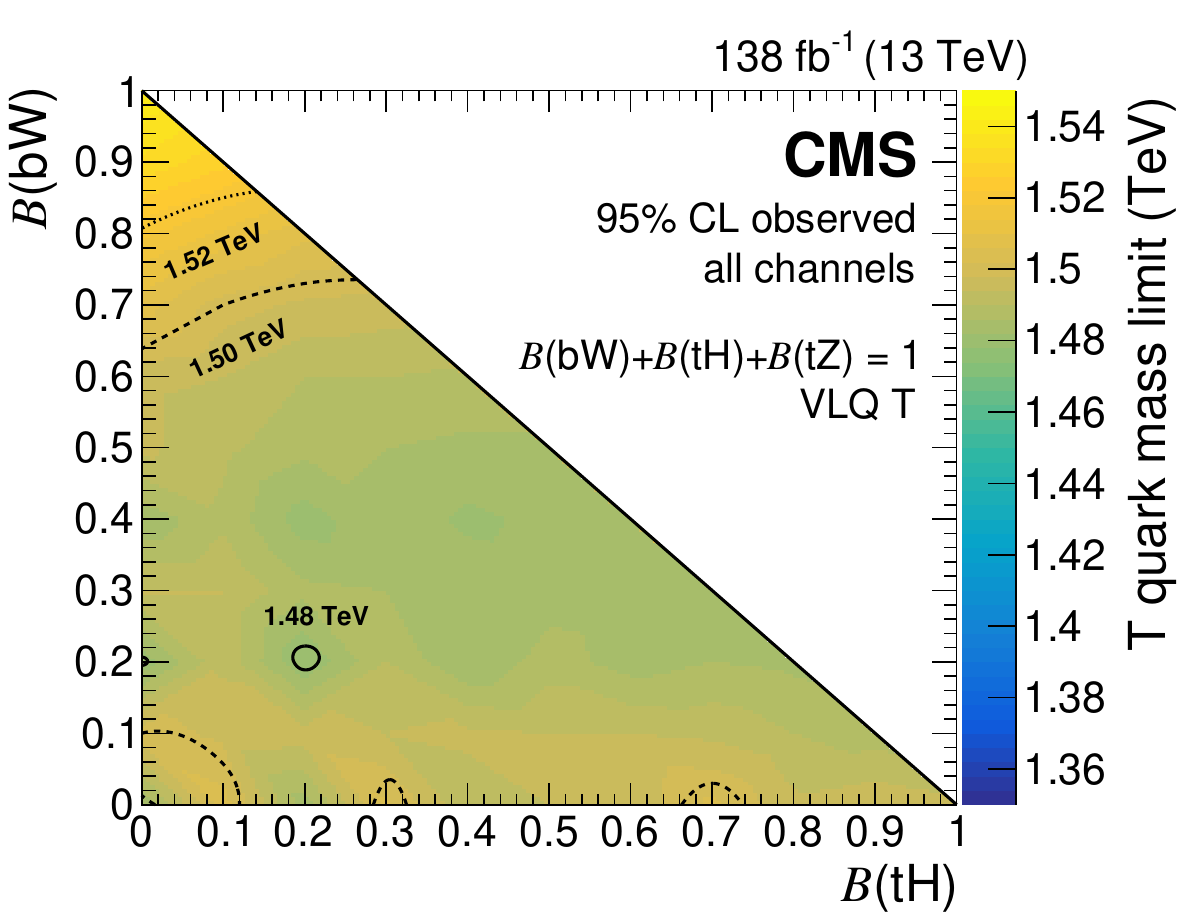}
\caption{Example of full Run~2 limits on vector-like $T$ quarks. 
The panel shows the observed 95\%~CL exclusion contour in the 
$\mathrm{BR}(T\to bW)$--$\mathrm{BR}(T\to tH)$ plane from the CMS full Run~2 analysis 
(CMS--B2G--20--011). Reproduced from Fig.~10(b) of Ref.~\cite{CMS:2022fck}. 
ATLAS limits of comparable sensitivity are discussed in the text.}
\label{fig:vlq_limits}
\end{minipage}
\end{figure*}

Representative topologies are shown in Fig.~\ref{fig:vlq_prod}. 
Panel~(a) illustrates QCD pair production $gg\to T\bar T$, whose rate depends only on the VLQ mass. 
Panel~(b) shows single electroweak production, e.g. $qb\to T q'$ via a $W$ boson, controlled by the mixing between $T$ and SM quarks. 
Panel~(c) displays single production through a chromomagnetic dimension-5 operator, generating channels such as $gg\to T\bar t$~\cite{Belyaev:2021zgq}.
Panel~(d) summarises the dominant decay modes $T\to Wb$, $T\to Zt$, and $T\to Ht$, together with the decay $T\to tg$ induced by the same operator. 
Panels~(a)--(c) are representative diagrams for the production mechanisms considered, while the first diagram in panel~(d) defines the three final states reconstructed in experimental searches.

\paragraph{Collider limits.}
Both ATLAS and CMS have delivered comprehensive Run~2 searches for pair- and single-production of vector-like quarks. 
An ATLAS combination of pair-production searches excludes singlet $T$ and $B$ quarks below 1.31 and 1.22~TeV, respectively~\cite{ATLAS:VLQcomb}.
CMS obtains limits reaching 1.54~TeV for $T$ and 1.56~TeV for $B$, depending on the branching fractions~\cite{CMS:2022fck}.
An example of such an exclusion is shown in Fig.~\ref{fig:vlq_limits}, where the CMS full Run~2 result is displayed in the 
$\mathrm{BR}(T\to bW)$--$\mathrm{BR}(T\to tH)$ plane, reproduced from Fig.~10(b) of Ref.~\cite{CMS:2022fck}.

Single-production searches are sensitive to the electroweak mixing of the heavy quark with SM quarks~\cite{ATLAS:2022ozf}.
For vector-like lepton (VLL) doublets coupled to third-generation leptons, ATLAS excludes masses from 130 to 900~GeV~\cite{ATLAS:VLLtau}. CMS excludes doublet masses below 1045~GeV, whereas the singlet exclusion in the same analysis covers only 125--150~GeV~\cite{CMS:multileptons}.
No significant deviations from the Standard Model have been observed.

\subsection{Axions and ALPs at colliders}
\label{subsec:alp}

Axions and axion-like particles (ALPs) arise as pseudo-Nambu--Goldstone bosons
in many extensions of the SM, including solutions to the
strong-CP problem, composite sectors, extra-dimensional models, and string
compactifications. Their interactions with SM fields are captured by
dimension-five couplings of the form
$a\,G\tilde{G}$, $a\,W\tilde{W}$ and $a\,B\tilde{B}$, with coefficients
$c_i/f_a$ that encode the underlying UV dynamics. The ALP–photon coupling
relevant for collider searches is obtained from
$a\,B\tilde B$ and $a\,W\tilde W$ after electroweak mixing,
\begin{equation}
   \label{eq:gagammagamma}
   g_{a\gamma\gamma}
   \;=\;
   \frac{c_{BB}\cos^2\theta_W + c_{WW}\sin^2\theta_W}{f_a} ,
\end{equation}
where the interaction is normalised as $-g_{a\gamma\gamma}a F_{\mu\nu}\tilde F^{\mu\nu}/4$.
The figures retain the published coupling conventions, $f^{-1}$ for ATLAS
and $g_{a\gamma}$ for CMS. A comparison requires the same normalisation of the photon operator.
\begin{figure*}[htbp]
\centering
\begin{minipage}[t]{0.48\textwidth}
  \includegraphics[width=0.98\linewidth]{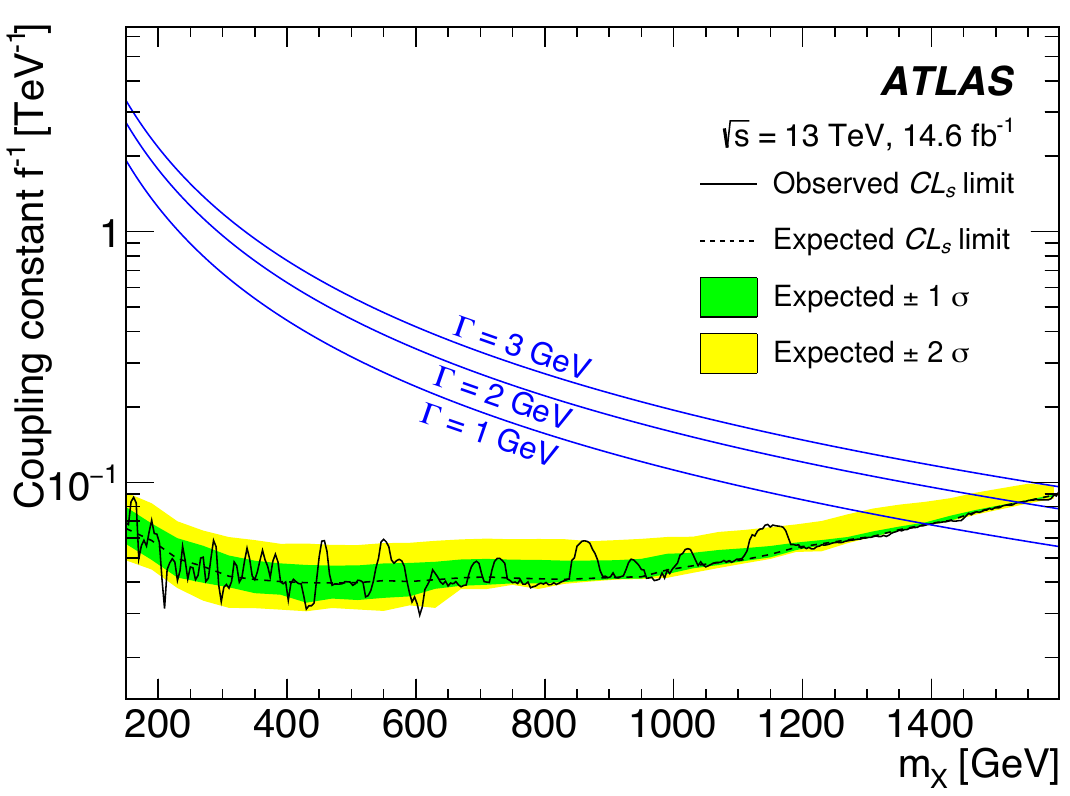}
  \caption{
    ATLAS 95\% CL limits on the ALP--photon coupling 
    $f^{-1}$ as a function of the ALP mass $m_a$, obtained 
    with forward proton tagging in exclusive $\gamma\gamma$ final states 
    (Reproduced from Ref.~\cite{ATLAS:2023zfc}, Fig.~8(b)). 
    Assuming $\mathrm{BR}(a\!\to\!\gamma\gamma)=1$, the upper limits are 
    $f^{-1}\simeq 0.04$--$0.09~\text{TeV}^{-1}$ for 
    $m_a\simeq150$--$1600$~GeV.
  }
  \label{fig:alp_atlas_coupling}
\end{minipage}
\hfill
\begin{minipage}[t]{0.48\textwidth}
  \includegraphics[width=0.98\linewidth]{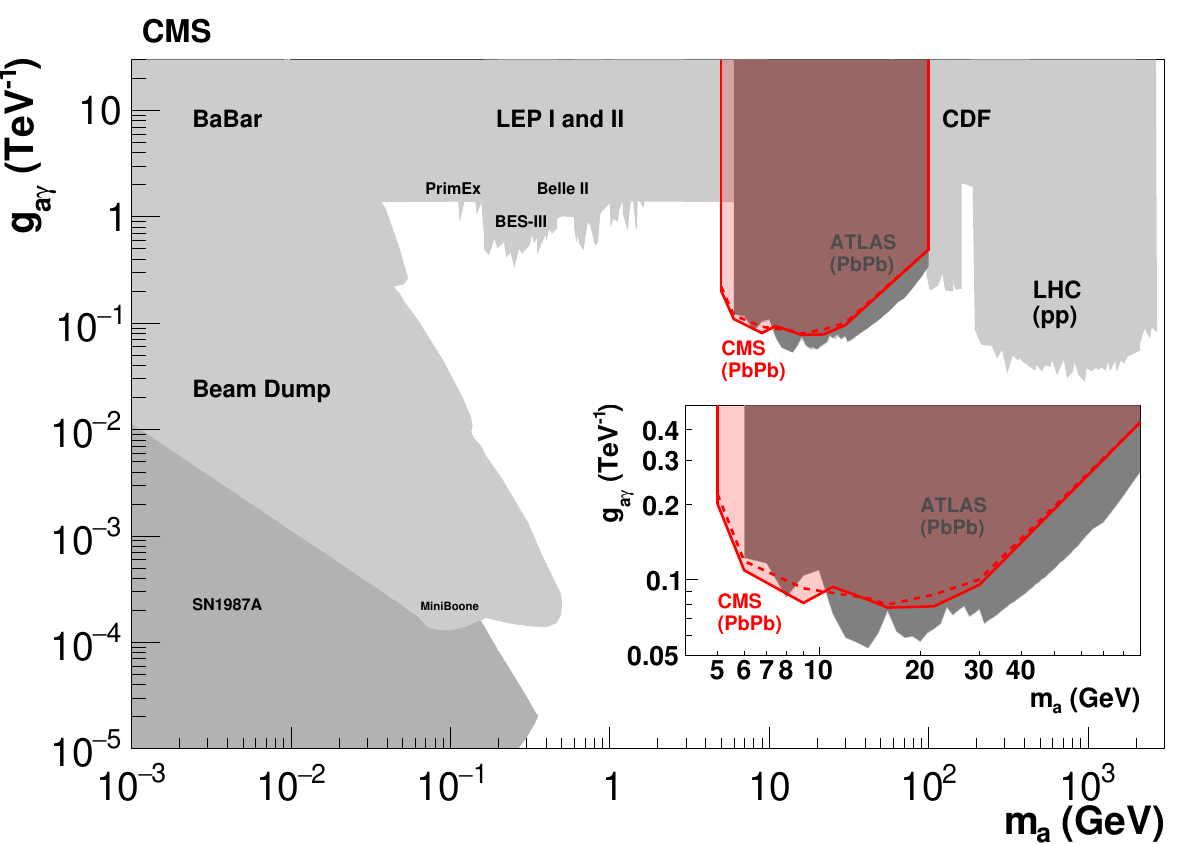}
  \caption{
    CMS 95\% CL limits on the ALP--photon coupling $g_{a\gamma}$ from 
    ultraperipheral PbPb collisions at $\sqrt{s_{NN}}=5.02$~TeV 
    (Reproduced from Ref.~\cite{CMS:2024bnt}, Fig.~9). 
    Assuming $\mathrm{BR}(a\!\to\!\gamma\gamma)=1$, the upper limits are 
    $g_{a\gamma}\simeq 0.1$--$0.4~\text{TeV}^{-1}$ for 
    $m_a=5$--$100$~GeV, and improve on earlier limits for 
    $m_a\simeq5$--$10$~GeV.
  }
  \label{fig:alp_cms_coupling}
\end{minipage}
\end{figure*}

\paragraph{Production and decay channels.}

At hadron colliders, gluon fusion is typically the dominant production mode
whenever $c_{GG}$ is sizeable. Photon fusion, vector-boson fusion (VBF), and
associated production with photons or jets contribute depending on the ALP
couplings and mass. The most relevant decay modes are
$a\to\gamma\gamma$, $a\to Z\gamma$ and $a\to gg$. Decays to
fermions are also possible if the corresponding couplings are present.
An inclusive diphoton search constrains the product of the production
cross section and the diphoton branching fraction. For example, if
gluon fusion dominates, both the gluon and photon couplings enter
the interpretation of the same limit.

\paragraph{Coupling limits from searches.}
Both ATLAS and CMS have performed extensive diphoton resonance searches in 
$pp$ collisions, providing constraints on 
$\sigma(pp\to a)\times\mathrm{BR}(a\to\gamma\gamma)$ and, in dedicated 
analyses, on the ALP--photon coupling defined in Eq.~\eqref{eq:gagammagamma}.  
The ATLAS exclusive diphoton study with forward proton tagging~\cite{ATLAS:2023zfc}
sets upper limits on the coupling $f^{-1}$ ranging from
$0.04$ to $0.09~\mathrm{TeV}^{-1}$ for
$m_a\simeq150$--$1600$~GeV (Fig.~\ref{fig:alp_atlas_coupling}).  
Both collaborations have also explored ALP production in
ultraperipheral heavy-ion collisions via coherent photon fusion.  
In this regime, the photon flux scales as $Z^2$ per nucleus and thus $Z^4$ for 
the $\gamma\gamma$ luminosity, enabling sensitivity to lighter ALPs despite the 
lower heavy-ion luminosity.  As an example, the CMS PbPb analysis~\cite{CMS:2024bnt} constrains 
$g_{a\gamma}\simeq0.1$--$0.4~\mathrm{TeV}^{-1}$ in the 
$m_a=5$--$100$~GeV range (Fig.~\ref{fig:alp_cms_coupling}).  
Taken together, the ATLAS and CMS results provide complementary coupling-level 
coverage from a few GeV to the TeV scale.

\paragraph{Complementary and low-mass regimes.}
Below $m_a\sim10$~GeV or for very suppressed couplings, displaced-photon
signatures become accessible. 
The proposed far-forward detector FASER2 and the proposed surface detector
MATHUSLA can probe small couplings, with sensitivity depending on the ALP mass and production mode.
Beam-dump and fixed-target experiments provide complementary
sensitivity at small masses and weak couplings.

\clearpage
\subsection{SMEFT and global interpretations}
\label{subsec:smeft}

\begin{wrapfigure}{r}{0.49\textwidth}
{
\includegraphics[width=\linewidth]{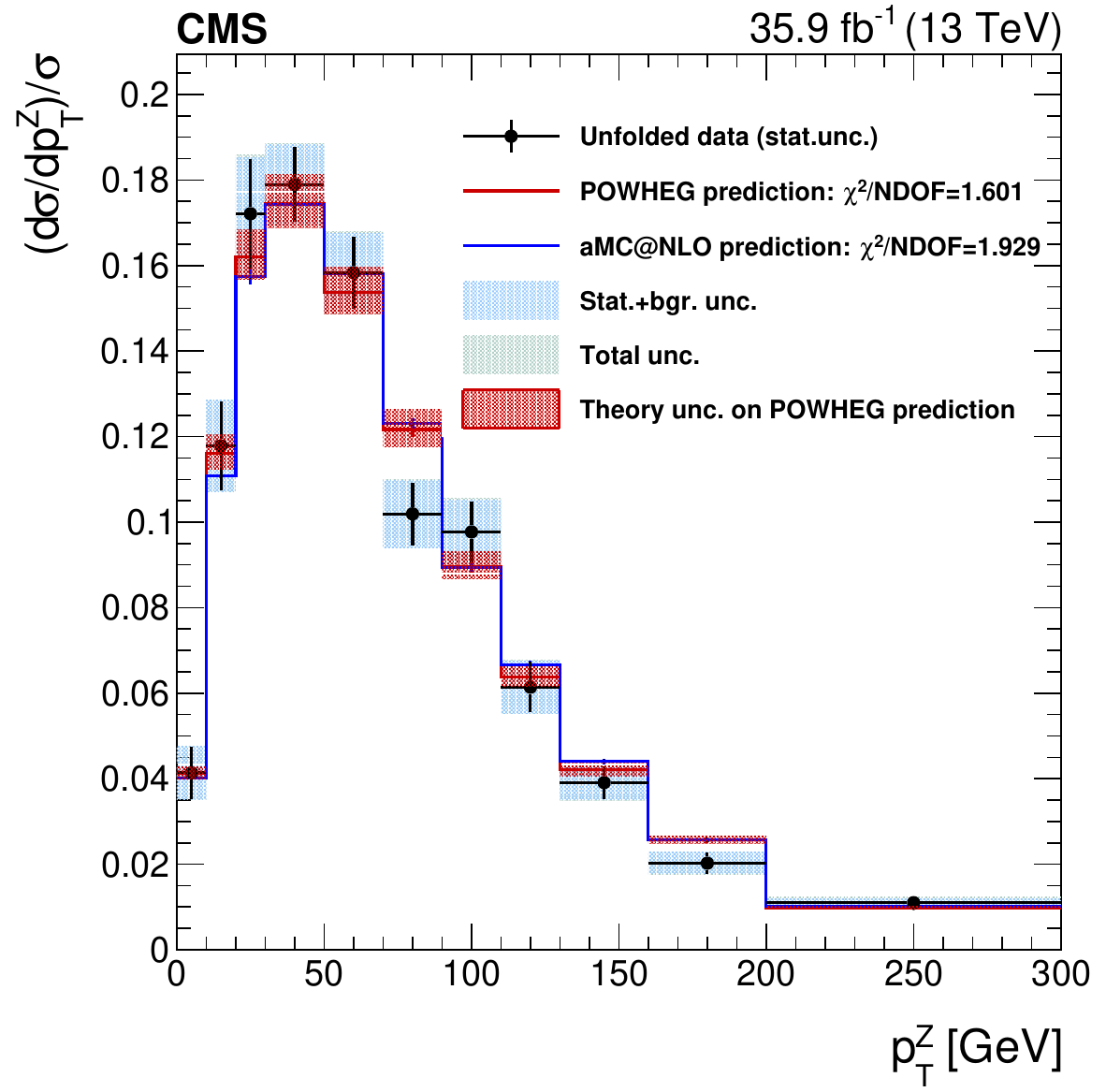}
}
\caption{Unfolded $p_T(Z)$ distribution in $pp\to WZ\to 3\ell\nu$ from the CMS 
Run~2 analysis (35.9 fb$^{-1}$), reproduced from Fig.~10(a) of 
Ref.~\cite{CMS:2019rgh}.  
This observable is sensitive to anomalous $WWZ$ couplings, in particular to the triple-gauge operator $O_W=\epsilon^{IJK}W_\mu^{I\nu}W_\nu^{J\rho}W_\rho^{K\mu}$, whose effect grows with energy.}
\label{smeft_pttails}
\end{wrapfigure}

When direct discoveries remain elusive, deviations from the SM predictions can be parameterised systematically within the Standard Model Effective Field Theory (SMEFT) framework~\cite{Buchmuller:1985jz,Grzadkowski:2010es,Brivio:2017vri}.
Here, heavy new physics is encoded in higher-dimensional operators built from the SM fields, suppressed by powers of an effective scale $\Lambda$.
The operators and Wilson coefficients below refer to the Warsaw basis~\cite{Grzadkowski:2010es}.
Dimension-six operators dominate collider phenomenology, introducing anomalous triple-gauge couplings, modified Higgs interactions, and four-fermion contact terms that can enhance high-energy tails of kinematic distributions.

\paragraph{Collider observables and fits.}
\begin{figure}[htb]
\includegraphics[width=\textwidth]{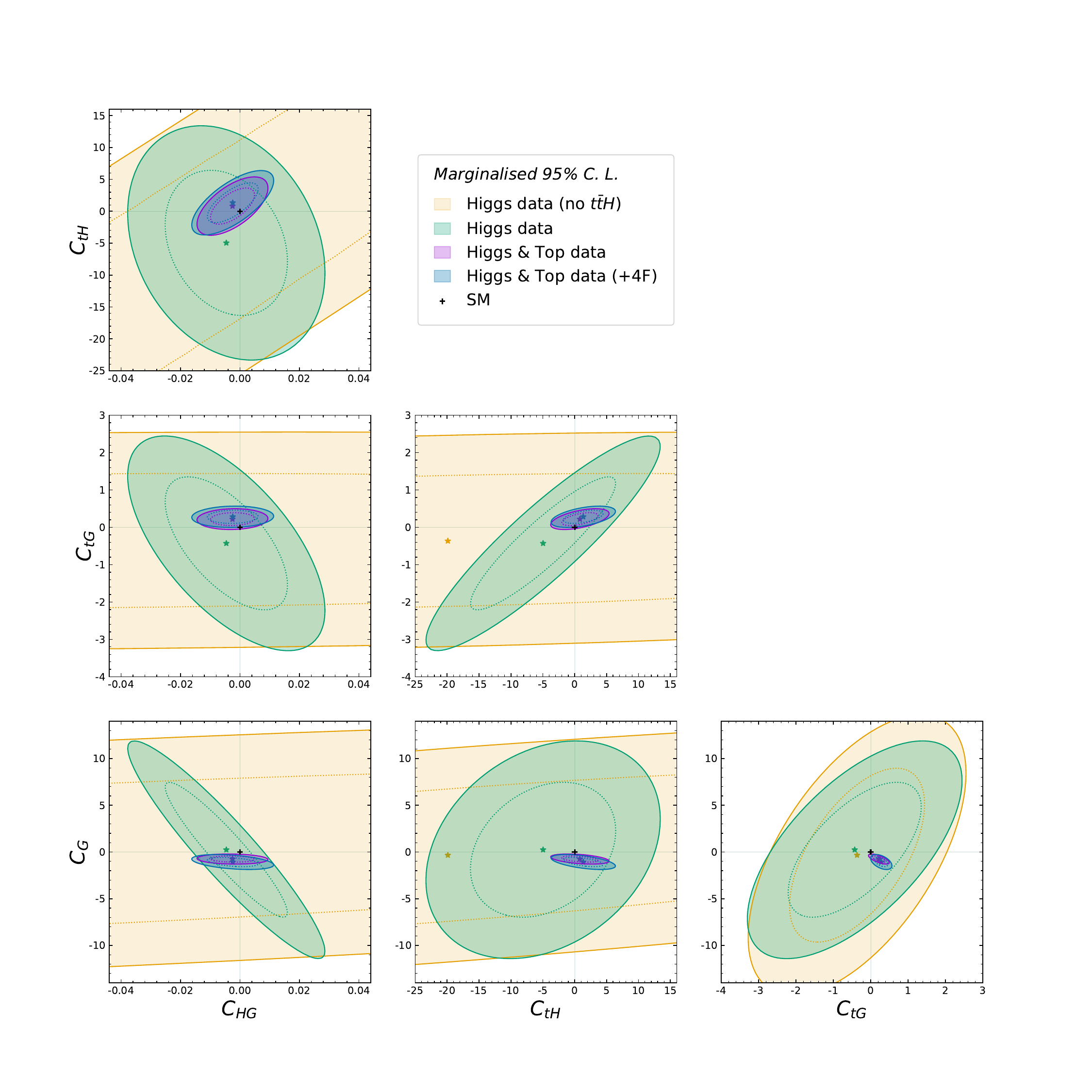}
\caption{Correlated constraints on SMEFT coefficients from a global fit. Reproduced from Fig.~7 of Ref.~\cite{Ellis:2020unq}.  
Shown are 95\% CL marginalised contours in selected operator planes: 
green for Higgs-only fits, 
mauve for combined Higgs + top-quark datasets, 
blue when top-quark four-fermion operators are included,  
and yellow for Higgs-only fits without $t\bar t H$ data.  
These patterns illustrate how correlations and dataset choices impact SMEFT interpretations.}
\label{smeft_global}
\end{figure}
The dimension-six contribution to an amplitude can grow as
$C_iE^2/\Lambda^2$, where $E$ is the characteristic momentum transfer.
The sensitivity of the cross section at this order depends on the
interference with the SM amplitude. For instance, in
$pp\to WZ\to3\ell\nu$ the $p_T(Z)$ distribution in
Fig.~\ref{smeft_pttails} and the decay angles of the vector bosons
provide complementary information~\cite{CMS:2019rgh}.
The highest-energy bins can be particularly sensitive to new
interactions. They also require the greatest care in assessing the
validity of the effective theory. A useful check is to repeat the
fit with successively lower upper cuts on the energy of the events.

\paragraph{Global and model-connected analyses.}
Two operators may produce nearly the same shift in an inclusive
rate and quite different changes in a differential distribution.
Combining these measurements can therefore remove a degeneracy in
a fit. Figure~\ref{smeft_global} illustrates how the allowed regions
change when top-quark data are added to a Higgs fit and when further
four-fermion coefficients are allowed to vary~\cite{Ellis:2020unq}.

Measurements of the Higgs boson in the four-lepton channel provide further inputs to such fits~\cite{ATLAS:2022ggt,CMS:2022dwd}.
SMEFT contains only SM fields. If a dark matter particle can be produced on shell, it must be retained explicitly, as in Minimal Consistent Dark Matter (MCDM) models~\cite{Belyaev:2022mc}.

\subsection{Grand Unified Theories}
\label{subsec:gut}

Grand Unified Theories (GUTs) aim to unify the $SU(3)_C \times SU(2)_L \times U(1)_Y$ gauge structure of the Standard Model into a single simple group, typically $SU(5)$, $SO(10)$, or $E_6$~\cite{Georgi:1974sy,Fritzsch:1974nn}.
Such unification predicts that quarks and leptons reside in common multiplets and that gauge couplings converge at a high scale $M_{\mathrm{GUT}} \sim 10^{15}\text{--}10^{16}$ GeV.
Section~\ref{sec:theory_gut} introduced the theoretical foundations of these models and their phenomenological offspring, including new heavy gauge bosons ($X$, $Y$), leptoquarks, and additional $U(1)'$ factors.
Although direct production of these states is far beyond LHC energies, their low-energy remnants -- particularly extra $Z'$ bosons, scalar leptoquarks, and vector-like fermions -- are experimentally accessible.

\paragraph{Low-energy remnants and extra gauge bosons.}
GUTs may have intermediate symmetries such as $SU(5)\times U(1)_X$ or $SO(10)\to SU(3)_C \times SU(2)_L \times SU(2)_R \times U(1)_{B-L}$, giving rise to heavy neutral $Z'$ and charged $W'$ bosons.
Their dilepton and lepton+MET signatures have been extensively searched for at the LHC, excluding sequential-SM-like $Z'$ states up to about 5.1 TeV and $W'$ up to about 6 TeV~\cite{CMS:2021ctt,ATLAS:2019erb,CMS:LeptonMET,ATLAS:2019lsy}.
In $E_6$ models, the benchmark $\psi$, $\chi$, and $\eta$ charge assignments span characteristic regions of the $(c_u,c_d)$ coupling plane; representative exclusions and coupling patterns are shown in Fig.~\ref{fig:zprime_couplings}.
Kinetic mixing between $U(1)_Y$ and the extra $U(1)'$ can shift these couplings, allowing sub-TeV dark $Z'$ bosons accessible through di-muon or invisible channels~\cite{Babu:1997st,Langacker:2008yv}.

\begin{figure*}[ht]
\centering
\begin{minipage}[c]{0.48\textwidth}
\centering
\begin{minipage}[b]{0.49\linewidth}
\centering
\includegraphics[width=\linewidth]{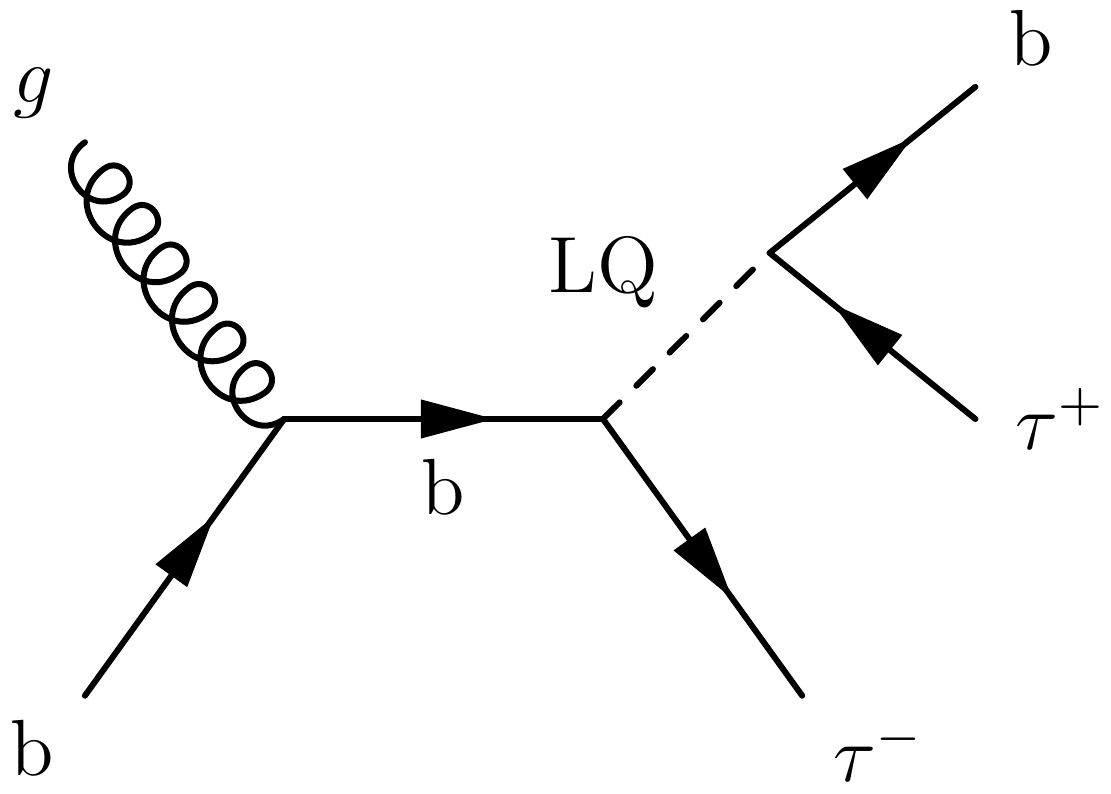}\\[-1mm]
{\small (a)}
\end{minipage}\hfill
\begin{minipage}[b]{0.49\linewidth}
\centering
\includegraphics[width=\linewidth]{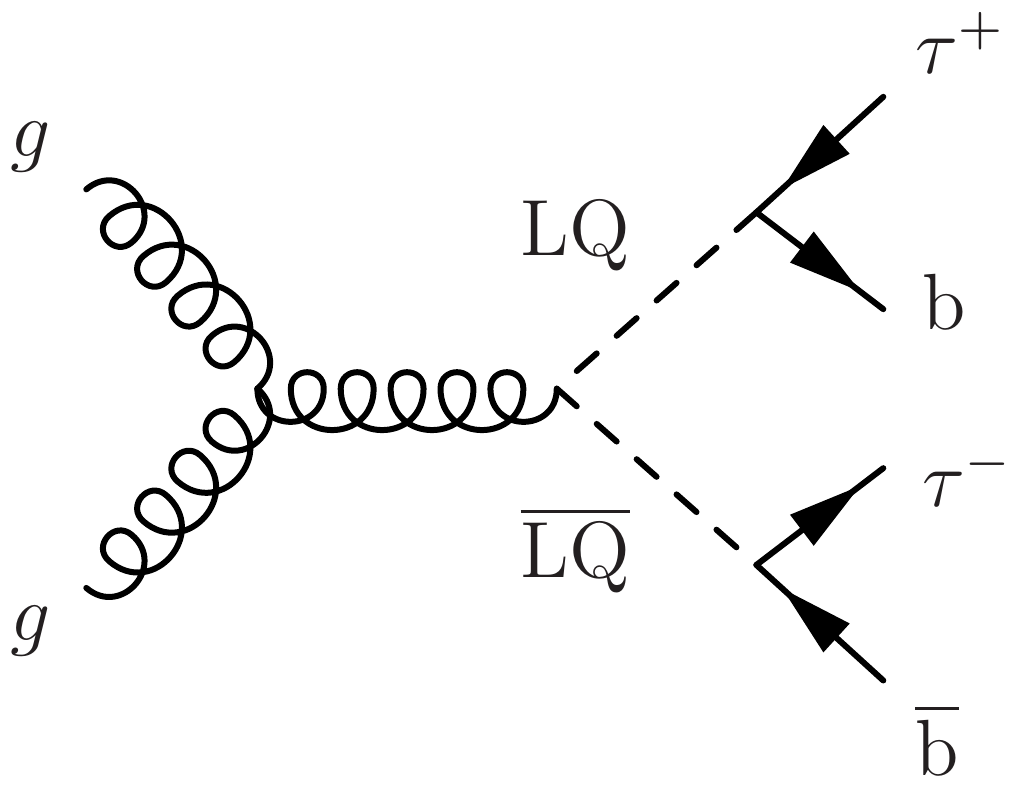}\\[-1mm]
{\small (b)}
\end{minipage}
\vspace{2mm}
\begin{minipage}{0.49\linewidth}
\centering
\includegraphics[width=\linewidth]{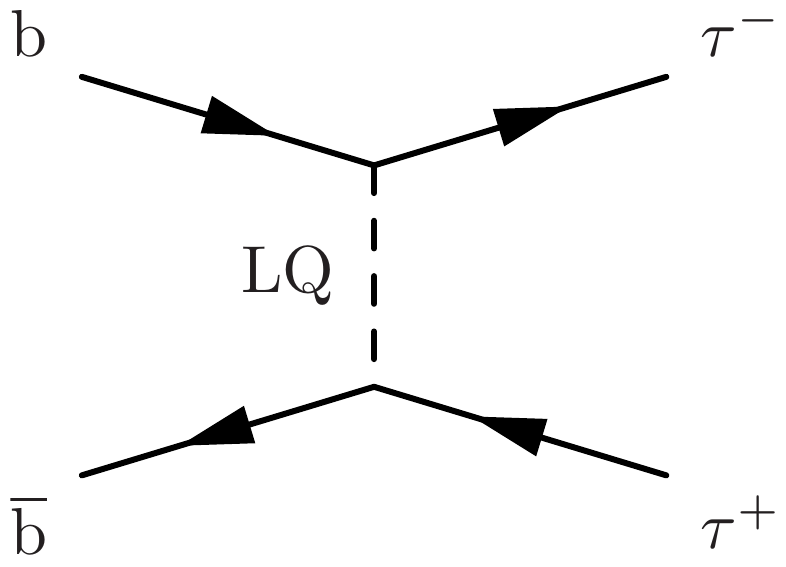}\\[-1mm]
{\small (c)}
\end{minipage}
\end{minipage}
\hfill
\begin{minipage}[c]{0.43\textwidth}
\includegraphics[width=\linewidth]{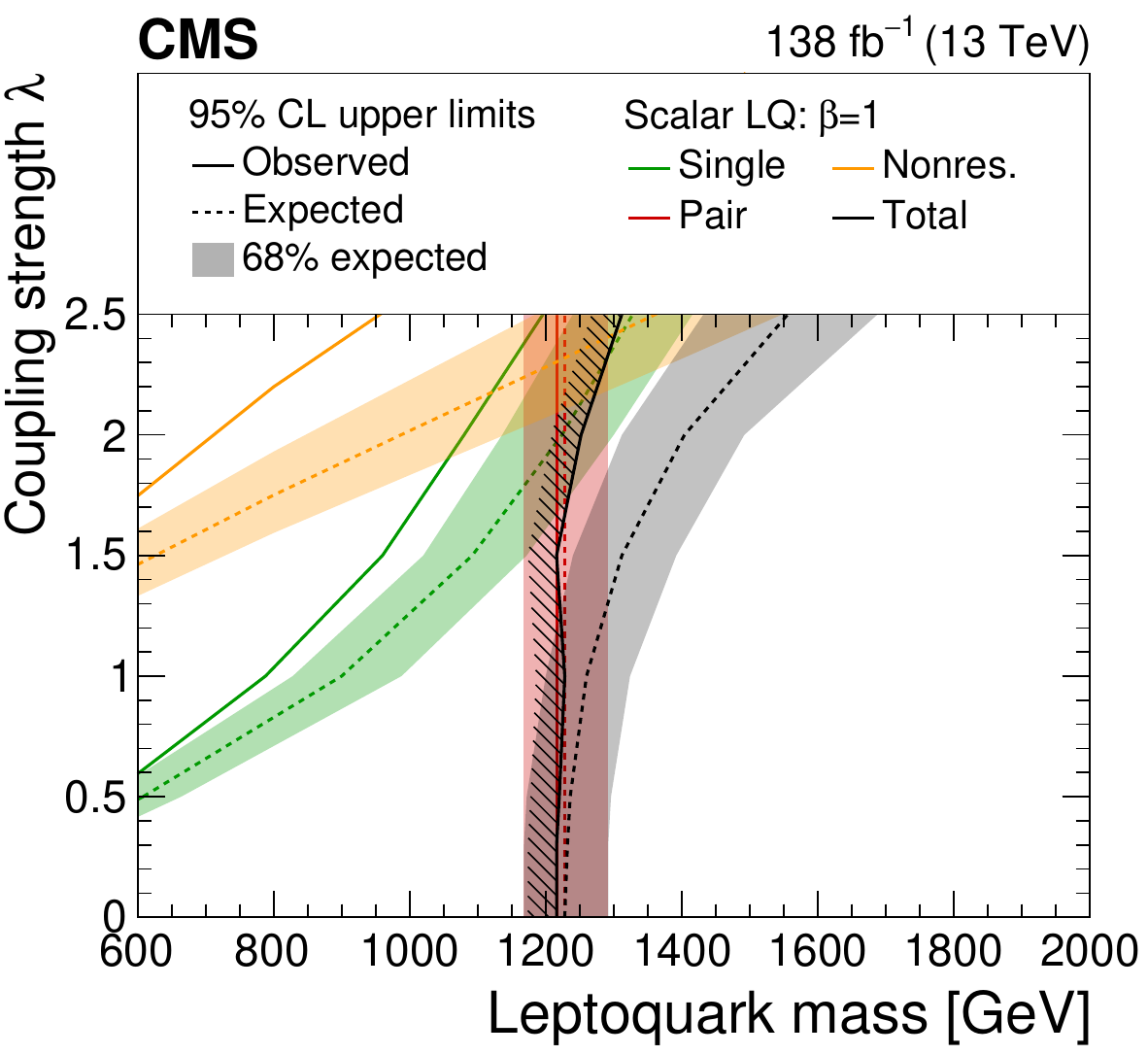}
\end{minipage}

\begin{minipage}[t]{0.48\textwidth}
\caption{Representative Feynman diagrams for
production mechanisms of third-generation scalar leptoquarks,
reproduced from Fig.~1 of the CMS full Run~2 analysis~\cite{CMS:2023qdw}:
single production (a), pair production (b), and nonresonant production via $t$-channel exchange (c).}
\label{fig:lq_feynman}
\end{minipage}
\hfill
\begin{minipage}[t]{0.43\textwidth}
\caption{Observed and expected 95\% CL exclusion limits for a third-generation scalar leptoquark decaying to $\tau b$ from the CMS full Run~2 search. Reproduced from Fig.~7 of~\cite{CMS:2023qdw}. The figure  shows combined limits from pair, single, and nonresonant scalar LQ production.}
\label{fig:gut_lq}
\end{minipage}
\end{figure*}

\paragraph{Leptoquarks and flavour structure.}
In $SU(5)$ and $SO(10)$ GUTs, heavy gauge bosons or coloured scalars connecting quarks and leptons act as leptoquarks (LQs).
Depending on their couplings, these states can mediate flavour-changing or baryon-number-violating processes and have been considered in the context of current $B$-physics anomalies.
Collider searches target pair, single, and nonresonant production mechanisms, illustrated in Fig.~\ref{fig:lq_feynman}.
Decays proceed into $\ell q$ or $\nu q$ final states.
Run~2 ATLAS searches for pair production exclude scalar LQs decaying to a charged lepton and a quark below 1.8~TeV in the electron channel and 1.7~TeV in the muon channel, for a branching fraction of unity~\cite{ATLAS:2020dsk}. The corresponding ATLAS limit for decays to $\tau b$ is 1.46~TeV~\cite{ATLAS:2023bta}.
For the decay $\mathrm{LQ}_3\to\tau b$, Fig.~\ref{fig:gut_lq} shows how the CMS limit on the scalar LQ coupling varies with the mass when pair production, single production and nonresonant exchange are combined~\cite{CMS:2023qdw}.
For a branching fraction of unity to $\mu b$, CMS excludes scalar and vector LQs below 1.81 and 2.12~TeV, respectively, in the benchmarks studied~\cite{CMS:2024lqvec}.

\paragraph{Proton stability and unification tests.}
Although proton-decay searches lie outside collider experiments, they strongly constrain GUT parameter space by bounding $M_{\mathrm{GUT}}$ and the couplings of heavy mediators.
The lower bound on the partial lifetime for $p\to e^+\pi^0$ from Super-Kamiokande~\cite{Super-Kamiokande:2020wjk} is incompatible with the simplest non-supersymmetric $SU(5)$ model.
Observation of a light leptoquark would be of considerable interest in this context. Establishing its connection to unification would require information on its quantum numbers and couplings to different generations.

\subsection{Composite Higgs and strong dynamics}
\label{subsec:composite_higgs}

Composite-Higgs models posit that the observed Higgs boson is not elementary but a bound state of a new confining sector, as introduced in Sec.~\ref{sec:theory_composite}.
The Higgs arises as a pseudo--Nambu--Goldstone boson (pNGB) associated with the spontaneous breaking of a global symmetry $\mathcal{G} \to \mathcal{H}$, typically $SO(5)\to SO(4)$ in minimal realisations~\cite{Kaplan:1983fs,Contino:2010rs}.
This structure protects the Higgs mass from large radiative corrections while preserving electroweak symmetry breaking through vacuum misalignment.
The ratio $\xi=v^2/f^2$ relates the pNGB decay constant $f$ to the electroweak scale. For illustration, $\xi=0.1$ corresponds to $f\simeq780$~GeV.

Alternative formulations based on strong but near-conformal dynamics, such as walking technicolor, generate a light scalar through a different mechanism: the emergence of a composite dilaton-like state associated with approximate scale invariance rather than a pNGB~\cite{Belyaev:2013ida}.
Such a technidilaton can mimic Standard Model Higgs couplings remarkably well, making experimental discrimination highly non-trivial.

\begin{figure*}[htb]
\begin{minipage}[t]{0.55\textwidth}
\centering
\includegraphics[width=\linewidth]{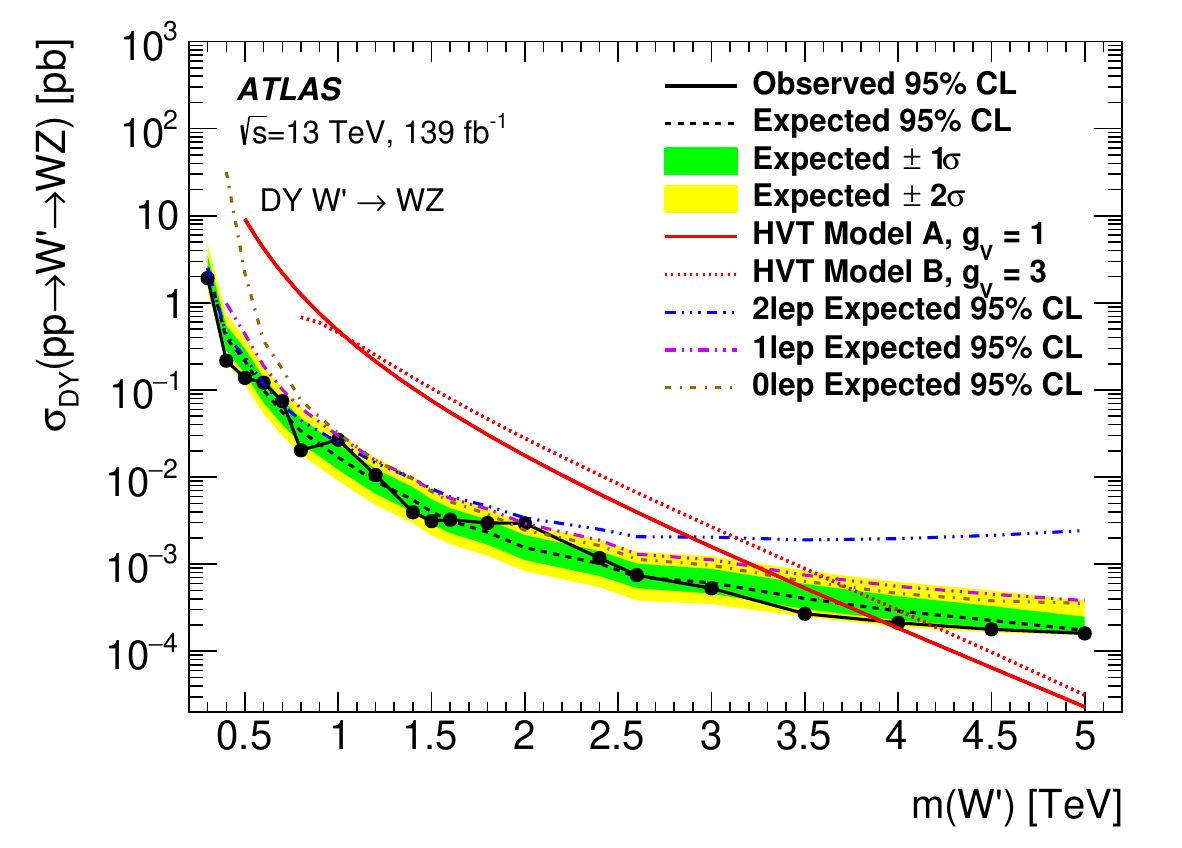}
\caption{Direct search limits on heavy vector resonances from the ATLAS Run~2 
analysis of $W'\to WZ$ in the HVT framework.  
Shown are the 95\%~CL observed and expected upper limits on 
$\sigma(pp\to W')\times\mathrm{BR}(W'\to WZ)$ as a function of the resonance mass 
$m_{W'}$, reproduced from Fig.~13(a) of Ref.~\cite{ATLAS:WZsemileptonic}.}
\label{fig:composite_pair_a}
\end{minipage}
\hfill
\begin{minipage}[t]{0.42\textwidth}
\includegraphics[width=\linewidth]{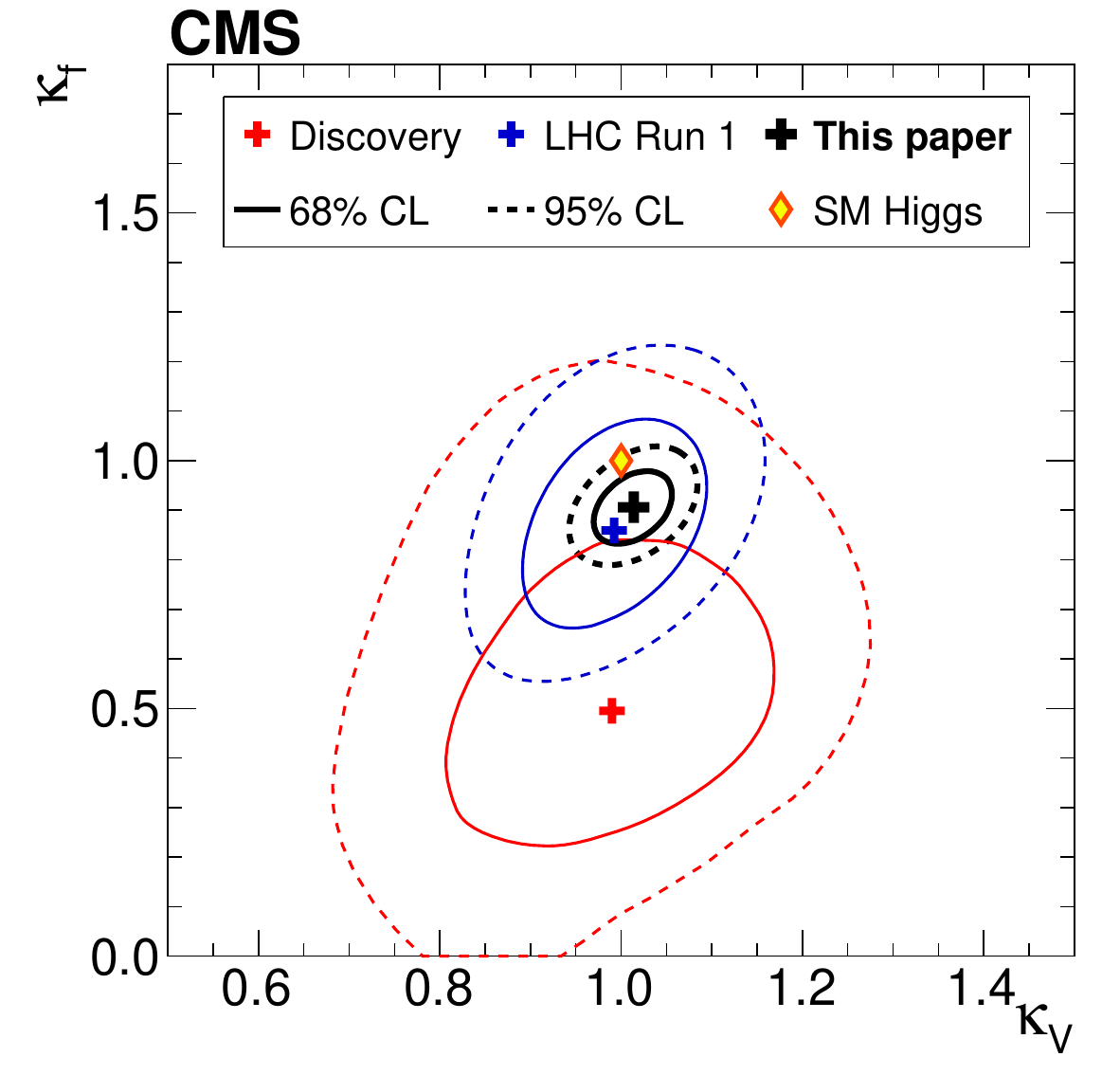}
\caption{The 68\% and 95\%~CL contours in the $(\kappa_V,\kappa_f)$ plane from the 
CMS combined Run~2 analysis ``A portrait of the Higgs boson'' 
(35.9--138~fb$^{-1}$), reproduced from Fig.~3(a) of Ref.~\cite{CMS:2022dwd}.  
Through the relation $\kappa_V = \sqrt{1-\xi}$ these results translate into 
bounds on the compositeness parameter $\xi = v^2/f^2$.}
\label{fig:composite_pair_b}
\end{minipage}
\end{figure*}

\paragraph{Resonances and partners.}
The strong sector predicts a set of heavy vector resonances analogous to the QCD 
$\rho$ and $\omega$ mesons, as well as vector-like top partners that mix with the SM 
top quark and regulate the Higgs potential~\cite{Giudice:2007fh,DeSimone:2012fs}.
Such vector states are commonly described within the Heavy Vector Triplet (HVT) 
framework~\cite{Pappadopulo:2014qza}, an effective model characterised by three 
parameters $(g_V,c_H,c_F)$ governing the overall coupling strength and the relative 
couplings to bosons and fermions.
These resonances typically lie at the TeV scale and decay through $V'\to VV$ or $Vh$, 
while top partners predominantly decay via $T\to Wb$, $Zt$, or $Ht$.
Run~2 diboson and $VH$ searches exclude heavy vectors below about 3--5~TeV, while 
vector-like top partners are constrained up to 1.5~TeV depending on their branching 
fractions~\cite{ATLAS:WZsemileptonic,ATLAS:2022enb,CMS:2022fck}.
Figure~\ref{fig:composite_pair_a} shows the ATLAS limits on a heavy charged vector boson 
$W'$ decaying to $WZ$, presented as 95\%\,CL upper bounds on 
$\sigma(pp\to W')\times\mathrm{BR}(W'\to WZ)$ as a function of the resonance mass.
The benchmark curves correspond to HVT Model~A ($g_V=1$) and Model~B ($g_V=3$), with 
observed 95\%~CL lower bounds of 3.9~TeV (Model~A) and 4.3~TeV (Model~B)
on $m_{W'}$ for Drell--Yan production~\cite{ATLAS:WZsemileptonic}.

\paragraph{Higgs coupling deviations.}
The pNGB nature of the Higgs modifies its couplings to the SM particles:
\begin{equation}
g_{hVV}=g_{hVV}^{\mathrm{SM}}\sqrt{1-\xi}, \qquad
g_{hff}=g_{hff}^{\mathrm{SM}}(1 - c_y\xi + \mathcal{O}(\xi^2)),
\end{equation}
where $c_y$ depends on the fermion embedding.
Global Higgs-coupling fits therefore constrain $\xi$ via $\kappa_V = g_{hVV} / g_{hVV}^{\mathrm{SM}} = \sqrt{1-\xi}$.  
Figure~\ref{fig:composite_pair_b} shows the $(\kappa_V,\kappa_f)$ contours from the 
CMS combined Run~2 analysis~\cite{CMS:2022dwd}, which can be interpreted as an 
indirect bound on $\xi$ and thus on the compositeness scale $f$. 
For illustration, $\kappa_V=0.97$ would imply
$\xi = 1 - \kappa_V^2 \simeq 0.059$ and therefore 
$f = v/\sqrt{\xi} \approx 1~\mathrm{TeV}$. Representative limits on heavy vector triplets and top partners relevant to composite scenarios are listed in Table~\ref{tab:collider_limits}.


\subsection{Extra dimensions and gravity-related scenarios}
\label{subsec:extra_dimensions}

The hypothesis that space--time may contain more than three spatial dimensions offers 
novel solutions to the hierarchy problem and yields distinctive collider signatures.
As reviewed in Sec.~\ref{sec:theory_extra}, these frameworks lower the effective 
Planck scale to the TeV regime by modifying the geometry of space--time, making 
gravitational interactions potentially observable at colliders.
Two benchmark classes are typically considered: models with large extra dimensions 
(ADD)~\cite{ArkaniHamed:1998rs,Antoniadis:1998ig} and warped extra dimensions 
(Randall--Sundrum, RS)~\cite{Randall:1999ee,Randall:1999vf}.

\begin{figure*}[htb]
\centering
\begin{minipage}[t]{0.44\textwidth}
\centering
\includegraphics[width=\linewidth]{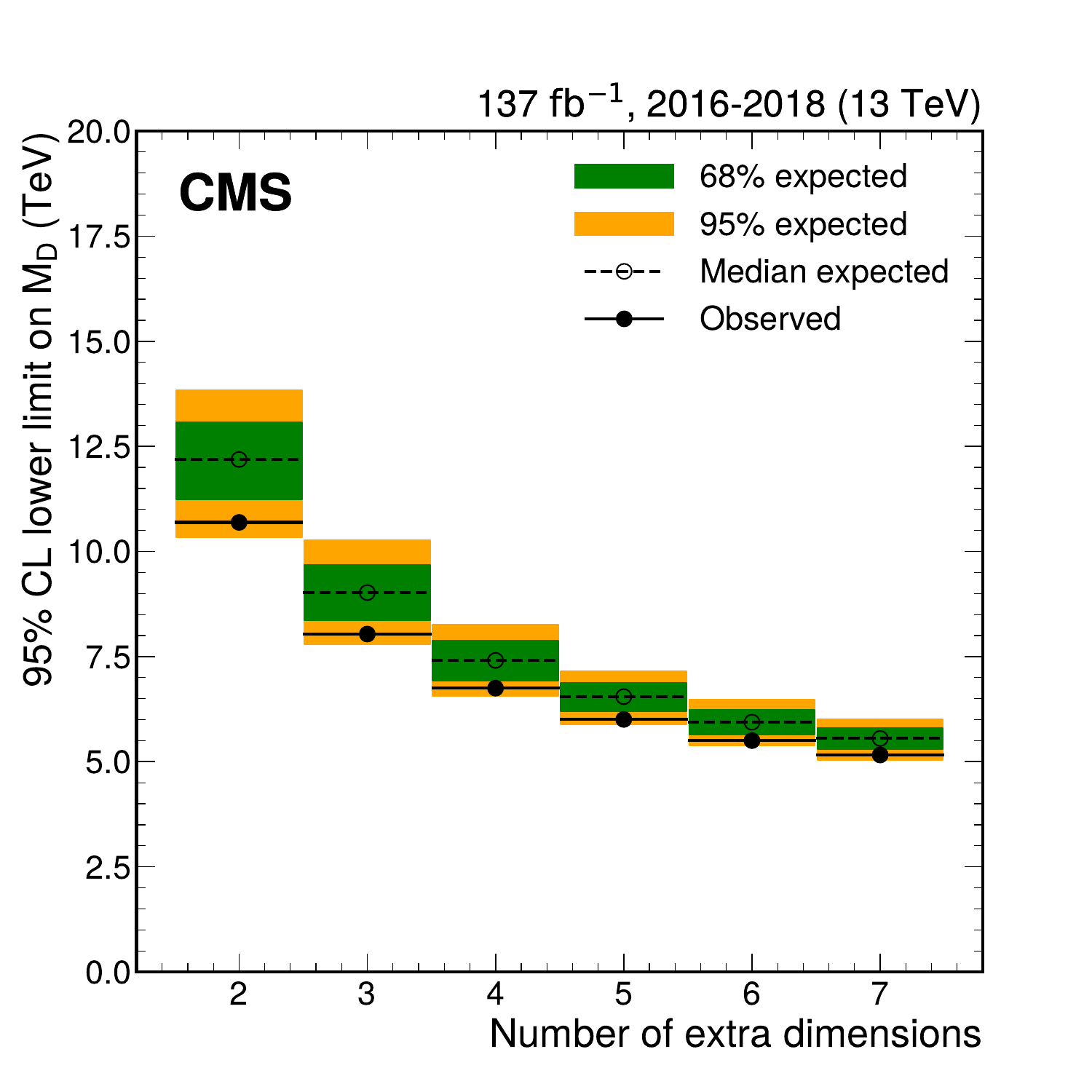}
\caption{ADD limits from the CMS monojet analysis (EXO--20--004, 137~fb$^{-1}$): 
observed and expected 95\%~CL lower bounds on the fundamental Planck scale 
$M_D$ as a function of the number of extra dimensions $n$. 
Reproduced from Fig.~11 of Ref.~\cite{CMS:2021far}.}
\label{fig:extra_pair_a}
\end{minipage}
\hfill
\begin{minipage}[t]{0.54\textwidth}
\centering
\includegraphics[width=\linewidth]{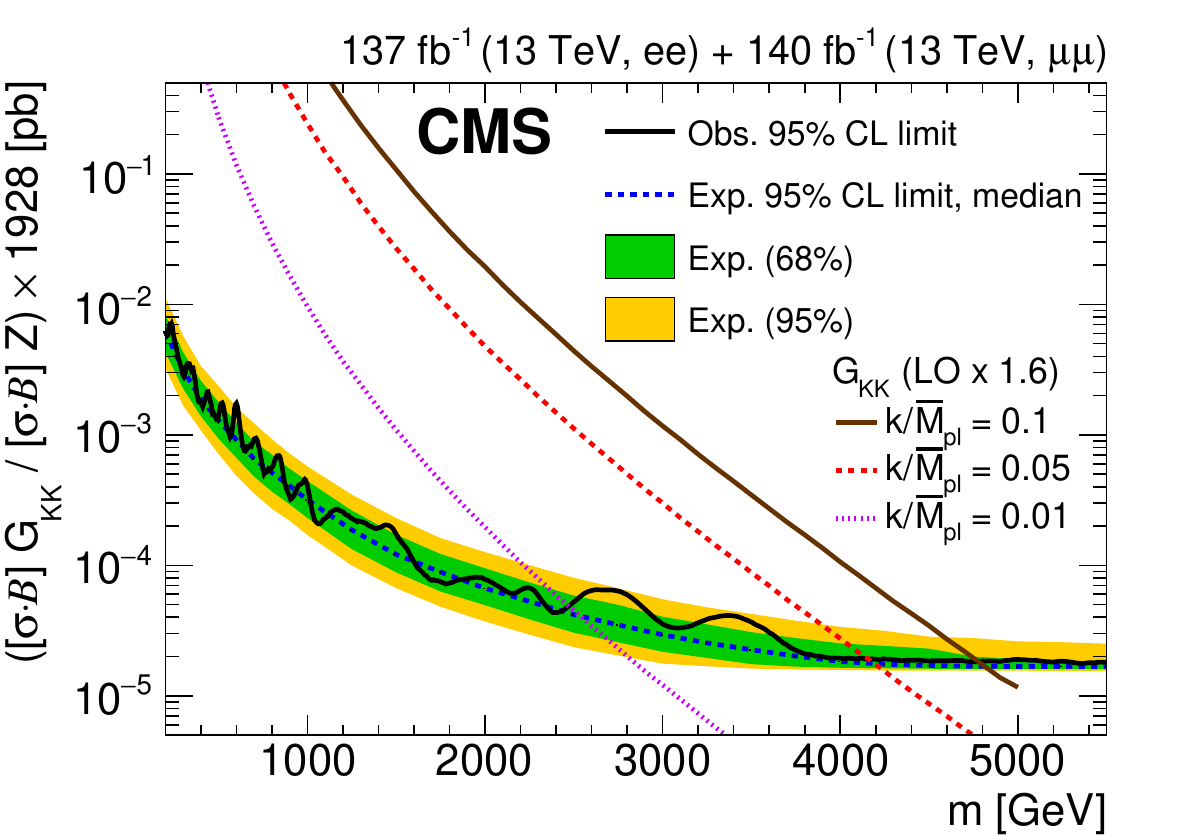}
\caption{RS graviton resonance limits from CMS in the dilepton channel 
(EXO--19--019, JHEP~07~(2021)~208): observed and expected 
95\%~CL upper limits on 
$\sigma(pp\to G^{(1)}) \times \mathrm{BR}(G^{(1)}\to \ell^+\ell^-)$ 
as a function of the graviton mass $m_{G^{(1)}}$ for 
$k/\overline{M}_{\mathrm{Pl}} = 0.01, 0.05, 0.1$. 
Reproduced from Fig.~8(c) of Ref.~\cite{CMS:2021ctt}.}
\label{fig:extra_pair_b}
\end{minipage}
\end{figure*}

\paragraph{Large extra dimensions.}
In ADD models, $n$ flat compact dimensions of radius $R$ modify Newton's law at short 
distances and relate the four-dimensional Planck mass $M_{\mathrm{Pl}}$ to the 
fundamental $(4+n)$-dimensional scale $M_D$ through 
$M_{\mathrm{Pl}}^2 \sim M_D^{2+n}R^n$.
At the LHC, real emission and virtual exchange of Kaluza--Klein (KK) gravitons produce two 
characteristic signatures: (i) high-MET mono-jet or mono-photon events from 
$pp \to j + G_{\mathrm{KK}}$ or $\gamma + G_{\mathrm{KK}}$, and (ii) distortions in 
dilepton or diphoton spectra from virtual graviton exchange.
The CMS monojet analysis~\cite{CMS:2021far} sets 95\%~CL lower limits on $M_D$
ranging from 10.7~TeV for $n=2$ to 5.2~TeV for $n=7$ (Fig.~\ref{fig:extra_pair_a}).
For virtual exchange, the combined CMS dilepton analysis gives a lower limit
of 7.5~TeV on $\Lambda_T$ in the Giudice--Rattazzi--Wells convention
with a signal $K$-factor of 1.3~\cite{CMS:2021ctt}.

\paragraph{Warped extra dimensions.}
In RS models, the five-dimensional metric
\[
ds^2 = e^{-2k|y|}\eta_{\mu\nu}dx^\mu dx^\nu - dy^2
\]
creates an exponential hierarchy between the electroweak and Planck scales.
The KK graviton $G^{(1)}$ couples to the energy--momentum tensor with strength 
$\sim 1/\Lambda_\pi$, where $\Lambda_\pi$ lies near the TeV scale.
It appears as a narrow resonance in dilepton, diphoton, or dijet spectra.
CMS excludes such gravitons with coupling $k/\overline{M}_{\mathrm{Pl}} = 0.1$ below 
4.78~TeV~\cite{CMS:2021ctt}, with Fig.~\ref{fig:extra_pair_b} showing a representative 
dilepton result. Variants with fermions in the bulk predict KK gluons and heavy vector 
bosons testable in $t\bar t$ and diboson channels~\cite{Agashe:2006hk,ATLAS:WZsemileptonic}.
The geometry also allows radion states -- scalar fluctuations of the brane separation -- whose 
decays to $hh$, $ZZ$, or $WW$ offer complementary sensitivity.

\paragraph{Microscopic black holes and trans-Planckian effects.}
If the fundamental gravity scale lies near a few TeV, parton collisions above this 
scale could form microscopic black holes that evaporate rapidly via Hawking radiation 
into high-multiplicity final states~\cite{Dimopoulos:2001hw,Giddings:2001bu}.
CMS found no significant excess in high-multiplicity final states. The observed
lower limit on the threshold mass for semiclassical black-hole production
reaches 10.1~TeV for some benchmarks~\cite{CMS:2018BH}.

\subsection{Run~2 anomalies and their interpretation}
\label{subsec:run2_anomalies}

Several deviations from SM predictions attracted attention during Run~2 (2015--2018). Two examples illustrate how the interpretation of a discrepancy depends on the experimental inputs and on the range of hypotheses tested.

The deficits in $R_K$ and $R_{K^*}$ discussed in Sec.~\ref{sec:statusSM} prompted global fits to $b\to s\ell^+\ell^-$ observables and studies of flavour-dependent $Z'$ couplings and leptoquark interactions. LHCb subsequently measured both ratios simultaneously in two intervals of the dilepton invariant mass squared, $q^2$, using 9~fb$^{-1}$ of Run~1 and Run~2 data. All four measurements were consistent with the SM~\cite{LHCb:2022qnv,LHCb:2022vje}. This result weakened the case for lepton-flavour non-universality in these decays without settling the interpretation of other $b\to s\ell^+\ell^-$ observables.

In the CMS search for additional neutral Higgs bosons decaying to $\tau^+\tau^-$ (Sec.~\ref{subsec:scalars}), the gluon-fusion hypothesis gave local excesses of about $3\sigma$ near 100~GeV and 1.2~TeV~\cite{CMS:2022goy}. A local $p$-value quantifies the probability, under the background hypothesis, of a fluctuation at least as large at a specified mass. The global $p$-value accounts for the possibility of such a fluctuation anywhere in the mass range scanned, including correlations between neighbouring mass hypotheses. This is the look-elsewhere effect~\cite{GrossVitells}.

The first checks concern the modelling of backgrounds and the stability of control regions. Likelihood-based tests incorporate uncertainties and their correlations across signal regions~\cite{Cowan:2010js}. An interpretation in terms of a new scalar, for example, predicts rates in other production and decay channels that can be tested independently.

Several complementary methods allow published results to be tested against new models.
\textsc{CheckMATE}~\cite{CheckMATE} and \textsc{MadAnalysis\,5}~\cite{MadAnalysis5} apply reimplemented analysis selections to simulated events. \textsc{SModelS}~\cite{SModelS} compares simplified-model topologies with published constraints, while \textsc{Contur} uses measurements implemented in \textsc{Rivet}~\cite{Rivet,contur}.
Where statistical models are available, \textsc{pyhf}~\cite{pyhf:2021} evaluates binned likelihoods including correlated uncertainties.
\textsc{GAMBIT} uses \textsc{ColliderBit}~\cite{GAMBIT,ColliderBit} to incorporate collider constraints into global fits alongside non-collider data, as discussed in Sec.~\ref{sec:decoding}.

Table~\ref{tab:collider_limits} collects representative Run~2 results for comparison with the future sensitivities discussed below.


\begin{table}[htbp]
\centering
\small
\caption{Selected experimental constraints. Mass limits give the reach of the 95\% CL exclusions for the specified benchmarks. The gluino and squark benchmarks assume a massless neutralino. ALP bounds use each experiment's coupling convention. The dark photon results include fixed-target data.}
\label{tab:collider_limits}

\setlength{\tabcolsep}{4pt}
\begin{tabular}{@{}l l l l@{}}
\hline
Scenario & Channel/topology & Representative limit & Refs \\
\hline

Gluino (SUSY) & jets + MET & $m_{\tilde g}>2.30$~TeV
& \cite{ATLAS:2020syg} \\

Squark (1st/2nd gen.) & jets + MET & $m_{\tilde q}>1.85$~TeV
& \cite{ATLAS:2020syg} \\

Electroweakinos (SUSY EW sector) & multileptons + MET & 0.3--1.45~TeV, depending on decays
& \cite{CMS:2021cox} \\

Chargino (wino-like) & disappearing tracks & 660~GeV (predicted lifetime)
& \cite{ATLAS:2022rme} \\

Vector mediator & jets + MET & 1.95~TeV ($g_q=0.25$, $g_\chi=1$)
& \cite{CMS:2021far} \\

Inert 2HDM & mono-jet / multi-$\ell$ + MET & depends on splittings and portal coupling & \cite{Belyaev:2016lok,Belyaev:2018ext}
\\
Dark photon $A'$ & visible/invisible & $\epsilon \sim 10^{-3}$--$10^{-4}$ 
& \cite{BaBar:2014zli,NA64:2019imj} \\

$Z'$ (SSM) & $\ell^+\ell^-$ & 5.15~TeV (CMS)
& \cite{CMS:2021ctt} \\
$W'$ (SSM) & $\ell\nu$ & 5.7~TeV (CMS) & \cite{CMS:LeptonMET} \\

Charged vector (HVT) & $WZ$ & 3.9 / 4.3~TeV (A / B)
& \cite{ATLAS:WZsemileptonic} \\

VLL (third-generation doublet) & multileptons & up to 1045~GeV (CMS) & \cite{CMS:multileptons} \\
VLQ $T,B$ & $Wb$, $Zt$, $Ht$ or $Wt$, $Zb$, $Hb$ & up to 1.54 / 1.56~TeV (CMS)
& \cite{CMS:2022fck} \\

Leptoquark (scalar) & pair, $\tau b$ & 1.46~TeV ($\mathrm{BR}=1$)
& \cite{ATLAS:2023bta} \\

Leptoquark (vector) & pair, $\mu b$ & 2.12~TeV ($\mathrm{BR}=1$)
& \cite{CMS:2024lqvec} \\

Large extra dimensions (ADD) & jets + MET & $M_D>5.2$--$10.7$~TeV ($n=7$ to 2)
& \cite{CMS:2021far} \\

KK graviton (RS, $k/\overline{M}_{\rm Pl}=0.1$) 
& $\ell^+\ell^-$ & $m_{G^{(1)}}>4.78$~TeV
& \cite{CMS:2021ctt} \\

Black holes (semiclassical) & high multiplicity, $S_T$ & thresholds up to 10.1~TeV
& \cite{CMS:2018BH} \\

Axion-like particle & $pp\to p+\gamma\gamma+X$ & $f^{-1}$ limits of 0.04--0.09~TeV$^{-1}$ (ATLAS)
& \cite{ATLAS:2023zfc} \\
& PbPb, $\gamma\gamma$ & $g_{a\gamma}$ limits of 0.1--0.4~TeV$^{-1}$ (CMS) & \cite{CMS:2024bnt} \\

Neutral scalars (MSSM) & $\tau\tau$ & 350~GeV or higher, depending on $\tan\beta$
& \cite{CMS:2022goy} \\

Long-lived particles & displaced vertices & mass and lifetime dependent
& \cite{ATLAS:2022izx,CMS:2021sch} \\

\hline
\end{tabular}
\end{table}

\subsection{Future prospects for collider searches}
\label{subsec:future_prospects}

The prospects for discovering new physics depend on what limits
the sensitivity of a given search. For a heavy resonance the main
limitation may be the small parton luminosity at large invariant
mass. For a weakly coupled particle it may be the production rate
or the probability that it decays inside the detector. For virtual
effects of new particles it may be the precision with which an SM
observable can be predicted and measured. These considerations
determine the relative merits of increasing the energy, accumulating
more data and improving the performance of the detectors.

\paragraph{The High-Luminosity LHC.}
The reference scenario for the High-Luminosity LHC (HL-LHC) assumes
$\sqrt{s}=14$~TeV and an integrated luminosity of 3~ab$^{-1}$ per
experiment~\cite{HLLHC:YR4,CidVidal:HL,ATLASCMS:Phase2}. For a given
cross section this corresponds to more than twenty times the number of
events in the full Run~2 sample. The gain in sensitivity depends on the
background and its uncertainty. In the absence of background the upper
limit on a cross section scales approximately as $1/{\cal L}_{\rm int}$.
For a statistically limited search with a large background it scales
as $1/\sqrt{{\cal L}_{\rm int}}$. Systematic uncertainties can substantially
reduce this gain.

The importance of the mass spectrum is illustrated in
Table~\ref{tab:collider_limits_future}. For gluino pair production with
$\tilde g\to q\bar q\tilde\chi_1^0$, the projected exclusion extends to
3.2~TeV for a massless neutralino. With the same production mechanism
and decay mode, but a gluino--neutralino mass difference of only
10~GeV, the reach falls to 1.5~TeV~\cite{EPPSU:Briefing}.
In the latter case the jets from the gluino decays are soft and the
acceptance depends strongly on initial-state radiation.

For nearly pure winos and higgsinos the lifetime of the charged state
is particularly important. Disappearing-track searches at the HL-LHC
are projected to exclude masses up to about 830 and 300~GeV,
respectively, for the corresponding radiative mass
splittings~\cite{EPPSU:Briefing}. For long-lived gluinos decaying to
quarks and a 100~GeV neutralino, a displaced-vertex analysis gives a
projected discovery reach of up to 2.8~TeV for lifetimes between
0.1 and 10~ns~\cite{ATLASCMS:Phase2}.

For extended Higgs sectors (Sec.~\ref{subsec:scalars}), direct searches
for additional Higgs bosons in $\tau^+\tau^-$, $t\bar t$ and diboson
final states will be complemented by measurements of the couplings
and searches for exotic decays of the 125~GeV Higgs boson. The relative
importance of the different channels depends on the Yukawa couplings,
the mixing angles and the opening of cascade decays~\cite{CidVidal:HL}.

For dark matter and electroweak multiplets (Sec.~\ref{subsec:dm}), HL-LHC
mono-jet and mono-photon searches will improve vector-mediator limits into the
multi-TeV range~\cite{CidVidal:HL}. VBF+MET channels and
multilepton signatures from inert-doublet and higgsino-like multiplets will
probe higher masses. In inert-doublet models~\cite{Belyaev:2016lok,Belyaev:2018ext},
the sensitivity depends on the Higgs-portal coupling and the mass splittings.
For compressed spectra, improvements in soft-object
reconstruction and triggering are particularly relevant.

For heavy vector bosons (Sec.~\ref{subsec:zprime}), the projected
ATLAS exclusion reaches 6.5~TeV for an SSM $Z'$ in the combined
dielectron and dimuon channels and 7.9~TeV for an SSM $W'$ in the
$\ell\nu$ channel~\cite{ATLASCMS:Phase2}. A search for scalar
leptoquarks decaying to $t\mu$ or $t\tau$ illustrates the role of
branching fractions. Varying their relative contributions changes
the projected CMS exclusion reach from about 1.4 to 1.9~TeV and
the discovery reach from 1.2 to 1.7~TeV~\cite{ATLASCMS:Phase2}.

For vector-like quarks and leptons (Sec.~\ref{subsec:vlq}), pair
production probes the mass and gauge quantum numbers. Single
production provides additional information on their mixing with
SM fermions~\cite{Belyaev:2021zgq,CidVidal:HL}.

For ALPs (Sec.~\ref{subsec:alp}), the projected gain in coupling sensitivity
depends on the production mechanism, branching fractions and ALP lifetime.
Precision timing and calorimetry upgrades will significantly improve both prompt
and displaced ALP searches.

For extra dimensions (Sec.~\ref{subsec:extra_dimensions}), higher integrated
luminosity would extend searches for graviton emission, resonances and
high-multiplicity events. The reach in $M_D$ depends in particular on the
number of extra dimensions and the treatment of momentum transfers near
the cutoff.

In the SMEFT interpretation of precision measurements, the gain from
more data depends on the directions in the space of Wilson coefficients
constrained by the new observables. In particular, differential measurements
can separate contributions which largely cancel in integrated
rates~\cite{Ellis:2020unq,deBlas:2019rxi}.

\paragraph{A 100~TeV proton--proton collider.}
The gain in parton luminosity in going from 14 to 100~TeV is largest
for the production of very heavy states. The FCC-hh studies therefore
provide a useful illustration of the effect of increasing the
centre-of-mass energy~\cite{FCC:Hadron,Golling:100TeV}.
For a massless neutralino, the projected exclusion reach for gluinos
decaying to light quarks and a neutralino increases from 3.2 to
17~TeV in the scenarios of Table~\ref{tab:collider_limits_future}.
The corresponding reach for top squarks decaying to a top quark and
a neutralino increases from 1.7 to 10.8~TeV~\cite{EPPSU:Briefing}.

The detector design can be as important as the beam energy for
electroweak multiplets. In a study at 100~TeV with 30~ab$^{-1}$,
a tracker optimised for short tracks gives a projected $5\sigma$
discovery sensitivity to a 3~TeV wino and a 1~TeV higgsino.
The positions of the innermost tracking layers and the rejection
of spurious tracks at high pile-up are crucial for achieving this
sensitivity~\cite{Saito:Tracks}.

The higher energy also extends the mass range accessible to searches
for heavy Higgs bosons, extra gauge bosons, vector-like quarks,
leptoquarks, composite resonances and Kaluza--Klein excitations.
For states produced singly, the mass reach depends strongly on the
couplings to the initial-state partons and the branching fraction to
the observed final state~\cite{FCC:Hadron,Golling:100TeV}. In searching
for axion-like particles, prompt diphoton searches and detectors
sensitive to displaced decays probe complementary regions of the
mass--coupling plane~\cite{Snowmass:EF9}.

\paragraph{Future electron--positron colliders.}
The ILC~\cite{ILC:2013jhg,Bambade:2019fyw},
CEPC~\cite{CEPCStudyGroup:2018ghi,CEPCStudyGroup:2025kmw} and
FCC-ee~\cite{FCC:2018evy,FCC:2018byv} provide a particularly clean
environment for precision measurements. Consider the process
$e^+e^-\to Zh$. Reconstructing the $Z$ boson gives the recoil mass
\[
 m_{\rm rec}^2=s+m_Z^2-2\sqrt{s}\,E_Z ,
\]
where $E_Z$ is measured in the centre-of-mass frame and radiation
from the incoming beams has been neglected. A peak at $m_h$ can
therefore be observed independently of how the Higgs boson decays.
The inclusive $Zh$ cross section constrains the $hZZ$ coupling,
while comparison with exclusive rates gives access to Higgs branching
fractions, including decays to invisible particles. Together with
precision electroweak data, these measurements constrain virtual effects
of particles beyond the kinematic reach of the collider~\cite{deBlas:2019rxi}.

\paragraph{Muon colliders.}
Muon collider studies have considered centre-of-mass energies from
a few to several tens of TeV~\cite{Delahaye:2019omf,Long:2020wfp,MuonCollider:2022ded}.
At high energies, vector-boson fusion becomes particularly important
for Higgs pair production and the determination of the Higgs
self-coupling. Direct production of heavy scalars, electroweak
multiplets and new gauge bosons provides complementary information.
A distinctive experimental challenge is the background from the
decays of the beam muons.

\paragraph{Dedicated long-lived particle detectors.}
For a particle of proper lifetime $\tau$ and boost $\beta\gamma$,
the probability of decay between distances $L_1$ and $L_2$ along its
trajectory is
\[
 P(L_1,L_2)=\exp[-L_1/(\beta\gamma c\tau)]-
             \exp[-L_2/(\beta\gamma c\tau)] .
\]
The expected number of decays thus depends on the production rate,
the momentum distribution and the position and solid angle of
the detector. This explains the complementarity of the proposed
MATHUSLA~\cite{Curtin:2018mvb}, FASER2~\cite{Ariga:2018uku},
CODEX-b~\cite{CODEX-b:2019jve} and ANUBIS~\cite{Bauer:2019vqk}
experiments with the ATLAS and CMS searches discussed in
Secs.~\ref{subsec:dm} and~\ref{subsec:susy}.

\paragraph{Comparison of projected sensitivities.}
The comparison in Table~\ref{tab:collider_limits_future} uses the
same decay hypotheses at both energies wherever possible. The
projected mass limits for the two collider scenarios include the
effect of the different integrated luminosities. They should also
be distinguished from the masses at which a discovery could be made.

\begin{table}[htbp]
\centering
\small
\caption{Examples of projected 95\% CL exclusion reaches in TeV.
The scenarios assume 14~TeV and 3~ab$^{-1}$ at the HL-LHC and
100~TeV and 30~ab$^{-1}$ at FCC-hh. The supersymmetric benchmarks
refer to pair production with $\chi\equiv\tilde\chi_1^0$ and
$\Delta m$ the parent--neutralino mass difference. The first six
rows follow Figs.~8.6--8.8 of Ref.~\cite{EPPSU:Briefing}. The last
two are ATLAS projections~\cite{ATLASCMS:Phase2}. A dash denotes
a projection not quoted here.}
\label{tab:collider_limits_future}
\begin{tabular}{@{}lllll@{}}
\hline
Particle & Decay & Assumption & HL-LHC & FCC-hh \\
\hline
Gluino & $\tilde g\to q\bar q\chi$ & $m_\chi=0$ & 3.2 & 17.0 \\
Gluino & $\tilde g\to q\bar q\chi$ & $\Delta m=10$~GeV & 1.5 & 7.5$^{*}$ \\
Gluino & $\tilde g\to t\bar t\chi$ & $m_\chi=0$ & 2.5 & 11.0 \\
Squark (first two generations) & $\tilde q\to q\chi$ & $m_\chi=0$ & 3.1$^{*}$ & 10.0 \\
Top squark & $\tilde t_1\to t\chi$ & $m_\chi=0$ & 1.7 & 10.8 \\
Top squark & $c\chi$ or four-body & $\Delta m=5$~GeV & 0.95$^{*}$ & 5.0$^{*}$ \\
$Z'$ & $\ell^+\ell^-$ & SSM & 6.5 & --- \\
$W'$ & $\ell\nu$ & SSM & 7.9 & --- \\
\hline
\multicolumn{5}{@{}l}{\footnotesize $^{*}$Extrapolated sensitivity in the study cited above.}
\end{tabular}
\end{table}

\noindent
An increase in the mass reach of a search is only one aspect of the
physics potential of a future collider. If a new particle is discovered,
measurements of its production and decay in several channels may be
needed to determine its quantum numbers and couplings. We now turn
to this question.

\section{Towards identification of the underlying theory of Nature}
\label{sec:decoding}

Suppose that a new particle has been discovered at the LHC and that
its mass and production rate in a particular channel have been measured.
How far would this take us towards identifying the underlying theory
of Nature? The answer depends on what else can be measured and, equally
importantly, on which other signals the theory predicts.

Consider, for example, a narrow resonance $X$ observed in the dilepton
invariant-mass distribution. The position of the peak determines the
mass of $X$. The area under the signal peak, corrected for acceptance
and efficiency, determines the product of the production cross section
and the branching fraction into leptons. Even if the spin of $X$ is
known, this measurement alone does not determine its couplings to
quarks and leptons.

For the same production process, the ratio of the rates in two decay
channels takes a particularly simple form in the narrow-width
approximation,
\begin{equation}
 \frac{\sigma(pp\to X\to f_1)}{\sigma(pp\to X\to f_2)}
 =\frac{\mathrm{BR}(X\to f_1)}{\mathrm{BR}(X\to f_2)}
 =\frac{\Gamma(X\to f_1)}{\Gamma(X\to f_2)} .
\end{equation}
Both the production cross section and the total width cancel.
For a $Z'$ boson, comparison of the dijet and dilepton rates therefore
constrains the relative strengths of the couplings to quarks and
leptons. An upper limit in the dijet channel is already useful for
this purpose. The rapidity distribution of the resonance and the
angular distribution of its decay products provide further information
on the quark flavour content of the initial state and the chiral
structure of the couplings~\cite{Langacker:2008yv,Accomando:2010fz}.
Thus two models which describe the same dilepton peak can make quite
different predictions for other observables.

\paragraph{From models to data and back.}
The comparison becomes more involved when several particles
contribute to the same final state or when a decay chain contains
invisible particles. In this case one needs to evaluate a set of
correlated predictions for each point in the parameter space of a
model. The High Energy Physics Model DataBase (HEPMDB)~\cite{HEPMDB}
provides a repository of model implementations. These can be used
with matrix-element generators such as \textsc{CalcHEP}~\cite{CalcHEP}
and \textsc{MadGraph5\_aMC@NLO}~\cite{MadGraph5}. For models with
a dark matter candidate, \textsc{micrOMEGAs}~\cite{micrOMEGAs}
allows one to calculate the relic density, for standard and
non-standard cosmological scenarios, and observables relevant
to direct and indirect detection.

\paragraph{Recasting, likelihoods, and global inference.}
The methods discussed in Sec.~\ref{subsec:run2_anomalies} allow
one to apply existing collider analyses to each of the competing
models. An important requirement is that the same values of the
masses and couplings be used in all channels. Fitting each channel
independently would lose precisely the correlations which could
distinguish one theory from another. In constructing a combined
likelihood one must account for common systematic uncertainties
and avoid counting the same events twice.

\paragraph{Collider and non-collider data.}
The possible discovery of a dark matter candidate illustrates the
importance of extending this comparison beyond colliders. A particle
which escapes a detector need only be sufficiently long-lived on the
scale of that experiment. Identifying it with the dark matter of the
Universe requires stability on cosmological time scales and a
production mechanism consistent with the observed abundance.
If the particle is a thermal relic and accounts for all of the dark
matter, the relic density inferred from cosmological data~\cite{Planck:2018vyg}
provides a further constraint on its annihilation cross section.
If it constitutes only a fraction of the dark matter, the interpretation
of both the relic density and direct detection limits changes.

\paragraph{The role of computational methods.}
In a theory with many free parameters, event generation and detector
simulation for each parameter point can become the most time-consuming
part of the analysis. High-performance computing allows these
calculations to be performed in parallel. Machine learning can help
select the points at which two models make significantly different
predictions, or interpolate between simulated points. The accuracy
of such an interpolation needs to be tested, particularly close to
production and decay thresholds where the dominant signatures may
change rapidly.

\begin{figure*}[t]
\centering
\begin{tikzpicture}[remember picture,overlay]
  \node[opacity=0.4,inner sep=0pt,anchor=center]
    at (0,-5.1) {\includegraphics[width=0.71\textwidth,height=0.61\textwidth]{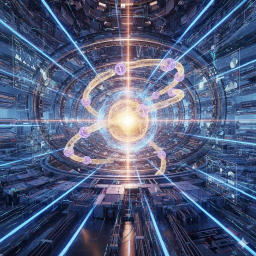}};
\end{tikzpicture}

\vspace*{0cm}

\begin{tikzpicture}[
  font=\small,
  every node/.style={align=center,rounded corners,minimum width=27mm,minimum height=10mm},
  arrow/.style={
    -{Latex[length=3mm]},
    line width=0.5mm,
    draw=black
  },
  theory/.style={fill=blue!15,draw},
  sim/.style={fill=cyan!15,draw},
  data/.style={fill=orange!15,draw},
  inf/.style={fill=green!15,draw},
  ai/.style={fill=purple!15,draw},
  hpc/.style={fill=teal!15,draw}
]

\node[circle,draw,fill=white,minimum width=25mm] (hepmdb)
{HEPMDB\\Model/Signature Hub};

\node[theory] (theory) [above=27mm of hepmdb] {Theory\\Frameworks};
\node[sim]    (sim)    [above right=17mm and 23mm of hepmdb] {Simulation,\\Analysis\\and Recasting};
\node[data]   (data)   [below right=17mm and 23mm of hepmdb] {Experimental\\Data};
\node[inf]    (inf)    [below=27mm of hepmdb] {Inference\\and Likelihoods};
\node[ai]     (ai)     [below left=17mm and 23mm of hepmdb] {ML-Assisted\\Optimisation};
\node[hpc]    (hpc)    [above left=17mm and 23mm of hepmdb] {HPC\\Resources};

\draw[arrow] (theory) -- (sim);
\draw[arrow] (sim) -- (data);
\draw[arrow] (data) -- (inf);
\draw[arrow] (inf) -- (ai);
\draw[arrow] (ai) -- (hpc);
\draw[arrow] (hpc) -- (theory);

\foreach \n in {theory,sim,data,inf,ai,hpc}{
  \draw[arrow, dash pattern=on 4pt off 4pt] (\n) -- (hepmdb);
  \draw[arrow, dash pattern=on 4pt off 4pt] (hepmdb) -- (\n);
}

\end{tikzpicture}

\caption{A possible strategy for identifying the underlying theory
of Nature. The solid arrows illustrate the successive stages of
model testing. The dashed arrows indicate how model implementations,
predicted signatures and experimental constraints could be shared
through the HEPMDB~\cite{HEPMDB}.}
\label{fig:decoding_workflow_color}
\end{figure*}
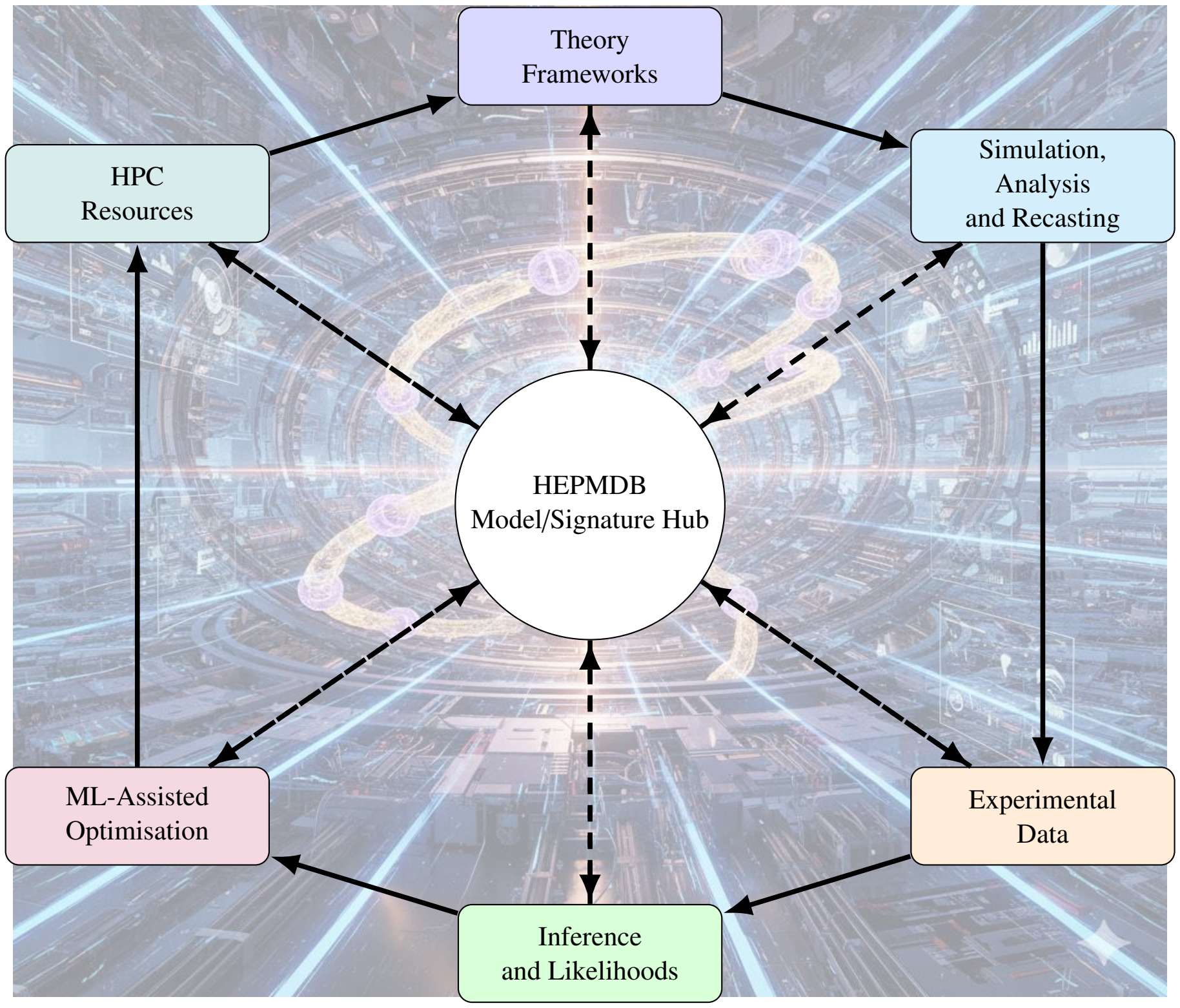

Figure~\ref{fig:decoding_workflow_color} illustrates how these
calculations can be organised around a common database of models
and signatures. A fit to the available data identifies the regions
of parameter space which remain viable. The predictions in these
regions can then be used to design the next experimental test.

\section{Conclusions}
\label{sec:conclusions}

Measurements of the properties of the Higgs boson have extended the
experimental tests of the SM to the scalar sector. The origin of neutrino masses,
the nature of dark matter, the baryon asymmetry of the Universe and the
stability of the electroweak scale provide compelling reasons to
continue the search for new physics.

The LHC Run~2 searches reviewed in this contribution have established
stringent constraints on a wide range of BSM scenarios. For particles
with sizeable production cross sections and characteristic decay
modes, the mass limits extend well into the multi-TeV region. At the
same time, particles with substantially smaller masses can still
evade detection if their couplings are weak, if the mass spectrum is
compressed or if they decay far from the interaction point. The
phenomenological implications of a mass limit therefore depend on
the assumptions under which it was obtained.

The High-Luminosity LHC and future hadron and lepton colliders will
extend these studies through direct searches and precision measurements.
An equally important question is how to interpret a discovery. A model
which reproduces an observed signal in one channel may already be
excluded by the absence of a signal in another. Conversely, the same
set of parameters may account for several seemingly unrelated
observations. Establishing such correlations, both among collider
signatures and between collider, astrophysical and cosmological
observations, will be central to identifying the underlying theory
of Nature.


\section*{Acknowledgements}
I would like to thank Douglas Ross, Lydia Shcheglova, and Anatoly Solomin for insightful discussions.
I acknowledge support from the STFC Consolidated Grant ST/L000296/1 and from the Leverhulme Trust Grant RPG-2022-057.

\bibliographystyle{unsrt}
\bibliography{references}

\begin{thebibliography}{100}

\bibitem{ATLAS:2012yve}
Georges Aad et~al.
\newblock {Observation of a new particle in the search for the Standard Model
  Higgs boson with the ATLAS detector at the LHC}.
\newblock {\em Phys. Lett. B}, 716:1--29, 2012.

\bibitem{CMS:2012qbp}
Serguei Chatrchyan et~al.
\newblock {Observation of a New Boson at a Mass of 125 GeV with the CMS
  Experiment at the LHC}.
\newblock {\em Phys. Lett. B}, 716:30--61, 2012.

\bibitem{CMS:2022dwd}
Armen Tumasyan et~al.
\newblock {A portrait of the Higgs boson by the CMS experiment ten years after
  the discovery.}
\newblock {\em Nature}, 607(7917):60--68, 2022.
\newblock [Erratum: Nature 623, E4 (2023)].

\bibitem{Planck:2018vyg}
N.~Aghanim et~al.
\newblock {Planck 2018 results. VI. Cosmological parameters}.
\newblock {\em Astron. Astrophys.}, 641:A6, 2020.
\newblock [Erratum: Astron.Astrophys. 652, C4 (2021)].

\bibitem{Minkowski:1977sc}
Peter Minkowski.
\newblock {$\mu \to e\gamma$ at a Rate of One Out of $10^{9}$ Muon Decays?}
\newblock {\em Phys. Lett. B}, 67:421--428, 1977.

\bibitem{Mohapatra:1979ia}
Rabindra~N. Mohapatra and Goran Senjanovic.
\newblock {Neutrino Mass and Spontaneous Parity Nonconservation}.
\newblock {\em Phys. Rev. Lett.}, 44:912, 1980.

\bibitem{GellMann:1980vs}
Murray Gell-Mann, Pierre Ramond, and Richard Slansky.
\newblock {Complex Spinors and Unified Theories}.
\newblock {\em Conf. Proc. C}, 790927:315--321, 1979.

\bibitem{Yanagida:1979as}
Tsutomu Yanagida.
\newblock {Horizontal gauge symmetry and masses of neutrinos}.
\newblock {\em Conf. Proc. C}, 7902131:95--99, 1979.

\bibitem{Mohapatra:1986bd}
R.~N. Mohapatra and J.~W.~F. Valle.
\newblock {Neutrino Mass and Baryon Number Nonconservation in Superstring
  Models}.
\newblock {\em Phys. Rev. D}, 34:1642, 1986.

\bibitem{Bernabeu:1987gr}
J.~Bernabeu, A.~Santamaria, J.~Vidal, A.~Mendez, and J.~W.~F. Valle.
\newblock {Lepton Flavor Nonconservation at High-Energies in a Superstring
  Inspired Standard Model}.
\newblock {\em Phys. Lett. B}, 187:303--308, 1987.

\bibitem{Zee:1980ai}
A.~Zee.
\newblock {A Theory of Lepton Number Violation, Neutrino Majorana Mass, and
  Oscillation}.
\newblock {\em Phys. Lett. B}, 93:389--393, 1980.

\bibitem{Ma:2006km}
Ernest Ma.
\newblock {Verifiable radiative seesaw mechanism of neutrino mass and dark
  matter}.
\newblock {\em Phys. Rev. D}, 73:077301, 2006.

\bibitem{Aoyama:2020ynm}
T.~Aoyama et~al.
\newblock {The anomalous magnetic moment of the muon in the Standard Model}.
\newblock {\em Phys. Rept.}, 887:1--166, 2020.

\bibitem{Muong-2:2025xyk}
D.~P. Aguillard et~al.
\newblock {Measurement of the Positive Muon Anomalous Magnetic Moment to
  127~ppb}.
\newblock {\em Phys. Rev. Lett.}, 135(10):101802, 2025.

\bibitem{Muong-2:2006rrc}
G.~W. Bennett et~al.
\newblock {Final Report of the Muon E821 Anomalous Magnetic Moment Measurement
  at BNL}.
\newblock {\em Phys. Rev. D}, 73:072003, 2006.

\bibitem{CMD-3:2023alj}
F.~V. Ignatov et~al.
\newblock {Measurement of the
  ${e}^{+}{e}^{\ensuremath{-}}\ensuremath{\rightarrow}{\ensuremath{\pi}}^{+}{\ensuremath{\pi}}^{\ensuremath{-}}$
  cross section from threshold to 1.2 GeV with the CMD-3 detector}.
\newblock {\em Phys. Rev. D}, 109(11):112002, 2024.

\bibitem{Borsanyi:2020mff}
Sz. Borsanyi et~al.
\newblock {Leading hadronic contribution to the muon magnetic moment from
  lattice QCD}.
\newblock {\em Nature}, 593(7857):51--55, 2021.

\bibitem{Aliberti:2025WP}
R.~Aliberti et~al.
\newblock {The anomalous magnetic moment of the muon in the Standard Model: an
  update}.
\newblock {\em Phys. Rept.}, 1143:1--158, 2025.

\bibitem{LHCb:2014vgu}
Roel Aaij et~al.
\newblock {Test of lepton universality using $B^{+}\rightarrow
  K^{+}\ell^{+}\ell^{-}$ decays}.
\newblock {\em Phys. Rev. Lett.}, 113:151601, 2014.

\bibitem{LHCb:2017avl}
R.~Aaij et~al.
\newblock {Test of lepton universality with $B^{0} \rightarrow
  K^{*0}\ell^{+}\ell^{-}$ decays}.
\newblock {\em JHEP}, 08:055, 2017.

\bibitem{LHCb:2022qnv}
R.~Aaij et~al.
\newblock {Test of lepton universality in $b \rightarrow s \ell^+ \ell^-$
  decays}.
\newblock {\em Phys. Rev. Lett.}, 131(5):051803, 2023.

\bibitem{LHCb:2022vje}
R.~Aaij et~al.
\newblock {Measurement of lepton universality parameters in $B^+\to
  K^+\ell^+\ell^-$ and $B^0\to K^{*0}\ell^+\ell^-$ decays}.
\newblock {\em Phys. Rev. D}, 108(3):032002, 2023.

\bibitem{HFLAV:2023averages}
Sw. Banerjee et~al.
\newblock {Averages of $b$-hadron, $c$-hadron, and $\tau$-lepton properties as
  of 2023}.
\newblock {\em Phys. Rev. D}, 113:012008, 2026.

\bibitem{Martin:1997ns}
Stephen~P. Martin.
\newblock {A Supersymmetry primer}.
\newblock {\em Adv. Ser. Direct. High Energy Phys.}, 18:1--98, 1998.

\bibitem{ArkaniHamed:2001nc}
Nima Arkani-Hamed, Andrew~G. Cohen, and Howard Georgi.
\newblock {Electroweak symmetry breaking from dimensional deconstruction}.
\newblock {\em Phys. Lett. B}, 513:232--240, 2001.

\bibitem{Weinberg:TC1976}
Steven Weinberg.
\newblock {Implications of dynamical symmetry breaking}.
\newblock {\em Phys. Rev. D}, 13:974--996, 1976.

\bibitem{Susskind:1978ms}
Leonard Susskind.
\newblock {Dynamics of Spontaneous Symmetry Breaking in the Weinberg-Salam
  Theory}.
\newblock {\em Phys. Rev. D}, 20:2619--2625, 1979.

\bibitem{Eichten:1979ah}
Estia Eichten and Kenneth~D. Lane.
\newblock {Dynamical Breaking of Weak Interaction Symmetries}.
\newblock {\em Phys. Lett. B}, 90:125--130, 1980.

\bibitem{Farhi:1980xs}
Edward Farhi and Leonard Susskind.
\newblock {Technicolor}.
\newblock {\em Phys. Rept.}, 74:277, 1981.

\bibitem{Graham:2015cka}
Peter~W. Graham, David~E. Kaplan, and Surjeet Rajendran.
\newblock {Cosmological Relaxation of the Electroweak Scale}.
\newblock {\em Phys. Rev. Lett.}, 115(22):221801, 2015.

\bibitem{Chacko:2005pe}
Z.~Chacko, Hock-Seng Goh, and Roni Harnik.
\newblock {The Twin Higgs: Natural electroweak breaking from mirror symmetry}.
\newblock {\em Phys. Rev. Lett.}, 96:231802, 2006.

\bibitem{Froggatt:1978nt}
C.~D. Froggatt and Holger~Bech Nielsen.
\newblock {Hierarchy of Quark Masses, Cabibbo Angles and CP Violation}.
\newblock {\em Nucl. Phys. B}, 147:277--298, 1979.

\bibitem{Altarelli:2010gt}
Guido Altarelli and Ferruccio Feruglio.
\newblock {Discrete Flavor Symmetries and Models of Neutrino Mixing}.
\newblock {\em Rev. Mod. Phys.}, 82:2701--2729, 2010.

\bibitem{Agashe:2013kxa}
Kaustubh Agashe, Aleksandr Azatov, and Lijun Zhu.
\newblock {Flavor Violation Tests of Warped/Composite SM in the Two-Site
  Approach}.
\newblock {\em Phys. Rev. D}, 79:056006, 2009.

\bibitem{Ishimori:2012zz}
Hajime Ishimori et~al.
\newblock {An introduction to non-Abelian discrete symmetries for particle
  physicists}.
\newblock {\em Lect. Notes Phys.}, 858:1--227, 2012.

\bibitem{Dimopoulos:1981yj}
S.~Dimopoulos, S.~Raby, and Frank Wilczek.
\newblock {Supersymmetry and the Scale of Unification}.
\newblock {\em Phys. Rev. D}, 24:1681--1683, 1981.

\bibitem{Amaldi:1991cn}
Ugo Amaldi, Wim de~Boer, and Hermann Furstenau.
\newblock {Comparison of grand unified theories with electroweak and strong
  coupling constants measured at LEP}.
\newblock {\em Phys. Lett. B}, 260:447--455, 1991.

\bibitem{Georgi:1974sy}
H.~Georgi and S.~L. Glashow.
\newblock {Unity of All Elementary Particle Forces}.
\newblock {\em Phys. Rev. Lett.}, 32:438--441, 1974.

\bibitem{ArkaniHamed:1998rs}
Nima Arkani-Hamed, Savas Dimopoulos, and G.~R. Dvali.
\newblock {The Hierarchy problem and new dimensions at a millimeter}.
\newblock {\em Phys. Lett. B}, 429:263--272, 1998.

\bibitem{Randall:1999ee}
Lisa Randall and Raman Sundrum.
\newblock {A Large mass hierarchy from a small extra dimension}.
\newblock {\em Phys. Rev. Lett.}, 83:3370--3373, 1999.

\bibitem{Weinberg:Gravity1979}
Steven Weinberg.
\newblock {Ultraviolet divergences in quantum theories of gravitation}.
\newblock In S.~W. Hawking and W.~Israel, editors, {\em General Relativity: An
  Einstein Centenary Survey}, pages 790--831. Cambridge University Press, 1979.

\bibitem{Crewther:1979pi}
R.~J. Crewther, P.~Di~Vecchia, G.~Veneziano, and E.~Witten.
\newblock {Chiral Estimate of the Electric Dipole Moment of the Neutron in
  Quantum Chromodynamics}.
\newblock {\em Phys. Lett. B}, 88:123--127, 1979.

\bibitem{Peccei:1977hh}
R.~D. Peccei and Helen~R. Quinn.
\newblock {CP Conservation in the Presence of Instantons}.
\newblock {\em Phys. Rev. Lett.}, 38:1440--1443, 1977.

\bibitem{Weinberg:1977ma}
Steven Weinberg.
\newblock {A New Light Boson?}
\newblock {\em Phys. Rev. Lett.}, 40:223--226, 1978.

\bibitem{Wilczek:1977pj}
Frank Wilczek.
\newblock {Problem of Strong $P$ and $T$ Invariance in the Presence of
  Instantons}.
\newblock {\em Phys. Rev. Lett.}, 40:279--282, 1978.

\bibitem{Linde:1983gd}
Andrei~D. Linde.
\newblock {Chaotic Inflation}.
\newblock {\em Phys. Lett. B}, 129:177--181, 1983.

\bibitem{Guth:1980zm}
Alan~H. Guth.
\newblock {The Inflationary Universe: A Possible Solution to the Horizon and
  Flatness Problems}.
\newblock {\em Phys. Rev. D}, 23:347--356, 1981.

\bibitem{Baer:2006rs}
H.~Baer and X.~Tata.
\newblock {\em {Weak scale supersymmetry: From superfields to scattering
  events}}.
\newblock Cambridge University Press, 5 2006.

\bibitem{Nilles:1983ge}
Hans~Peter Nilles.
\newblock {Supersymmetry, Supergravity and Particle Physics}.
\newblock {\em Phys. Rept.}, 110:1--162, 1984.

\bibitem{Aaboud:2018mna}
Morad Aaboud et~al.
\newblock {Search for squarks and gluinos in final states with hadronically
  decaying $\tau$-leptons, jets, and missing transverse momentum using $pp$
  collisions at $\sqrt{s}$ = 13 TeV with the ATLAS detector}.
\newblock {\em Phys. Rev. D}, 99(1):012009, 2019.

\bibitem{Kaplan:1983fs}
David~B. Kaplan and Howard Georgi.
\newblock {SU(2) x U(1) Breaking by Vacuum Misalignment}.
\newblock {\em Phys. Lett. B}, 136:183--186, 1984.

\bibitem{Contino:2010rs}
Roberto Contino.
\newblock {The Higgs as a Composite Nambu-Goldstone Boson}.
\newblock In {\em {Theoretical Advanced Study Institute in Elementary Particle
  Physics}: {Physics of the Large and the Small}}, pages 235--306, 2011.

\bibitem{Appelquist:1986an}
Thomas~W. Appelquist, Dimitra Karabali, and L.~C.~R. Wijewardhana.
\newblock {Chiral Hierarchies and the Flavor Changing Neutral Current Problem
  in Technicolor}.
\newblock {\em Phys. Rev. Lett.}, 57:957, 1986.

\bibitem{Sannino:2009za}
Francesco Sannino.
\newblock {Conformal Dynamics for TeV Physics and Cosmology}.
\newblock {\em Acta Phys. Polon. B}, 40:3533--3743, 2009.

\bibitem{Branco:2011iw}
G.~C. Branco, P.~M. Ferreira, L.~Lavoura, M.~N. Rebelo, Marc Sher, and Joao~P.
  Silva.
\newblock {Theory and phenomenology of two-Higgs-doublet models}.
\newblock {\em Phys. Rept.}, 516:1--102, 2012.

\bibitem{Craig:2013hca}
Nathaniel Craig, Jamison Galloway, and Scott Thomas.
\newblock {Searching for Signs of the Second Higgs Doublet}.
\newblock arXiv:1305.2424, 5 2013.

\bibitem{Haber:2015pua}
Howard~E. Haber and Oscar St{\fontencoding{T1}\selectfont\aa}l.
\newblock {New LHC benchmarks for the $\mathcal{CP}$ -conserving
  two-Higgs-doublet model}.
\newblock {\em Eur. Phys. J. C}, 75(10):491, 2015.
\newblock [Erratum: Eur.Phys.J.C 76, 312 (2016)].

\bibitem{Keus:2013hya}
Venus Keus, Stephen~F. King, and Stefano Moretti.
\newblock {Three-Higgs-doublet models: symmetries, potentials and Higgs boson
  masses}.
\newblock {\em JHEP}, 01:052, 2014.

\bibitem{Keus:2014jha}
Venus Keus, Stephen~F. King, Stefano Moretti, and Dorota Sokolowska.
\newblock {Dark Matter with Two Inert Doublets plus One Higgs Doublet}.
\newblock {\em JHEP}, 11:016, 2014.

\bibitem{Schabinger:2005ei}
Robert~M. Schabinger and James~D. Wells.
\newblock {A Minimal spontaneously broken hidden sector and its impact on Higgs
  boson physics at the large hadron collider}.
\newblock {\em Phys. Rev. D}, 72:093007, 2005.

\bibitem{Patt:2006fw}
Brian Patt and Frank Wilczek.
\newblock {Higgs-field portal into hidden sectors}.
\newblock arXiv:hep-ph/0605188, 5 2006.

\bibitem{Robens:2015gla}
Tania Robens and Tim Stefaniak.
\newblock {Status of the Higgs Singlet Extension of the Standard Model after
  LHC Run 1}.
\newblock {\em Eur. Phys. J. C}, 75:104, 2015.

\bibitem{Aguilar-Saavedra:2013qpa}
J.~A. Aguilar-Saavedra, R.~Benbrik, S.~Heinemeyer, and M.~P{\'e}rez-Victoria.
\newblock {Handbook of vectorlike quarks: Mixing and single production}.
\newblock {\em Phys. Rev. D}, 88(9):094010, 2013.

\bibitem{DeSimone:2012fs}
Andrea De~Simone, Oleksii Matsedonskyi, Riccardo Rattazzi, and Andrea Wulzer.
\newblock {A First Top Partner Hunter's Guide}.
\newblock {\em JHEP}, 04:004, 2013.

\bibitem{Belyaev:2021zgq}
Alexander Belyaev, R.~Sekhar Chivukula, Benjamin Fuks, Elizabeth~H. Simmons,
  and Xing Wang.
\newblock {Vectorlike top quark production via a chromomagnetic moment at the
  LHC}.
\newblock {\em Phys. Rev. D}, 104(9):095024, 2021.

\bibitem{Jungman:1995df}
Gerard Jungman, Marc Kamionkowski, and Kim Griest.
\newblock {Supersymmetric dark matter}.
\newblock {\em Phys. Rept.}, 267:195--373, 1996.

\bibitem{Belyaev:2022mc}
Alexander Belyaev, Giacomo Cacciapaglia, Daniel Locke, and Alexander Pukhov.
\newblock {Minimal consistent Dark Matter models for systematic experimental
  characterisation: fermion Dark Matter}.
\newblock {\em JHEP}, 10:014, 2022.

\bibitem{Hochberg:2014dra}
Yonit Hochberg, Eric Kuflik, Tomer Volansky, and Jay~G. Wacker.
\newblock {Mechanism for Thermal Relic Dark Matter of Strongly Interacting
  Massive Particles}.
\newblock {\em Phys. Rev. Lett.}, 113:171301, 2014.

\bibitem{Hall:2009bx}
Lawrence~J. Hall, Karsten Jedamzik, John March-Russell, and Stephen~M. West.
\newblock {Freeze-In Production of FIMP Dark Matter}.
\newblock {\em JHEP}, 03:080, 2010.

\bibitem{Zurek:2013wia}
Kathryn~M. Zurek.
\newblock {Asymmetric Dark Matter: Theories, Signatures, and Constraints}.
\newblock {\em Phys. Rept.}, 537:91--121, 2014.

\bibitem{Kusenko:2009up}
Alexander Kusenko.
\newblock {Sterile neutrinos: The Dark side of the light fermions}.
\newblock {\em Phys. Rept.}, 481:1--28, 2009.

\bibitem{Belyaev:2022shr}
Alexander Belyaev, Aldo Deandrea, Stefano Moretti, Luca Panizzi, Douglas~A.
  Ross, and Nakorn Thongyoi.
\newblock {Fermionic portal to vector dark matter from a new gauge sector}.
\newblock {\em Phys. Rev. D}, 108(9):095001, 2023.

\bibitem{Belyaev:2022zjx}
Alexander Belyaev, Aldo Deandrea, Stefano Moretti, Luca Panizzi, Douglas~A.
  Ross, and Nakorn Thongyoi.
\newblock {A fermionic portal to a non-abelian dark sector}.
\newblock {\em Front. in Phys.}, 12:1339886, 2024.

\bibitem{Essig:2013lka}
Rouven Essig et~al.
\newblock {Working Group Report: New Light Weakly Coupled Particles}.
\newblock In {\em {Snowmass 2013}: {Snowmass on the Mississippi}}, 10 2013.

\bibitem{Alexander:2016aln}
Jim Alexander et~al.
\newblock {Dark Sectors 2016 Workshop: Community Report}.
\newblock arXiv:1608.08632, 8 2016.

\bibitem{Battaglieri:2017aum}
Marco Battaglieri et~al.
\newblock {US Cosmic Visions: New Ideas in Dark Matter 2017: Community Report}.
\newblock In {\em {U.S. Cosmic Visions: New Ideas in Dark Matter}}, 7 2017.

\bibitem{Curtin:2018mvb}
David Curtin et~al.
\newblock {Long-Lived Particles at the Energy Frontier: The MATHUSLA Physics
  Case}.
\newblock {\em Rept. Prog. Phys.}, 82(11):116201, 2019.

\bibitem{Ariga:2018uku}
Akitaka Ariga et~al.
\newblock {FASER{\textquoteright}s physics reach for long-lived particles}.
\newblock {\em Phys. Rev. D}, 99(9):095011, 2019.

\bibitem{Jaeckel:2010ni}
Joerg Jaeckel and Andreas Ringwald.
\newblock {The Low-Energy Frontier of Particle Physics}.
\newblock {\em Ann. Rev. Nucl. Part. Sci.}, 60:405--437, 2010.

\bibitem{Bauer:2017ris}
Martin Bauer, Matthias Neubert, and Andrea Thamm.
\newblock {Collider Probes of Axion-Like Particles}.
\newblock {\em JHEP}, 12:044, 2017.

\bibitem{Kim:2004kp}
Yoonbai Kim, Chong~Oh Lee, Ilbong Lee, and Jungjai Lee.
\newblock {Brane World of Warp Geometry: An Introductory Review}.
\newblock {\em J. Korean Astron. Soc.}, 37:1--14, 2004.

\bibitem{Fritzsch:1974nn}
Harald Fritzsch and Peter Minkowski.
\newblock {Unified Interactions of Leptons and Hadrons}.
\newblock {\em Annals Phys.}, 93:193--266, 1975.

\bibitem{Langacker:2008yv}
Paul Langacker.
\newblock {The Physics of Heavy $Z^\prime$ Gauge Bosons}.
\newblock {\em Rev. Mod. Phys.}, 81:1199--1228, 2009.

\bibitem{Schechter:1980gr}
J.~Schechter and J.~W.~F. Valle.
\newblock {Neutrino Masses in SU(2) x U(1) Theories}.
\newblock {\em Phys. Rev. D}, 22:2227, 1980.

\bibitem{Cheng:1980qt}
T.~P. Cheng and Ling-Fong Li.
\newblock {Neutrino Masses, Mixings and Oscillations in SU(2) x U(1) Models of
  Electroweak Interactions}.
\newblock {\em Phys. Rev. D}, 22:2860, 1980.

\bibitem{Mohapatra:1980yp}
Rabindra~N. Mohapatra and Goran Senjanovic.
\newblock {Neutrino Masses and Mixings in Gauge Models with Spontaneous Parity
  Violation}.
\newblock {\em Phys. Rev. D}, 23:165, 1981.

\bibitem{Foot:1988aq}
Robert Foot, Hal Lew, X.~G. He, and G.~C. Joshi.
\newblock {Seesaw Neutrino Masses Induced by a Triplet of Leptons}.
\newblock {\em Z. Phys. C}, 44:441, 1989.

\bibitem{Ma:1998dn}
Ernest Ma and D.~P. Roy.
\newblock {Heavy Triplet Leptons and New Gauge Boson}.
\newblock {\em Nucl. Phys. B}, 644:290--302, 2002.

\bibitem{ALEPH:2005ab}
S.~Schael et~al.
\newblock {Precision electroweak measurements on the $Z$ resonance}.
\newblock {\em Phys. Rept.}, 427:257--454, 2006.

\bibitem{LEP:2003aa}
{LEP and SLD Collaborations and Working Groups}.
\newblock {A Combination of preliminary electroweak measurements and
  constraints on the standard model}.
\newblock arXiv:hep-ex/0312023, 12 2003.

\bibitem{CDF:2009hvl}
T.~Aaltonen et~al.
\newblock {Search for large extra dimensions in final states containing one
  photon or jet and large missing transverse energy produced in $p \bar{p}$
  collisions at $\sqrt{s}$ = 1.96-TeV}.
\newblock {\em Phys. Rev. Lett.}, 101:181602, 2008.

\bibitem{D0:2009tgc}
V.~M. Abazov et~al.
\newblock {Search for Large Extra Dimensions in the Monojet + Missing $E_T$
  Channel at D{\O}}.
\newblock {\em Phys. Rev. Lett.}, 90:251802, 2003.

\bibitem{Aad:2008zzm}
G.~Aad et~al.
\newblock {The ATLAS Experiment at the CERN Large Hadron Collider}.
\newblock {\em JINST}, 3:S08003, 2008.

\bibitem{Chatrchyan:2008aa}
S.~Chatrchyan et~al.
\newblock {The CMS Experiment at the CERN LHC}.
\newblock {\em JINST}, 3:S08004, 2008.

\bibitem{Bertolini:2014bba}
Daniele Bertolini, Philip Harris, Matthew Low, and Nhan Tran.
\newblock {Pileup Per Particle Identification}.
\newblock {\em JHEP}, 10:059, 2014.

\bibitem{Khachatryan:2016bia}
Vardan Khachatryan et~al.
\newblock {The CMS trigger system}.
\newblock {\em JINST}, 12(01):P01020, 2017.

\bibitem{Cacciari:2008gp}
Matteo Cacciari, Gavin~P. Salam, and Gregory Soyez.
\newblock {The anti-$k_t$ jet clustering algorithm}.
\newblock {\em JHEP}, 04:063, 2008.

\bibitem{Cacciari:2011ma}
Matteo Cacciari, Gavin~P. Salam, and Gregory Soyez.
\newblock {FastJet User Manual}.
\newblock {\em Eur. Phys. J. C}, 72:1896, 2012.

\bibitem{ATL-PHYS-PUB-2017-013}
{ATLAS Collaboration}.
\newblock {Optimisation and performance studies of the ATLAS $b$-tagging
  algorithms for the 2017-18 LHC run}.
\newblock Technical Report ATL-PHYS-PUB-2017-013, CERN, 2017.

\bibitem{CMS:2017wtu}
A.~M. Sirunyan et~al.
\newblock {Identification of heavy-flavour jets with the CMS detector in pp
  collisions at 13 TeV}.
\newblock {\em JINST}, 13(05):P05011, 2018.

\bibitem{Larkoski:2017jix}
Andrew~J. Larkoski, Ian Moult, and Benjamin Nachman.
\newblock {Jet Substructure at the Large Hadron Collider: A Review of Recent
  Advances in Theory and Machine Learning}.
\newblock {\em Phys. Rept.}, 841:1--63, 2020.

\bibitem{Abercrombie:2015wmb}
Daniel Abercrombie et~al.
\newblock {Dark Matter benchmark models for early LHC Run-2 Searches: Report of
  the ATLAS/CMS Dark Matter Forum}.
\newblock {\em Phys. Dark Univ.}, 27:100371, 2020.

\bibitem{Arcadi:2017kky}
Giorgio Arcadi, Ma{\'\i}ra Dutra, Pradipta Ghosh, Manfred Lindner, Yann
  Mambrini, Mathias Pierre, Stefano Profumo, and Farinaldo~S. Queiroz.
\newblock {The waning of the WIMP? A review of models, searches, and
  constraints}.
\newblock {\em Eur. Phys. J. C}, 78(3):203, 2018.

\bibitem{ATLAS:2021kxv}
Georges Aad et~al.
\newblock {Search for new phenomena in events with an energetic jet and missing
  transverse momentum in $pp$ collisions at $\sqrt {s}$ =13 TeV with the ATLAS
  detector}.
\newblock {\em Phys. Rev. D}, 103(11):112006, 2021.

\bibitem{CMS:2021far}
Armen Tumasyan et~al.
\newblock {Search for new particles in events with energetic jets and large
  missing transverse momentum in proton-proton collisions at $ \sqrt{s} $ = 13
  TeV}.
\newblock {\em JHEP}, 11:153, 2021.

\bibitem{Carpenter:2012rg}
Linda~M. Carpenter, Andrew Nelson, Chase Shimmin, Tim M.~P. Tait, and Daniel
  Whiteson.
\newblock {Collider searches for dark matter in events with a Z boson and
  missing energy}.
\newblock {\em Phys. Rev. D}, 87(7):074005, 2013.

\bibitem{Bell:2012rg}
Nicole~F. Bell, James~B. Dent, Ahmad~J. Galea, Thomas~D. Jacques, Lawrence~M.
  Krauss, and Thomas~J. Weiler.
\newblock {Searching for Dark Matter at the LHC with a Mono-Z}.
\newblock {\em Phys. Rev. D}, 86:096011, 2012.

\bibitem{Carpenter:2013xra}
Linda Carpenter, Anthony DiFranzo, Michael Mulhearn, Chase Shimmin, Sean Tulin,
  and Daniel Whiteson.
\newblock {Mono-Higgs-boson: A new collider probe of dark matter}.
\newblock {\em Phys. Rev. D}, 89(7):075017, 2014.

\bibitem{Belyaev:2016lok}
Alexander Belyaev, Giacomo Cacciapaglia, Igor~P. Ivanov, Felipe Rojas-Abatte,
  and Marc Thomas.
\newblock {Anatomy of the Inert Two Higgs Doublet Model in the light of the LHC
  and non-LHC Dark Matter Searches}.
\newblock {\em Phys. Rev. D}, 97(3):035011, 2018.

\bibitem{ATLAS:2017oal}
Morad Aaboud et~al.
\newblock {Search for long-lived charginos based on a disappearing-track
  signature in pp collisions at $ \sqrt{s}=13 $ TeV with the ATLAS detector}.
\newblock {\em JHEP}, 06:022, 2018.

\bibitem{CMS:2020atg}
Albert~M Sirunyan et~al.
\newblock {Search for disappearing tracks in proton-proton collisions at
  $\sqrt{s} =$ 13 TeV}.
\newblock {\em Phys. Lett. B}, 806:135502, 2020.

\bibitem{Strassler:2006im}
Matthew~J. Strassler and Kathryn~M. Zurek.
\newblock {Echoes of a hidden valley at hadron colliders}.
\newblock {\em Phys. Lett. B}, 651:374--379, 2007.

\bibitem{Deshpande:1977rw}
Nilendra~G. Deshpande and Ernest Ma.
\newblock {Pattern of Symmetry Breaking with Two Higgs Doublets}.
\newblock {\em Phys. Rev. D}, 18:2574, 1978.

\bibitem{ATLAS:2022rme}
Georges Aad et~al.
\newblock {Search for long-lived charginos based on a disappearing-track
  signature using 136 fb$^{-1}$ of pp collisions at $\sqrt{s}$~=~13~TeV with
  the ATLAS detector}.
\newblock {\em Eur. Phys. J. C}, 82(7):606, 2022.

\bibitem{Cohen:2015toa}
Timothy Cohen, Mariangela Lisanti, and Hou~Keong Lou.
\newblock {Semivisible Jets: Dark Matter Undercover at the LHC}.
\newblock {\em Phys. Rev. Lett.}, 115(17):171804, 2015.

\bibitem{ATLAS:2022izx}
Georges Aad et~al.
\newblock {Search for neutral long-lived particles in $pp$ collisions at $
  \sqrt{s} $ = 13 TeV that decay into displaced hadronic jets in the ATLAS
  calorimeter}.
\newblock {\em JHEP}, 06:005, 2022.

\bibitem{CMS:2021sch}
Armen Tumasyan et~al.
\newblock {Search for long-lived particles decaying into muon pairs in
  proton-proton collisions at $ \sqrt{s} $ = 13 TeV collected with a dedicated
  high-rate data stream}.
\newblock {\em JHEP}, 04:062, 2022.

\bibitem{BaBar:2014zli}
J.~P. Lees et~al.
\newblock {Search for a Dark Photon in $e^+e^-$ Collisions at BaBar}.
\newblock {\em Phys. Rev. Lett.}, 113(20):201801, 2014.

\bibitem{NA64:2019imj}
D.~Banerjee et~al.
\newblock {Dark matter search in missing energy events with NA64}.
\newblock {\em Phys. Rev. Lett.}, 123(12):121801, 2019.

\bibitem{CMS:2022goy}
Armen Tumasyan et~al.
\newblock {Searches for additional Higgs bosons and for vector leptoquarks in
  $\tau\tau$ final states in proton-proton collisions at $\sqrt{s}$ = 13 TeV}.
\newblock {\em JHEP}, 07:073, 2023.

\bibitem{ATLAS:2020ahi}
Georges Aad et~al.
\newblock {Search for Higgs boson decays into two new low-mass spin-0 particles
  in the 4$b$ channel with the ATLAS detector using $pp$ collisions at
  $\sqrt{s}= 13$ TeV}.
\newblock {\em Phys. Rev. D}, 102(11):112006, 2020.

\bibitem{Bertone:2004pz}
Gianfranco Bertone, Dan Hooper, and Joseph Silk.
\newblock {Particle dark matter: Evidence, candidates and constraints}.
\newblock {\em Phys. Rept.}, 405:279--390, 2005.

\bibitem{ATLAS:2020syg}
Georges Aad et~al.
\newblock {Search for squarks and gluinos in final states with jets and missing
  transverse momentum using 139 fb$^{-1}$ of $\sqrt{s}$ =13 TeV $pp$ collision
  data with the ATLAS detector}.
\newblock {\em JHEP}, 02:143, 2021.

\bibitem{1211.1962}
Alexander Belyaev, Jonathan~P. Hall, Stephen~F. King, and Patrik Svantesson.
\newblock {Discovering $E_6$ supersymmetric models in gluino cascade decays at
  the LHC}.
\newblock {\em Phys. Rev. D}, 87(3):035019, 2013.

\bibitem{1203.2495}
Alexander Belyaev, Jonathan~P. Hall, Stephen~F. King, and Patrik Svantesson.
\newblock {Novel gluino cascade decays in $E_6$ inspired models}.
\newblock {\em Phys. Rev. D}, 86:031702, 2012.

\bibitem{CMS:2021cox}
Armen Tumasyan et~al.
\newblock {Search for electroweak production of charginos and neutralinos in
  proton-proton collisions at $ \sqrt{s} $ = 13 TeV}.
\newblock {\em JHEP}, 04:147, 2022.

\bibitem{ATLAS:2024eweak}
{ATLAS Collaboration}.
\newblock {ATLAS Run 2 searches for electroweak production of supersymmetric
  particles interpreted within the pMSSM}.
\newblock {\em JHEP}, 05:106, 2024.

\bibitem{ATLAS:IonisationRun2}
{ATLAS Collaboration}.
\newblock {Search for heavy, long-lived, charged particles with large
  ionisation energy loss in $pp$ collisions at $\sqrt{s} = 13~\mathrm{TeV}$
  using the ATLAS experiment and the full Run 2 dataset}.
\newblock {\em JHEP}, 06:158, 2023.

\bibitem{Leike:1998wr}
A.~Leike.
\newblock {The Phenomenology of extra neutral gauge bosons}.
\newblock {\em Phys. Rept.}, 317:143--250, 1999.

\bibitem{DeCurtis:2012}
Stefania {De Curtis}, Michele Redi, and Andrea Tesi.
\newblock {The 4D Composite Higgs}.
\newblock {\em JHEP}, 1204:042, 2012.

\bibitem{CMS:2021ctt}
Albert~M Sirunyan et~al.
\newblock {Search for resonant and nonresonant new phenomena in high-mass
  dilepton final states at $ \sqrt{s} $ = 13 TeV}.
\newblock {\em JHEP}, 07:208, 2021.

\bibitem{ATLAS:2019nat}
Georges Aad et~al.
\newblock {Search for diboson resonances in hadronic final states in 139
  fb$^{-1}$ of $pp$ collisions at $\sqrt{s} = 13$ TeV with the ATLAS detector}.
\newblock {\em JHEP}, 09:091, 2019.
\newblock [Erratum: JHEP 06, 042 (2020)].

\bibitem{Accomando:2010fz}
Elena Accomando, Alexander Belyaev, Luca Fedeli, Stephen~F. King, and Claire
  Shepherd-Themistocleous.
\newblock {Z' physics with early LHC data}.
\newblock {\em Phys. Rev. D}, 83:075012, 2011.

\bibitem{ATLAS:2019erb}
Georges Aad et~al.
\newblock {Search for high-mass dilepton resonances using 139 fb$^{-1}$ of $pp$
  collision data collected at $\sqrt{s}=$13 TeV with the ATLAS detector}.
\newblock {\em Phys. Lett. B}, 796:68--87, 2019.

\bibitem{CMS:LeptonMET}
{CMS Collaboration}.
\newblock {Search for new physics in the lepton plus missing transverse
  momentum final state in proton-proton collisions at $\sqrt{s} =$ 13 TeV}.
\newblock {\em JHEP}, 07:067, 2022.

\bibitem{ATLAS:2019lsy}
Georges Aad et~al.
\newblock {Search for a heavy charged boson in events with a charged lepton and
  missing transverse momentum from $pp$ collisions at $\sqrt{s} = 13$ TeV with
  the ATLAS detector}.
\newblock {\em Phys. Rev. D}, 100(5):052013, 2019.

\bibitem{ATLAS:2022enb}
Georges Aad et~al.
\newblock {Search for heavy resonances decaying into a $Z$ or $W$ boson and a
  Higgs boson in final states with leptons and $b$-jets in $139~$fb$^{-1}$ of
  $pp$ collisions at $\sqrt{s}=13~$TeV with the ATLAS detector}.
\newblock {\em JHEP}, 06:016, 2023.

\bibitem{ATLAS:VLQcomb}
{ATLAS Collaboration}.
\newblock {Combination of the searches for pair-produced vector-like partners
  of the third-generation quarks at $\sqrt{s} =$ 13 TeV with the ATLAS
  detector}.
\newblock {\em Phys. Rev. Lett.}, 121:211801, 2018.

\bibitem{CMS:2022fck}
Armen Tumasyan et~al.
\newblock {Search for pair production of vector-like quarks in leptonic final
  states in proton-proton collisions at $ \sqrt{s} $ = 13 TeV}.
\newblock {\em JHEP}, 07:020, 2023.

\bibitem{ATLAS:2022ozf}
Georges Aad et~al.
\newblock {Search for single production of a vectorlike $T$ quark decaying into
  a Higgs boson and top quark with fully hadronic final states using the ATLAS
  detector}.
\newblock {\em Phys. Rev. D}, 105(9):092012, 2022.

\bibitem{ATLAS:VLLtau}
{ATLAS Collaboration}.
\newblock {Search for third-generation vector-like leptons in $pp$ collisions
  at $\sqrt{s} = 13\,\mathrm{TeV}$ with the ATLAS detector}.
\newblock {\em JHEP}, 07:118, 2023.

\bibitem{CMS:multileptons}
{CMS Collaboration}.
\newblock {Inclusive nonresonant multilepton probes of new phenomena at
  $\sqrt{s} =$ 13 TeV}.
\newblock {\em Phys. Rev. D}, 105:112007, 2022.

\bibitem{ATLAS:2023zfc}
Georges Aad et~al.
\newblock {Search for an axion-like particle with forward proton scattering in
  association with photon pairs at ATLAS}.
\newblock {\em JHEP}, 07:234, 2023.

\bibitem{CMS:2024bnt}
Aram Hayrapetyan et~al.
\newblock {Measurement of light-by-light scattering and the Breit-Wheeler
  process, and search for axion-like particles in ultraperipheral PbPb
  collisions at $\sqrt{{s}_{\text{NN}}}$ = 5.02 TeV}.
\newblock {\em JHEP}, 08:006, 2025.

\bibitem{CMS:2019rgh}
{CMS Collaboration}.
\newblock {Measurements of the pp $\to$ WZ inclusive and differential
  production cross section and constraints on charged anomalous triple gauge
  couplings at $\sqrt{s} =$ 13 TeV}.
\newblock {\em JHEP}, 04:122, 2019.

\bibitem{Buchmuller:1985jz}
W.~Buchmuller and D.~Wyler.
\newblock {Effective Lagrangian Analysis of New Interactions and Flavor
  Conservation}.
\newblock {\em Nucl. Phys. B}, 268:621--653, 1986.

\bibitem{Grzadkowski:2010es}
B.~Grzadkowski, M.~Iskrzynski, M.~Misiak, and J.~Rosiek.
\newblock {Dimension-Six Terms in the Standard Model Lagrangian}.
\newblock {\em JHEP}, 10:085, 2010.

\bibitem{Brivio:2017vri}
Ilaria Brivio and Michael Trott.
\newblock {The Standard Model as an Effective Field Theory}.
\newblock {\em Phys. Rept.}, 793:1--98, 2019.

\bibitem{Ellis:2020unq}
John Ellis, Maeve Madigan, Ken Mimasu, Veronica Sanz, and Tevong You.
\newblock {Top, Higgs, Diboson and Electroweak Fit to the Standard Model
  Effective Field Theory}.
\newblock {\em JHEP}, 04:279, 2021.

\bibitem{ATLAS:2022ggt}
G.~Aad et~al.
\newblock {Measurements of the Higgs boson inclusive and differential fiducial
  cross sections in the $4\ell$ decay channel at $\sqrt{s} = 13$ TeV}.
\newblock {\em Eur. Phys. J. C}, 80:942, 2020.

\bibitem{Babu:1997st}
K.~S. Babu, Christopher~F. Kolda, and John March-Russell.
\newblock {Implications of generalized ${Z\ensuremath{-}Z}^{\ensuremath{'}}$
  mixing}.
\newblock {\em Phys. Rev. D}, 57:6788--6792, 1998.

\bibitem{CMS:2023qdw}
Aram Hayrapetyan et~al.
\newblock {Search for a third-generation leptoquark coupled to a
  {\ensuremath{\tau}} lepton and a b quark through single, pair, and
  nonresonant production in proton-proton collisions at $ \sqrt{s} $ = 13 TeV}.
\newblock {\em JHEP}, 05:311, 2024.

\bibitem{ATLAS:2020dsk}
Georges Aad et~al.
\newblock {Search for pairs of scalar leptoquarks decaying into quarks and
  electrons or muons in $ \sqrt{s} $ = 13 TeV $pp$ collisions with the ATLAS
  detector}.
\newblock {\em JHEP}, 10:112, 2020.

\bibitem{ATLAS:2023bta}
{ATLAS Collaboration}.
\newblock {Search for pair production of third-generation leptoquarks decaying
  into a bottom quark and a $\tau$-lepton with the ATLAS detector}.
\newblock {\em Eur. Phys. J. C}, 83:1075, 2023.

\bibitem{CMS:2024lqvec}
{CMS Collaboration}.
\newblock {Search for pair production of scalar and vector leptoquarks decaying
  to muons and bottom quarks in proton-proton collisions at $\sqrt{s}$ = 13
  TeV}.
\newblock {\em Phys. Rev. D}, 109:112003, 2024.

\bibitem{Super-Kamiokande:2020wjk}
A.~Takenaka et~al.
\newblock {Search for proton decay via $p\to e^+\pi^0$ and $p\to \mu^+\pi^0$
  with an enlarged fiducial volume in Super-Kamiokande I-IV}.
\newblock {\em Phys. Rev. D}, 102(11):112011, 2020.

\bibitem{Belyaev:2013ida}
Alexander Belyaev, Matthew~S. Brown, Roshan Foadi, and Mads~T. Frandsen.
\newblock {The Technicolor Higgs in the Light of LHC Data}.
\newblock {\em Phys. Rev. D}, 90:035012, 2014.

\bibitem{Giudice:2007fh}
G.~F. Giudice, C.~Grojean, A.~Pomarol, and R.~Rattazzi.
\newblock {The Strongly-Interacting Light Higgs}.
\newblock {\em JHEP}, 06:045, 2007.

\bibitem{Pappadopulo:2014qza}
Duccio Pappadopulo, Andrea Thamm, Riccardo Torre, and Andrea Wulzer.
\newblock {Heavy Vector Triplets: Bridging Theory and Data}.
\newblock {\em JHEP}, 09:060, 2014.

\bibitem{ATLAS:WZsemileptonic}
{ATLAS Collaboration}.
\newblock {Search for heavy diboson resonances in semileptonic final states in
  $pp$ collisions at $\sqrt{s}=13$ TeV with the ATLAS detector}.
\newblock {\em Eur. Phys. J. C}, 80:1165, 2020.

\bibitem{Antoniadis:1998ig}
Ignatios Antoniadis, Nima Arkani-Hamed, Savas Dimopoulos, and G.~R. Dvali.
\newblock {New dimensions at a millimeter to a Fermi and superstrings at a
  TeV}.
\newblock {\em Phys. Lett. B}, 436:257--263, 1998.

\bibitem{Randall:1999vf}
Lisa Randall and Raman Sundrum.
\newblock {An Alternative to compactification}.
\newblock {\em Phys. Rev. Lett.}, 83:4690--4693, 1999.

\bibitem{Agashe:2006hk}
Kaustubh Agashe, Alexander Belyaev, Tadas Krupovnickas, Gilad Perez, and Joseph
  Virzi.
\newblock {LHC Signals from Warped Extra Dimensions}.
\newblock {\em Phys. Rev. D}, 77:015003, 2008.

\bibitem{Dimopoulos:2001hw}
Savas Dimopoulos and Greg~L. Landsberg.
\newblock {Black holes at the LHC}.
\newblock {\em Phys. Rev. Lett.}, 87:161602, 2001.

\bibitem{Giddings:2001bu}
Steven~B. Giddings and Scott~D. Thomas.
\newblock {High-energy colliders as black hole factories: The End of short
  distance physics}.
\newblock {\em Phys. Rev. D}, 65:056010, 2002.

\bibitem{CMS:2018BH}
{CMS Collaboration}.
\newblock {Search for black holes and sphalerons in high-multiplicity final
  states in proton-proton collisions at $\sqrt{s} =$ 13 TeV}.
\newblock {\em JHEP}, 11:042, 2018.

\bibitem{GrossVitells}
Eilam Gross and Ofer Vitells.
\newblock {Trial factors for the look elsewhere effect in high energy physics}.
\newblock {\em Eur. Phys. J. C}, 70:525--530, 2010.

\bibitem{Cowan:2010js}
Glen Cowan, Kyle Cranmer, Eilam Gross, and Ofer Vitells.
\newblock {Asymptotic formulae for likelihood-based tests of new physics}.
\newblock {\em Eur. Phys. J. C}, 71:1554, 2011.
\newblock [Erratum: Eur.Phys.J.C 73, 2501 (2013)].

\bibitem{CheckMATE}
Daniel Dercks, Nishita Desai, Jong~Soo Kim, Krzysztof Rolbiecki, Jamie
  Tattersall, and Torsten Weber.
\newblock {CheckMATE 2: From the model to the limit}.
\newblock {\em Comput. Phys. Commun.}, 221:383--418, 2017.

\bibitem{MadAnalysis5}
Eric Conte, Benjamin Fuks, and Guillaume Serret.
\newblock {MadAnalysis 5, A User-Friendly Framework for Collider
  Phenomenology}.
\newblock {\em Comput. Phys. Commun.}, 184:222--256, 2013.

\bibitem{SModelS}
Federico Ambrogi, Juhi Dutta, Jan Heisig, Sabine Kraml, Suchita Kulkarni,
  Ursula Laa, Andre Lessa, Philipp Neuhuber, Humberto Reyes-Gonz{\'a}lez,
  Wolfgang Waltenberger, and Matthias Wolf.
\newblock {SModelS v1.2: long-lived particles, combination of signal regions,
  and other novelties}.
\newblock {\em Comput. Phys. Commun.}, 251:106848, 2020.

\bibitem{Rivet}
Andy Buckley, Jonathan Butterworth, David Grellscheid, Hendrik Hoeth, Leif
  L{\"o}nnblad, James Monk, Holger Schulz, and Frank Siegert.
\newblock {Rivet user manual}.
\newblock {\em Comput. Phys. Commun.}, 184:2803--2819, 2013.

\bibitem{contur}
Jonathan~M. Butterworth, David Grellscheid, Michael Kr{\"a}mer, Bj{\"o}rn
  Sarrazin, and David Yallup.
\newblock {Constraining new physics with collider measurements of Standard
  Model signatures}.
\newblock {\em JHEP}, 03:078, 2017.

\bibitem{pyhf:2021}
Lukas Heinrich, Matthew Feickert, Giordon Stark, and Kyle Cranmer.
\newblock {pyhf: pure-Python implementation of HistFactory statistical models}.
\newblock {\em J. Open Source Softw.}, 6(58):2823, 2021.

\bibitem{GAMBIT}
Peter Athron, Csaba Bal{\'a}zs, Torsten Bringmann, et~al.
\newblock {GAMBIT: The Global and Modular Beyond-the-Standard-Model Inference
  Tool}.
\newblock {\em Eur. Phys. J. C}, 77:784, 2017.

\bibitem{ColliderBit}
Csaba Bal{\'a}zs, Andy Buckley, Lars~A. Dal, et~al.
\newblock {ColliderBit: a GAMBIT module for the calculation of high-energy
  collider observables and likelihoods}.
\newblock {\em Eur. Phys. J. C}, 77:795, 2017.

\bibitem{Belyaev:2018ext}
Alexander Belyaev, Tania~R. Fernandez Perez~Tomei, Pedro~G. Mercadante,
  Chang~Seong Moon, Stefano Moretti, Sergio~F. Novaes, Luca Panizzi, Felipe
  Rojas, and Marc Thomas.
\newblock {Advancing LHC Probes of Dark Matter from the Inert 2-Higgs Doublet
  Model with the Mono-jet Signal}.
\newblock {\em Phys. Rev. D}, 99(1):015011, 2019.

\bibitem{HLLHC:YR4}
{ATLAS and CMS Collaborations}.
\newblock {Report on the Physics at the HL-LHC and Perspectives for the
  HE-LHC}.
\newblock arXiv:1902.10229, 2019.

\bibitem{CidVidal:HL}
X.~{Cid Vidal} et~al.
\newblock {Beyond the Standard Model Physics at the HL-LHC and HE-LHC}.
\newblock arXiv:1812.07831, 2018.

\bibitem{ATLASCMS:Phase2}
{ATLAS and CMS Collaborations}.
\newblock {Snowmass White Paper Contribution: Physics with the Phase-2 ATLAS
  and CMS Detectors}.
\newblock ATL-PHYS-PUB-2022-018, CMS-PAS-FTR-22-001, 2022.

\bibitem{EPPSU:Briefing}
{European Strategy for Particle Physics Preparatory Group}.
\newblock {Physics Briefing Book}.
\newblock CERN-ESU-004, arXiv:1910.11775, 2019.

\bibitem{deBlas:2019rxi}
J.~de~Blas et~al.
\newblock {Higgs Boson Studies at Future Particle Colliders}.
\newblock {\em JHEP}, 01:139, 2020.

\bibitem{FCC:Hadron}
A.~Abada et~al.
\newblock {FCC-hh: The Hadron Collider. Future Circular Collider Conceptual
  Design Report Volume 3}.
\newblock {\em Eur. Phys. J. ST}, 228:755--1107, 2019.

\bibitem{Golling:100TeV}
T.~Golling et~al.
\newblock {Physics at a 100 TeV pp collider: beyond the Standard Model
  phenomena}.
\newblock arXiv:1606.00947, 2016.

\bibitem{Saito:Tracks}
Masahiko Saito, Ryu Sawada, Koji Terashi, and Shoji Asai.
\newblock {Discovery reach for wino and higgsino dark matter with a
  disappearing track signature at a 100 TeV $pp$ collider}.
\newblock {\em Eur. Phys. J. C}, 79:469, 2019.

\bibitem{Snowmass:EF9}
Tulika Bose et~al.
\newblock {Report of the Topical Group on Physics Beyond the Standard Model at
  Energy Frontier for Snowmass 2021}.
\newblock arXiv:2209.13128, 2022.

\bibitem{ILC:2013jhg}
{ILC Collaboration}.
\newblock {The International Linear Collider Technical Design Report - Volume
  2: Physics}.
\newblock arXiv:1306.6352, 6 2013.

\bibitem{Bambade:2019fyw}
Philip Bambade et~al.
\newblock {The International Linear Collider: A Global Project}.
\newblock arXiv:1903.01629, 3 2019.

\bibitem{CEPCStudyGroup:2018ghi}
Mingyi Dong et~al.
\newblock {CEPC Conceptual Design Report: Volume 2 - Physics {\&} Detector}.
\newblock arXiv:1811.10545, 11 2018.

\bibitem{CEPCStudyGroup:2025kmw}
Souvik~Priyam Adhya et~al.
\newblock {CEPC Technical Design Report - Reference Detector}.
\newblock arXiv:2510.05260, 10 2025.

\bibitem{FCC:2018evy}
A.~Abada et~al.
\newblock {FCC-ee: The Lepton Collider}: {Future Circular Collider Conceptual
  Design Report Volume 2}.
\newblock {\em Eur. Phys. J. ST}, 228(2):261--623, 2019.

\bibitem{FCC:2018byv}
A.~Abada et~al.
\newblock {FCC Physics Opportunities}: {Future Circular Collider Conceptual
  Design Report Volume 1}.
\newblock {\em Eur. Phys. J. C}, 79(6):474, 2019.

\bibitem{Delahaye:2019omf}
Jean~Pierre Delahaye, Marcella Diemoz, Ken Long, Bruno Mansouli{\'e}, Nadia
  Pastrone, Lenny Rivkin, Daniel Schulte, Alexander Skrinsky, and Andrea
  Wulzer.
\newblock {Muon Colliders}.
\newblock arXiv:1901.06150, 1 2019.

\bibitem{Long:2020wfp}
K.~Long, D.~Lucchesi, M.~Palmer, N.~Pastrone, D.~Schulte, and V.~Shiltsev.
\newblock {Muon colliders to expand frontiers of particle physics}.
\newblock {\em Nature Phys.}, 17(3):289--292, 2021.

\bibitem{MuonCollider:2022ded}
N.~Bartosik et~al.
\newblock {Simulated Detector Performance at the Muon Collider}.
\newblock arXiv:2203.07964, 3 2022.

\bibitem{CODEX-b:2019jve}
Giulio Aielli et~al.
\newblock {Expression of interest for the CODEX-b detector}.
\newblock {\em Eur. Phys. J. C}, 80(12):1177, 2020.

\bibitem{Bauer:2019vqk}
Martin Bauer, Oleg Brandt, Lawrence Lee, and Christian Ohm.
\newblock {ANUBIS: Proposal to search for long-lived neutral particles in CERN
  service shafts}.
\newblock arXiv:1909.13022, 9 2019.

\bibitem{HEPMDB}
M.~Bondarenko, A.~Belyaev, J.~Blandford, L.~Basso, E.~Boos, V.~Bunichev, et~al.
\newblock {High Energy Physics Model Database : Towards decoding of the
  underlying theory (within Les Houches 2011: Physics at TeV Colliders New
  Physics Working Group Report)}.
\newblock arXiv:1203.1488, 2012.

\bibitem{CalcHEP}
Alexander Belyaev, Neil~D. Christensen, and Alexander Pukhov.
\newblock {CalcHEP 3.4 for collider physics within and beyond the Standard
  Model}.
\newblock {\em Comput. Phys. Commun.}, 184:1729--1769, 2013.

\bibitem{MadGraph5}
Johan Alwall, Rikkert Frederix, Stefano Frixione, Valentin Hirschi, Fabio
  Maltoni, Olivier Mattelaer, Hua-Sheng Shao, Tim Stelzer, Paolo Torrielli, and
  Marco Zaro.
\newblock The automated computation of tree-level and next-to-leading order
  differential cross sections, and their matching to parton shower simulations.
\newblock {\em JHEP}, 07:079, 2014.

\bibitem{micrOMEGAs}
G.~B{\'e}langer, A.~Belyaev, N.~Bernal, F.~Boudjema, S.~Chakraborti,
  A.~Goudelis, and A.~Pukhov.
\newblock {micrOMEGAs 7: Beyond standard cosmology}.
\newblock {\em Comput. Phys. Commun.}, 332:110557, 2027.

\end{thebibliography}

\end{document}